\documentclass[12pt,a4paper]{article}
\usepackage[T1]{fontenc}
\usepackage{lmodern,amsmath,amssymb,amsthm,mathtools,bm}
\usepackage[margin=26mm]{geometry}
\usepackage{booktabs,array,longtable,enumitem,microtype,needspace}
\PassOptionsToPackage{dvipsnames}{xcolor}
\usepackage[numbers,sort&compress]{natbib}
\usepackage{graphicx}
\usepackage{tikz}

\usepackage{hyperref}
\hypersetup{
  setpagesize=false,
 bookmarksnumbered=true,%
 bookmarksopen=true,%
 colorlinks=true,%
 linkcolor=blue,
 citecolor=blue,
}
\allowdisplaybreaks[2]
\numberwithin{equation}{section}
\newcommand{\mf}[1]{\mathfrak{#1}}  

\newcommand{\SU}{\mathrm{SU}}
\newcommand{\U}{\mathrm{U}}
\newcommand{\ZZ}{\mathbb Z}
\newcommand{\dd}{\mathrm d}
\newcommand{\tr}{\operatorname{tr}}
\newcommand{\tp}{\mathsf T}
\newcommand{\diag}{\operatorname{diag}}
\newcommand{\Ad}{\operatorname{Ad}}

\newcommand{\Area}{\mathcal A}
\newcommand{\dvol}{\mathrm{dvol}}
\newcommand{\cC}{\mathcal C}
\newcommand{\norm}[1]{\lVert#1\rVert}

\begin{document}
\begin{flushright}
\end{flushright}
\begin{center}
 {
  \fontsize{17.5pt}{23pt}\selectfont\bfseries
  Flatness obstruction and magnetized vacua\\
  in Yang--Mills theories on two-dimensional orbifolds
}    
\vskip 1.6cm
{\large  
Kentaro Kojima$^{a,}$\footnote{E-mail:~kojima@artsci.kyushu-u.ac.jp}
and
Yusuke Ushijima$^{b,}$\footnote{E-mail:~ushijima.yusuke.710@s.kyushu-u.ac.jp}
}\\ \vskip .5cm
{\it
$^a$ Faculty of Arts and Science, Kyushu University, Fukuoka 819-0395, Japan\\%
$^b$ Graduate School of Science, Kyushu University, Fukuoka 819-0395, Japan
}\\
\vskip 1.5cm
\begin{abstract}
    A pure Yang--Mills theory on an orbifold is specified not only by the
gauge group and geometry but also by the twists defining the boundary
conditions of the gauge fields.  These boundary conditions can give
rise to a global obstruction to flatness, requiring a nonzero magnetic
field in the classical vacuum even when the gauge group is simply
connected.  We investigate the classical vacuum structure and
fluctuation spectra of Yang--Mills theories on $T^2/\ZZ_N$ ($N=2,3$)
with a compact simply connected gauge group $G$.  We consider smooth
gauge fields and twists, allowing the latter to depend on the
coordinates while satisfying the exact cocycle condition in $G$.  The
conjugacy classes of the twist matrices evaluated at the orbifold
fixed points completely characterize the gauge bundles.  Minimizing
the distance in $G$ from the identity over products of representatives
of these classes yields a lower bound on the energy.  We explicitly
construct smooth connections attaining this bound for every bundle.
The vacuum magnetic field is unique up to conjugation, although the
vacuum itself need not be unique.  We determine the residual gauge
symmetry and derive a criterion for the existence of rank-preserving
vacua.  Our results reveal magnetized vacua exhibiting gauge symmetry
breaking despite full gauge symmetry at every fixed point, and show
that energy minimization can require rank reduction accompanied by an
emergent 't~Hooft flux.  We also derive a counting formula for
tachyonic modes in magnetic backgrounds with common Cartan twists,
establish conditions for the absence of physical massless scalar
modes, and discuss the classical stability of magnetized vacua.  For a
class of $\SU(n)$ magnetic backgrounds on $T^2/\ZZ_2$, the absence of
tachyonic modes guarantees that the background attains the absolute
minimum of the energy.
\end{abstract}
\end{center} 

\newpage

\begingroup
\setlength{\parskip}{0pt}
\tableofcontents
\endgroup
\bigskip \bigskip


\section{Introduction and summary}
\label{sec:intro}

\subsection{Introduction}

The local interactions of pure Yang--Mills theory are governed by a
simple Lagrangian. However, the physics of the theory also depends on
its global properties. For instance, the global form of the gauge
group and the choice of allowed line operators can distinguish
theories sharing the same local
Lagrangian~\cite{AharonySeibergTachikawa2013}.  Global properties of
gauge fields are particularly important when the theory is defined on
a compact space with nontrivial topology.  A well-known example is
't~Hooft flux on a torus, which distinguishes sectors of gauge theory
and plays an important role in the study of its phase
structure~\cite{tHooft1979}.  Another example is provided by
Wilson-line phases along noncontractible cycles, which can serve as
continuous moduli and induce various patterns of gauge symmetry
breaking \cite{Hosotani1983,Hosotani1989}.  These aspects of gauge
theories have been widely investigated in higher-dimensional models
with compact extra
dimensions~\cite{AlfaroEtAl2007,Salvatori2007,Gersdorff,Manton1979,Fairlie1979,
  KuboLimYamashita2002,ScruccaEtAl2004GHU}.

In gauge theories on tori and orbifolds, the boundary conditions
imposed on gauge fields are an essential part of the definition of the
theory. The twist matrices specifying the boundary conditions can be
regarded as transition functions of the gauge
bundle~\cite{Nakahara2003}, while the gauge field and its field
strength are identified with a connection and its curvature,
respectively.  Together with the gauge-field configuration, the twist
matrices determine the holonomies along closed paths.  Even for a
fixed compact geometry and gauge group, different choices of boundary
conditions and the dynamics of Wilson-line phases can lead to
different low-energy physics, as extensively studied in gauge--Higgs
unification and grand unified models on orbifolds,
e.g.,~\cite{Kawamura2001Triplet,HallMurayamaNomura2002,Haba:2004qf,Lim:2007jv,Kojima:2011ad,Hosotani:2015hoa,Kojima:2017qbt,KojimaTakenagaYamashita2023}.
The classification of boundary conditions specified by constant twist
matrices has been extensively studied on $S^1/\ZZ_2$ and recently on
two-dimensional
orbifolds~\cite{HabaEtAl2003Rearrangement,HabaHosotaniKawamura2004,
  HosotaniNodaTakenaga2004,KawamuraKinamiMiura2008,KawamuraNishikawa2020,
  Kawamura:2022OrbifoldBC,TakeuchiInagaki2024Method,TakeuchiInagaki2024Trace}.
The properties of possible boundary conditions and low-energy physics
depend not only on the gauge group but also on the geometry of the
compact space.  For instance, although constant twists of $\SU(n)$
gauge theory on $T^2/\ZZ_2$ and $T^2/\ZZ_3$ always admit diagonal
representatives, twists on $T^2/\ZZ_4$ and $T^2/\ZZ_6$ need not admit
diagonal ones ~\cite{Kawamura:2022OrbifoldBC}.  The resulting
possibility of rank reduction has recently been explored in model
building on $T^2/\ZZ_4$
\cite{KawamuraEtAl2025RankReducing,KawamuraKojimaYamashita2026}.

Another noteworthy class of higher-dimensional models consists of
magnetized compactifications, in which constant magnetic fields are
present in the compact dimensions.  A constant Cartan-valued magnetic
field on a torus is usually described using coordinate-dependent
transition functions, whose consistency conditions constrain the
allowed magnetic
fluxes~\cite{BuchmullerDudasTatsuta2021,Kojima:2023MagnetizedTorus}.
Magnetic fluxes can account for the multiplicities of chiral fermions
and determine their Yukawa couplings in the low-energy
theory~\cite{CremadesIbanezMarchesano2004}, as well as induce
supersymmetry breaking~\cite{Bachas1995}.  These properties have
motivated a variety of applications of magnetized tori and orbifolds,
e.g.,~\cite{AbeKobayashiOhki2008,MatsumotoSakamura2016,
  BuchmullerEtAl2017Magnetic}.

Nontrivial Wilson-line phases can be realized with flat connections,
and flat connections are also possible on a two-dimensional torus with
nontrivial 't~Hooft flux \cite{AmbjornFlyvbjerg1980}.  In contrast,
since the Yang--Mills energy is nonnegative and vanishes for a flat
connection, a configuration with constant magnetic flux, which
requires nonzero curvature, can never be an absolute minimum if the
gauge bundle admits a flat connection.  Thus, an important question in
models with background magnetic flux is whether the assumed background
flux can actually be stabilized or realized as a vacuum of the gauge
theory.  For $\U(1)$ and $\U(n)$ bundles on a closed surface, a
nonzero first Chern number obstructs flatness.  In contrast, every
principal bundle with a compact simply connected structure group on a
smooth closed two-dimensional surface admits a flat
connection~\cite{AtiyahBott1983}.

Furthermore, constant magnetic backgrounds in non-Abelian gauge
theories can be unstable even against small fluctuations.  This
problem has long been recognized in the study of the QCD
vacuum~\cite{Savvidy1977,NielsenOlesen1978}.  In a constant
Cartan-valued magnetic background on a torus, the charged gauge-field
components along the compact directions exhibit a Landau-level
spectrum.  For one of the two polarizations, the lowest Landau level
has negative mass squared $m_{\rm NO}^2=-B<0$, where $B>0$ is the
effective magnetic field experienced by the mode
\cite{BuchmullerDudasTatsuta2021,Kojima:2023MagnetizedTorus}.  This is
known as the Nielsen--Olesen (NO) instability.  In recent years,
the physics of Abelian and non-Abelian magnetic backgrounds in
higher-dimensional gauge theories has received considerable attention,
including the Nambu--Goldstone (NG) nature of Wilson-line
scalars~\cite{BuchmullerDieriglDudas2018,HiroseMaru2019,
  HondaShibasaki2020,HiroseEtAl2024NG,AkamatsuEtAl2026DM}, possible
mechanisms for removing tachyonic
modes~\cite{vanBaal1996,Kojima:2024MagnetizedVacuum,Franken2025}, and
tachyon condensation~\cite{BuchmullerDudasTatsuta2021}.

Even if the tachyonic modes are all eliminated, a magnetized
configuration can at most be a metastable vacuum when a flat
connection is allowed on the same gauge bundle.  However, the
situation is qualitatively different if there is a global obstruction
to flatness. In this case, a nonzero magnetic field may be realized at
the absolute minimum of the Yang--Mills energy.  Closely related
questions concerning the stability of magnetic fields and the role of
bundle topology in determining the vacuum have been studied for
non-Abelian monopoles
\cite{BrandtNeri1979,HorvathyORaifeartaighRawnsley1988} and for flux
compactifications on coset spaces \cite{IsoKitazawaSuyama2022}.  It is
then natural to ask whether orbifold boundary conditions can play a
similar role even for a simply connected gauge group.

In this paper, we investigate the classical vacuum structure of pure
bulk Yang--Mills theory on $T^2/\ZZ_N$, with $N=2,3$ and a compact
simply connected gauge group $G$.  While constant twists are always
compatible with a flat connection, coordinate-dependent twists can
describe gauge bundles that admit no flat connection.  We thus extend
the analysis of orbifold boundary conditions to include
coordinate-dependent twists satisfying the exact cocycle condition in
$G$.  We classify the corresponding gauge bundles and determine the
absolute minimum of the Yang--Mills energy on each bundle, as well as
the properties of the configurations attaining it.  We also examine
the residual gauge symmetry and the spectrum of physical fluctuations
around these vacua.  The properties of classically stable magnetized
vacua in non-Abelian gauge theories may have implications not only for
higher-dimensional model building but also for the study of
nonperturbative gauge dynamics.

\subsection{Summary of results}

\paragraph{Bundle data and the obstruction to flatness.}
The orbifolds $T^2/\ZZ_2$ and $T^2/\ZZ_3$ have four and three distinct
fixed points $p_i$, respectively.  The fixed-point matrices $P_i\in G$
describe the gauge actions of the local orbifold rotations at
$p_i$. Their conjugacy classes $\cC_i=[P_i]$ are invariant data under
smooth changes of gauge basis. We show in section~\ref{sec:equivalenttwists} that they completely characterize the gauge bundles described
by the smooth twists for the orbifolds and gauge groups considered
here. Namely, with the same labeling of the fixed points and choice of
local rotations,
\begin{align}
 \text{equivalent gauge bundles}
 \quad\Longleftrightarrow\quad
 [P_i]=[P_i']\quad\text{for all }i.
\end{align}
The criterion for flatness of each bundle takes a particularly simple
form in terms of these data:
\begin{align}
  \text{a compatible flat connection exists}
 \quad\Longleftrightarrow\quad I\in\prod_i\cC_i\ .
\end{align}
Here $I\in
G$ is the identity, and the product denotes the set of all ordered
products of representatives of the prescribed classes, with the order
specified by the orbifold cut. This criterion also determines
whether the twists can be brought to a constant form by a smooth
change of gauge basis. Thus the absence of a flat connection is a
property of the bundle, not of a particular choice of twists.

\paragraph{Exact vacuum energy and its attainment.}
As shown in section~\ref{sec:energyoverview}, cutting the orbifold
along paths joining the fixed points gives a disk, whose boundary
holonomy yields a lower bound on the Yang--Mills energy of any smooth
compatible connection.  We show in section~\ref{sec:boundsaturation}
that the lower bound can always be attained, and obtain the exact
minimum energy as
\begin{align}
  V_{\min}=\frac{\delta_G^2}{g^2\Area_N}\ ,\qquad
 \delta_G=\min_{Q_i\in\cC_i}
 d_G\!\left(I,\prod_i Q_i\right).
\end{align}
Here $g$ is the gauge coupling,
$\Area_N$ is the orbifold area, and
$d_G$ is the bi-invariant distance on
$G$ induced by the inner product entering the energy. In particular,
the classical minimum is strictly positive if flatness is obstructed.

For representatives $Q_i$ minimizing the group distance $d_G$, let $X$
be a shortest Hermitian logarithm of their product. A crucial property
of the minimizing data is
\begin{align}
 e^{iX}=\prod_i Q_i,\qquad
 \norm{X}=\delta_G,\qquad
  [Q_i,X]=0\quad\text{for all }i.
  \label{eq:sec1normal}
\end{align}
These conditions allow us to construct a smooth connection $A$ and
twists satisfying the exact cocycle. In a suitable gauge, the vacuum
magnetic field $\Phi=*F$ is given by
\begin{align}
 \Phi=\frac{X}{\Area_N},\qquad D_A\Phi=0, 
\end{align}
where $D_A$ is the covariant derivative associated with $A$.  The
energy of the constructed connection is exactly $V_{\min}$: no finite
or infinitesimal deformation on the same bundle can lower it. In this
way, a nonzero constant magnetic field can be both required and
stable, in contrast to the torus case.

\paragraph{Rank preservation criterion and vacuum classification.}
Although $X$ can always be brought to a Cartan subalgebra, the
matrices $Q_i$ need not belong to its associated maximal torus
$T\subset G$.  Restricting the minimizing problem of $\delta_G$ to
representatives $Q_i$ in a common maximal torus $T$ defines the
distance
\begin{align}
 \delta_{G,T}=\min_{Q_i\in\cC_i\cap T}
 d_G\!\left(I,\prod_i Q_i\right).
\end{align}
The corresponding energy is not merely the minimum within the common
Cartan construction: we show in section~\ref{sec:rankenergy} that it
is the minimum energy among all smooth compatible connections
preserving the rank of $G$.  The energy cost of rank preservation is
therefore
\begin{align}
  \Delta V_{\rm RP}
 \equiv V_{\min}^{\rm RP}-V_{\min}
 =\frac{\delta_{G,T}^2-\delta_G^2}{g^2\Area_N}\geq 0.
\end{align}
In particular, it follows that 
\begin{align}
 \delta_G<\delta_{G,T}
 \quad\Longleftrightarrow\quad
 \text{every classical vacuum has reduced rank}.
\end{align}
If the distances coincide, $\delta_G=\delta_{G,T}$, at least one
rank-preserving vacuum exists; this need not exclude other vacua with
reduced rank.

We further characterize all absolute minima by the constant data
$(X,Q_i)$ in section~\ref{sec:gaugequotient}.  Although the curvature
at the absolute minimum belongs to a single adjoint orbit, the vacuum
need not be unique.  In the normal form given in
eq.~\eqref{eq:vacuumcanonicalform}, the residual gauge group
$G_{\rm stab}(X,Q)$ at the minimum is represented by
\begin{align}
 G_{\rm stab}(X,Q)=C_G(X)\cap\bigcap_i C_G(Q_i),
\end{align}
where $C_G$ denotes the centralizer in $G$. The relative orientations
of $Q_i$ within the centralizer of the magnetic field are thus crucial
to the vacuum classification and residual gauge symmetry.

\paragraph{Illustrative vacuum structures.}
These results apply to a large variety of bundle sectors in
sections~\ref{sec:sunclassification} and~\ref{sec:magneticvacua}. For
$\SU(n)$ on $T^2/\ZZ_2$, we obtain an explicit formula for the minimum
energy in terms of the multiplicities of the eigenvalues of the four
fixed-point matrices at arbitrary rank.  Every bundle admits a
rank-preserving vacuum, and every magnetized vacuum is unique up to
gauge equivalence.  For $\SU(3)$ on $T^2/\ZZ_3$, 45 out of the 64
labeled bundle sectors require a nonzero magnetic field in the
classical vacuum (table~\ref{tab:64}). All 64 sectors admit
rank-preserving vacua. In 63 sectors, the vacuum is unique up to gauge
equivalence and has no physical massless scalar modes arising from
gauge-field components along the compact directions.  In the
remaining, flat sector, the same fixed-point data admit continuous
Wilson-line moduli and vacua of rank two and rank zero. Thus
restricting the analysis to flat connections leaves many admissible
bundle sectors unexplored, even for a small gauge group.

Two types of magnetized vacuum are of particular interest.  The
first type is discussed in section~\ref{sec:centralminima}.  If every
fixed-point matrix $Q_i$ belongs to the center of $G$, the full gauge
group is allowed at every fixed point and we have
$\cC_i=[Q_i]=\{Q_i\}$.  Nevertheless, $e^{iX}=\prod_i Q_i\neq I$
forces a nonvanishing magnetic field and leads to a unique vacuum with
reduced gauge symmetry preserving its rank. For example, for $\SU(2)$
on $T^2/\ZZ_2$, in the sector with the four fixed-point matrices
$(I_2,I_2,I_2,-I_2)$, the vacuum is characterized by
\begin{align}
 \Phi=-\frac{\pi}{\mathcal A_2}K_*,\qquad
 K_*=\diag(1,-1),\qquad V_{\min}=V_2,\qquad
 G_{\rm stab}\simeq\U(1),
\end{align}
with the energy scale $V_N$ defined in eq.~\eqref{eq:units}.  Although
all four fixed-point matrices act trivially in the adjoint
representation, this bundle is inequivalent to the one with four
identity matrices.  The symmetry breaking is induced by the magnetic
field required at the energy minimum.  Analogous examples for larger
groups, including $E_6$ and $E_7$, are presented in
table~\ref{tab:centralminima}.

The second type is a rank-reducing magnetized vacuum discussed in
section~\ref{sec:rankreduction}.  For a particular $\SU(4)$ bundle on
$T^2/\ZZ_3$, the magnetic fields attaining the rank-preserving and
unrestricted minima are, respectively,
\begin{align}
 \Phi_{\rm RP}
 &=-\frac{2\pi}{3\mathcal A_3}\diag(-1,0,1,0),\qquad
 \Phi_*=-\frac{2\pi}{3\mathcal A_3}
 \diag(-\tfrac12,-\tfrac12,1,0).
\end{align}
Distributing the flux equally between the first two diagonal
components lowers the energy. The two-dimensional eigenspace of the
latter flux matrix accommodates noncommuting translation factors, with
a clock--shift algebra of the type encountered in 't~Hooft flux
sectors~\cite{Gersdorff}. The associated projective eigenbundle
carries an emergent 't~Hooft flux, although the twists of the full
$\SU(4)$ bundle satisfy the exact cocycle.  The energy comparison
between rank-preserving and unrestricted minima,
$V_{\rm min}^{\rm RP}$ and $V_{\rm min}$, and the residual gauge group
$G_{\rm stab}$ at $V_{\rm min}$
are summarized by
\begin{align}
  V_{\min}=\frac{3}{4}V_3< 
 V_3=V_{\min}^{\rm RP}, \qquad
  \qquad G_{\rm stab}\simeq\U(1)^2.
\end{align}
The resulting vacuum is unique up to gauge equivalence,
and its rank is reduced from three to two as a result of
energy minimization.

\paragraph{Scalar modes and classical stability.}
In section~\ref{sec:scalars}, we examine the scalar modes arising from
fluctuations of the gauge-field components along the compact
directions.  We show that physical massless scalar modes are absent
from any smooth critical connection if at least one fixed-point matrix
belongs to the center of $G$.  They are also absent in every
magnetized vacuum of $\SU(n)$ gauge theories on $T^2/\ZZ_2$ and in the
rank-reducing $\SU(4)$ vacuum discussed above.  All physical scalar
modes around these magnetized vacua therefore have strictly positive
mass squared.

We refer to the tachyonic modes associated with the NO
instability as NO modes.  For magnetic backgrounds with common
Cartan twists, we derive a counting formula for the number of NO
modes surviving the orbifold projection.  Their multiplicity depends
not only on the magnetic flux but also on the fixed-point matrices.
As illustrated by the $\SU(3)$ example in table~\ref{tab:KH}, the same
magnetic flux can have different stability properties for different
boundary conditions.  Thus, the obstruction to flatness alone does not
guarantee the stability of a given magnetic background.

Furthermore, for $\SU(n)$ gauge theories on $T^2/\ZZ_2$ with the
common Cartan twists in eq.~\eqref{eq:z2twists}, we show that the
absence of NO modes guarantees that the common Cartan background under
consideration attains the absolute minimum of the energy.

\subsection{Organization of the paper}

The paper is organized as follows.  Section~\ref{sec:setup} introduces
the orbifold gauge theory and derives a lower bound on the Yang--Mills
energy in terms of the fixed-point data.  Section~\ref{sec:twists}
classifies Cartan twists and constructs compatible magnetic
backgrounds.  In section~\ref{sec:general}, we classify the gauge
bundles, establish the criterion for flatness, and show that the
absolute minimum of the energy coincides with the lower bound.
Section~\ref{sec:vacuumclassification} examines the residual gauge
symmetry, rank preservation, and the moduli space of classical vacua.
In section~\ref{sec:sunclassification}, we apply the general analysis
to $\SU(n)$ gauge theories on $T^2/\ZZ_2$ and $T^2/\ZZ_3$.
Section~\ref{sec:magneticvacua} discusses physical aspects of the
classical vacua, including symmetry breaking induced by magnetic
fields, rank reduction, and the scalar spectrum.
Section~\ref{sec:discussion} discusses possible extensions and
applications of our results and concludes the paper.

In appendix~\ref{app:diskproof}, we derive the disk holonomy
inequality used to obtain the energy lower bound.
Appendix~\ref{app:affine} presents the derivation of the consistency
conditions for Cartan twists.  Appendix~\ref{app:foundations} provides
proofs of the main results concerning the bundle classification,
energy minimization, and vacuum structure.
Appendix~\ref{app:explicitenergies} presents detailed calculations of
minimum energies and properties of the minimizing configurations for
specific gauge groups.  Finally, appendix~\ref{app:spectrum} analyzes
gauge-field fluctuations around critical connections, including the
counting of NO modes and physical massless scalar modes.

\section{Gauge theories on two-dimensional orbifolds}
\label{sec:setup}

We isolate a two-dimensional (2D) sector of a Yang--Mills theory
associated with the compact dimensions on
$\mathcal M_{D-2}\times (T^2/\ZZ_N)$ with $N=2,3$.  We take the
spacetime metric to be the direct sum of the metrics on the two
factors. The background gauge fields depend only on the compact
coordinates and have field strength only in those directions.  A
principal application is to six-dimensional theories $(D=6)$
compactified to four dimensions, but the same 2D Yang--Mills problem
can occur in four dimensions or in eight and higher dimensions, with a
correspondingly different remaining spacetime $\mathcal
M_{D-2}$. Other background fields are set to zero.

A gauge field on the orbifold is specified by its local configuration
and by boundary conditions relating fields at identified points on the
covering plane $\mathbb R^2$. We first define the geometry, the gauge
theory, and these boundary conditions, then explain how the
boundary-condition data constrain the background gauge fields and the
minimum energy of the 2D system. This provides the framework for the
twists and backgrounds constructed in section~\ref{sec:twists}.

\subsection{Compact geometry and space-group relations}
\label{sec:geometry}

Let $u=(u^1,u^2)^\tp$ be dimensionless coordinates on the covering
plane $\mathbb R^2$, where $\tp$ denotes the transpose. The two-torus
$T^2$ is defined by the identifications
\begin{align}
 u\sim u+\ell_1e_1+\ell_2e_2,\qquad
 e_1=(1,0)^\tp,\quad
 e_2=(0,1)^\tp,\qquad
 \ell_1,\ell_2\in\ZZ.
 \label{eq:torusidentification}
\end{align}
Thus, the real coordinates $u^1$ and $u^2$ each have period one. The
physical lengths and angle between the torus cycles corresponding to
$e_1$ and $e_2$ are contained in the metric, rather than in their
coordinate periods. We introduce a complex coordinate
$z=u^1+\tau u^2$, where $\tau=\tau_1+i\tau_2$, $\tau_1\in\mathbb R$,
and $\tau_2>0$. A flat metric with a torus area $\Area$ is
\begin{align}
 \dd s^2=g_{ab}\dd u^a\dd u^b
 =\frac{\Area}{\tau_2}|\dd u^1+\tau\dd u^2|^2,
 \quad
 (g_{ab})=\frac{\Area}{\tau_2}
 \begin{pmatrix}1&\tau_1\\\tau_1&|\tau|^2\end{pmatrix}, \quad
 \det(g_{ab})=\Area^2, 
 \label{eq:torusmetric}
\end{align}
where $a,b=1,2$ label the compact coordinates. With orientation
$\dd u^1\wedge\dd u^2>0$, the volume form is
\begin{align}
 \dvol=\sqrt{\det(g_{ab})}\,\dd u^1\wedge\dd u^2
 =\Area\,\dd u^1\wedge\dd u^2,
 \qquad \int_{T^2}\dvol=\Area\int_{T^2}\dd u^1\wedge\dd u^2=\Area.
 \label{eq:volumeform}
\end{align}

The orbifold additionally identifies $u$ with $\Theta_N u$, where
$\Theta_N$ represents a $2\pi/N$ rotation. It satisfies
$(\Theta_N)^N=I_2={\rm diag}(1,1)$.  For the cases of $N=2,3$,
we define
\begin{align}
 \Theta_2=-I_2\quad(N=2),\qquad\qquad 
 \Theta_3=\begin{pmatrix}0&-1\\1&-1\end{pmatrix}\quad(N=3).
 \label{eq:rotationgeometry}
\end{align}
For $N=2$, the $\pi$ rotation preserves the metric for arbitrary
$\tau$. For $N=3$ we take $\tau=\omega\equiv e^{2\pi i/3}$, so that
$u\to \Theta_3 u$ is equivalent to $z \to \omega z$. In particular,
\begin{align}
 \dd s^2=\frac{2\Area}{\sqrt3}
 \bigl((\dd u^1)^2-\dd u^1\,\dd u^2+(\dd u^2)^2\bigr),\qquad
 \Theta_3^\tp(g_{ab})\Theta_3=(g_{ab}) \quad(N=3).
 \label{eq:z3metric}
\end{align}
Although the local metric and volume form on $T^2/\ZZ_N$ are the same
as on the covering torus $T^2$, the fundamental integration region is
smaller; its area is ${\cal A}_N\equiv\Area/N$.  We keep both the area
and the shape of the compact space fixed throughout.

Denote the translations by $t_j:u \to u+e_j$ and the rotation by
$r:u \to \Theta_Nu$. Together they generate the space group, namely
the coordinate identifications used to construct the
orbifold. Products act from right to left: $st(u)=s(t(u))$. On
$T^2/\ZZ_2$, the generators obey
\begin{align}
  t_1t_2=t_2t_1,\qquad r^2=1,\qquad  rt_jr^{-1}=t_j^{-1}\quad(j=1,2).
 \label{eq:z2spacegroup}
\end{align}
For $T^2/\ZZ_3$, it is useful to introduce three translations and write
\begin{align}
 v_1=e_1,\quad v_2=e_2,\quad v_3=-e_1-e_2,\qquad
 t_j:u \to  u+v_j,\qquad \Theta_3v_j=v_{j+1}.
 \label{eq:z3latticevectors}
\end{align}
The index $j$ is cyclic modulo three, and $t_3=(t_2t_1)^{-1}$ is not an
independent generator. The relations take the symmetric form
\begin{align}
 t_it_j=t_jt_i,\qquad r^3=1,\qquad
 rt_jr^{-1}=t_{j+1},\qquad t_3t_2t_1=1.
 \label{eq:z3spacegroup}
\end{align}
We call eqs.~\eqref{eq:z2spacegroup} and~\eqref{eq:z3spacegroup} the
space-group relations.

An orbifold fixed point is a point on $T^2$ that is invariant under a
nontrivial element of $\mathbb Z_N$. For $N=2,3$, each fixed point is
invariant under the rotation $r$ modulo translations by $t_j$.  We
denote its representative on the covering plane by $p_i$ and write
\begin{align}
p_i=\Theta_N p_i+\ell_{1,i} e_1+\ell_{2,i} e_2,
  \qquad \ell_{1,i},\ell_{2,i}\in\mathbb Z.
  \label{eq:fixedpointdef}
\end{align}
The corresponding space-group element is defined by
\begin{align}
  \gamma_i\equiv t_1^{\ell_{1,i}}t_2^{\ell_{2,i}}r,
  \label{eq:gammaidef}
\end{align}
which satisfies
\begin{align}
\gamma_i p_i=p_i,\qquad \gamma_i^N=1.
\end{align}
The action of $\gamma_i$ is the $2\pi/N$ rotation around $p_i$, and we have 
\begin{align}
\gamma_i(u)
&=p_i+\Theta_N(u-p_i).
\end{align}
There are four inequivalent fixed points for $N=2$ and three for
$N=3$. Their explicit coordinates and the corresponding space-group
elements will be given in section~\ref{sec:twists}.

\subsection{Gauge fields and classical magnetic energy}
\label{sec:gaugefields}

We first take the gauge group to be $G=\SU(n)$ to introduce our
conventions.  In the compact directions the gauge field is the
matrix-valued one-form $A=A_a(u)\dd u^a$, where each $A_a$ is a
Hermitian traceless $n\times n$ matrix. We take the normalization such
that the gauge coupling is absorbed into $A$. The covariant derivative
$D$ and the field strength $F$ are given by
\begin{align}
 D&=\dd-iA,\qquad
 F=\dd A-iA\wedge A=\tfrac12F_{ab}\dd u^a\wedge\dd u^b,
 \label{eq:fielddefinitions}
\end{align}
where $\dd$ is the exterior derivative.  For an adjoint-valued
zero-form $t$, we write $D_A t=\dd t-i[A,t]$.  We also have
\begin{align}
 F_{ab}&=\partial_aA_b-\partial_bA_a-i[A_a,A_b].
\end{align}
We shall also call $A$ a connection; this refers to the same gauge
field written as a one-form.  We also refer to the corresponding field
strength $F$ as the curvature.  Since there is only one independent
field-strength component in 2D, it is convenient to use
\begin{align}
 \Phi\equiv *F=\frac{F_{12}}{\Area},\qquad F=\Phi\,\dvol, 
 \label{eq:magneticfieldscalar}
\end{align}
where the Hodge star $*$ is defined by the metric and orientation in
eqs.~\eqref{eq:torusmetric}--\eqref{eq:volumeform}.  Thus, $\Phi$ is
the magnetic field strength measured in an oriented orthonormal frame,
whereas $F_{12}$ is the corresponding component of $F$ in the
dimensionless coordinates.

For a Hermitian traceless generator $X$, we define its squared norm
$\norm X^2$ by the trace of $X^2$ in the fundamental representation,
namely
\begin{align}
  \norm X^2\equiv\tr_n X^2.
  \label{eq:traceX2}
\end{align}
For example, the Hermitian Cartan generator $H=\diag(1,-1)$ of
$\SU(2)$ has $\norm H^2=2$. The classical energy on the orbifold is
given by
\begin{align}
    V[A]=
\frac{1}{g^2}\int_{T^2/\ZZ_N}\tr_n (F*F)
=    \frac1{g^2}\int_{T^2/\ZZ_N}\norm{\Phi}^2\dvol.
 \label{eq:action}
\end{align}

For a general compact simply connected Lie group $G$, we continue to
use the Hermitian convention for its generators and fix a
positive-definite inner product on its Lie algebra.  We denote the
adjoint action of $h\in G$ by $\Ad_h$, which is given by
$\Ad_h X=hXh^{-1}$ in a matrix representation.  We require the inner
product to be invariant under this action, namely,
\begin{align}
 (\Ad_h X,\Ad_h Y)=(X,Y), 
\end{align}
for any $h\in G$ and Lie algebra generators $X,Y$.  We define the
squared length by $\norm X^2=(X,X)$.  The energy functional for a
general $G$ is then given by the last expression in
eq.~\eqref{eq:action}, with this invariant norm.  For $\SU(n)$, we
take $(X,Y)=\tr_n(XY)$, in accordance with eq.~\eqref{eq:traceX2}.
For simple ADE groups, discussed in
appendix~\ref{app:centralexamples}, we use the normalization in which
every coroot has squared length two.

As a concrete example, embed this compact sector in a six-dimensional
theory on $\mathbb R^{1,3}\times (T^2/\ZZ_N)$. The functional then
gives the four-dimensional potential energy density of a static
gauge-field background on the orbifold.  To fix its normalization, we
take the six-dimensional metric to be
$G_{MN}={\rm diag}(\eta_{\mu\nu},g_{ab})$, where $\eta_{\mu\nu}$ is
the four-dimensional Minkowski metric.  With the conventional
generator normalization $\tr_n(T^AT^B)=\frac12\delta^{AB}$, the action
has the usual component normalization $-F^A_{MN}F^{AMN}/(4g_6^2)$ and
is given by
\begin{align}
 I_6=-\frac1{2g_6^2}\int\dd^4X\,\dd^2u\,
 \sqrt{|\det G|}\,\tr_n F_{MN}F^{MN}, 
 \label{eq:6daction}
\end{align}
where $g_6$ is the six-dimensional gauge coupling and has mass
dimension $-1$.  The indices $M,N$ run over all six spacetime
directions, and $X^\mu$ ($\mu=0,1,2,3$) are the noncompact
coordinates. Here, $F_{MN}$ is the full six-dimensional field
strength, defined with the same convention as in
eq.~\eqref{eq:fielddefinitions}. For a background with $A_\mu=0$ and
no $X^\mu$ dependence, we have $F_{MN}F^{MN}=F_{ab}F^{ab}=2\Phi^2$,
and the integration over the compact coordinates gives the energy
functional in eq.~\eqref{eq:action}.  More precisely, writing $g_6=g$,
the background value of the action is
$I_6=-\int_{\mathbb R^{1,3}}\dd^4X\,V[A]$.  Thus, $V[A]$ in
eq.~\eqref{eq:action} is the four-dimensional potential energy density
and has mass dimension four.

\subsection{Boundary conditions and fixed-point matrices}
\label{sec:boundarydata}

We use the matrix notation for $\SU(n)$ below, but the same boundary
conditions apply to a general gauge group $G$ in a faithful unitary
representation.  The gauge field on a compact space need not be
periodic as a matrix-valued function: fields at identified points may
differ by a gauge transformation. With the convention $D=\dd-iA$, a
smooth change of gauge basis $h(u)\in\SU(n)$ acts as
\begin{align}
A\to A^h\equiv hAh^{-1}-i(\dd h)h^{-1},\qquad F\to F^h\equiv hFh^{-1}.
 \label{eq:gaugetransformation}
\end{align}
For each space-group element $s$, generated by $t_j$ and $r$ in
section~\ref{sec:geometry}, let $\Omega_s(u)\in\SU(n)$ be the matrix
relating the gauge bases at $u$ and $su$.  We require $\Omega_s(u)$ to
be smooth on the covering plane, including at the orbifold fixed
points.  These matrices are called transition functions or twist
matrices. The coordinate identification also transforms the spatial
coordinates. Define its Jacobian by
$(J_s)^b{}_a\equiv\partial(su)^b/\partial u^a$; thus $J_{t_j}=I_2$ and
$J_r=\Theta_N$. The boundary condition on the gauge-field components
is given by
\begin{align}
 (J_s)^b{}_a A_b(su)
 =\Omega_s(u)A_a(u)\Omega_s(u)^{-1}
 -i\bigl(\partial_a\Omega_s(u)\bigr)\Omega_s(u)^{-1}, 
 \label{eq:bc}
\end{align}
where the repeated index $b$ on the left-hand side is summed over.
The matrix acting on the column of covariant components,
such as $A_a$, is $J_s^\tp$.  For a rotation, the Jacobian
$J_s=\Theta_N$ preserves the compact metric, as in
eq.~\eqref{eq:z3metric}.  In an orthonormal frame, the corresponding
transformation is an ordinary spatial rotation acting on the vector
index independently of the gauge rotation $\Omega_s$.  If we have a
scalar field in the fundamental representation $\phi$, it obeys
$\phi(su)=\Omega_s(u)\phi(u)$.

Applying two identifications successively must give the same result as
their product.
We therefore impose the following consistency condition
on the twist matrices, known as the cocycle condition:
\begin{align}
 \Omega_{st}(u)=\Omega_s(tu)\Omega_t(u),\qquad \Omega_1(u)=I.
 \label{eq:cocycle}
\end{align}
We require the cocycle condition to hold exactly in the gauge group
$G$, in particular in $\SU(n)$ for the matrix examples.\footnote{ This
  is in contrast to ${\rm PSU}(n)=\SU(n)/\mathbb Z_n$ bundles, for
  which the $\SU(n)$ lifts of the twist matrices may satisfy the
  cocycle condition only up to elements of $\mathbb Z_n$~\cite{Gersdorff}.} 

Let us introduce the notation
\begin{align}
  T_j(u)\equiv\Omega_{t_j}(u), \qquad R_0(u)\equiv\Omega_r(u).
  \label{eq:TjR0def}
\end{align}
From the cocycle condition, for example, translation commutativity
$t_1t_2=t_2t_1$ in eqs.~\eqref{eq:z2spacegroup}
or~\eqref{eq:z3spacegroup} requires
\begin{align}
 T_1(u+e_2)T_2(u)=T_2(u+e_1)T_1(u).
 \label{eq:translationconsistency}
\end{align}
The rotation and mixed relations in eqs.~\eqref{eq:z2spacegroup}
or~\eqref{eq:z3spacegroup} impose further conditions on $T_j$ and
$R_0$ by the same rule. The explicit formulae can be found in
appendix~\ref{app:affine}.

A change of gauge basis by a function $h$ transforms the twists,
besides the gauge field shown in eq.~\eqref{eq:gaugetransformation},
as
\begin{align}
\Omega_s(u)\to \Omega'_s(u)=h(su)\Omega_s(u)h(u)^{-1}.
 \label{eq:gaugechange}
\end{align}
This operation is also called a change of trivialization.  In general,
$\Omega'_s(u)$ changes from $\Omega_s(u)$, and also $h(u)$ and $h(su)$
need not be identical.  Thus, it changes the presentation of the
boundary conditions and the gauge field without changing the
underlying gauge bundle with its connection.  In contrast, a gauge
transformation within one fixed presentation must satisfy
$h(su)\Omega_s(u)=\Omega_s(u)h(u)$ for any space-group element
$s$, so that the twists remain unchanged.

For example, consider two sets of constant twists related by a
coordinate-dependent change of gauge basis.  Both sets of twists admit
a configuration with $A=0$.  However, the change of gauge basis
generally transforms $A=0$ into a nonzero gauge potential.  Thus,
setting $A=0$ independently in the two presentations can give
physically distinct flat connections whose holonomies around the torus
cycles have different eigenvalues, even though the underlying gauge
bundle is the same.

For each fixed point $p_i$, we define the fixed-point matrix
associated with the space-group element $\gamma_i$ in
eq.~\eqref{eq:gammaidef} by
\begin{align}
  P_i\equiv\Omega_{\gamma_i}(p_i).  
\end{align}
Since $\gamma_i(p_i)=p_i$ and $\gamma_i^N=1$, the cocycle condition in
eq.~\eqref{eq:cocycle} implies $P_i^N=I$.  Under the change of
trivialization in eq.~\eqref{eq:gaugechange}, the fixed-point matrix
transforms by conjugation:
\begin{align}
  P_i \to  P_i'=h(p_i)P_i h(p_i)^{-1}.
  \label{eq:piconjug}
\end{align}
The fixed-point matrix $P_i$ specifies the gauge rotation associated
with the local $2\pi/N$ rotation about $p_i$.

From eq.~\eqref{eq:piconjug}, the basis-independent information
contained in $P_i$ is the conjugacy class $\cC_i$, which is defined by
\begin{align}
  \cC_i=[P_i]=\{hP_ih^{-1}:h\in G\} .
\end{align}
In $\SU(n)$, this is specified by the eigenvalues of $P_i$ and their
multiplicities.  In the following sections, for a fixed set of
boundary conditions, we vary all smooth gauge fields compatible with
them, to examine vacuum structure.  Here, smoothness is required on
the covering plane, including the orbifold fixed points.  We will show
that the conjugacy classes $\cC_i$ at the labeled fixed points
determine the minimum classical energy of Yang--Mills theories on
$T^2/\ZZ_N$.

\subsection{Boundary holonomy and the energy bound for smooth gauge
  fields}
\label{sec:energyoverview}

In this subsection, we discuss nontrivial constraints on the minimum
energy in pure Yang--Mills theory on $T^2/\ZZ_N$.  We assume that the
gauge fields are smooth on the covering plane and that the energy
comes entirely from the bulk Yang--Mills action.  Even without
localized sources or localized terms in the energy functional, the
boundary conditions can require a strictly positive minimum energy.

As seen below, for a smooth connection, the energy on the orbifold is
identified as a limit of the energy on a disk.  The energy bound is a
straightforward consequence of nontrivial holonomies along the
boundary of the disk. In addition, the fixed-point matrices discussed
in the previous subsection constrain possible holonomies. As a result,
we can obtain a nontrivial bound on minimum energies depending on
$P_i$.

First, we show the energy bound on a disk.  Let us consider
Yang--Mills theories on a smooth disk $D$, whose physical area
is denoted by $|D|$. The boundary of the disk is $\partial D$.  For a
closed path $\gamma$ contained in a single gauge patch, namely a
region where a smooth gauge basis can be chosen, the corresponding
holonomy, or Wilson-loop matrix, is
$W_\gamma=\mathcal P\exp(i\oint_\gamma A)$, where $\mathcal P$ denotes
path ordering, and $A$ is the connection one-form.\footnote{If the
  path crosses between patches, transition functions must also be
  included.}  Let $d_G$ denote the bi-invariant distance on $G$
induced by the same invariant inner product on its Lie algebra as in
the energy functional in eq.~\eqref{eq:action}.  We use
$d_G(I,W_\gamma)$ to express the distance between $I$ and $W_\gamma$.
In $\SU(n)$, it can be written as
\begin{align}
  d_G(I,W_\gamma)^2=
  \min_{\substack{X=X^\dagger,\ \tr_n X=0\\e^{iX}=W_\gamma}}\tr_n X^2.
  \label{eq:groupdistance}
\end{align}
The corresponding relation for compact connected $G$ is discussed in
appendix~\ref{app:diskAbelian}.
Thus, the distance quantifies how far the holonomy $W_\gamma$ lies
from the identity in $G$.

With this definition, we can show that a nontrivial boundary holonomy
requires a nonzero amount of field strength in its interior
\cite{Sengupta1998Inequality,LevyNorris2006}:
\begin{align}
  d_G(I,W_{\partial D})\le\int_D\norm{\Phi}\dvol
  \le\left(|D|\int_D\norm{\Phi}^2\dvol\right)^{1/2}.
  \label{eq:disk}
\end{align}
In appendix~\ref{app:diskproof}, we show the derivation of
eq.~\eqref{eq:disk} using the radial gauge.
The derivation requires neither the Yang--Mills equations nor
any commutativity assumption on the field strength at different
points.

\begin{figure}[t]
    \centering
    \includegraphics[width=0.95\textwidth]{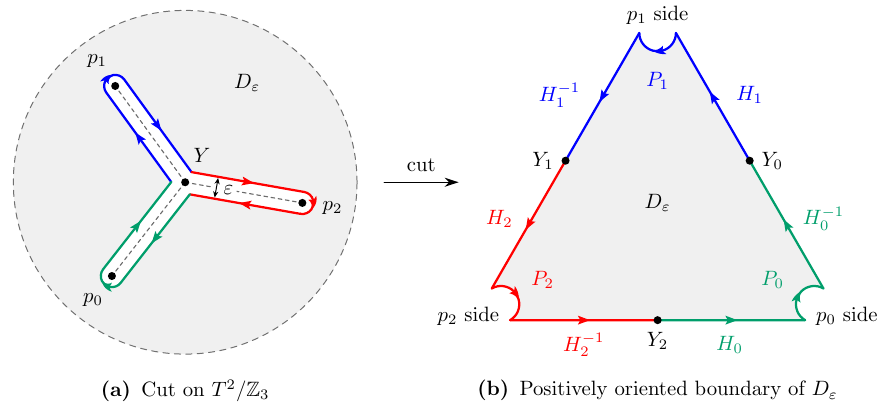}
    \caption{\small Cutting $T^2/\mathbb Z_3$ along a tree and tracing
      the boundary holonomy. (a) The shaded region is the complement
      $D_\varepsilon$ of a thin neighborhood of the tree connecting
      the three fixed points to a point $Y$ in the bulk. The dashed
      outer circle is not a physical boundary.  (b) An
      orientation-preserving schematic representation of
      $D_\varepsilon$ as a disk. The arrows follow its positively
      oriented boundary. The points $Y_0,Y_1,Y_2$ approach the same
      point $Y$ as $\varepsilon\to0$. The labels $H_i$, $H_i^{-1}$, and
      $P_i$ denote the limiting transport factors, not the transports
      along the finite-width boundary segments. The triangular shape
      is purely schematic.}
    \bigskip
    \label{fig:cut-holonomy}
\end{figure}

We now apply the inequality in eq.~\eqref{eq:disk} to the orbifold
$T^2/\ZZ_N$ $(N=2,3)$.  The underlying topological space of each
orbifold considered here is a sphere. We choose a point $Y$ in the
bulk and connect it to each fixed point $p_i$ by a path, with the
paths intersecting only at $Y$.  Together they form a tree
$\mathcal T$ on the sphere. Let $\mathcal N_\varepsilon(\mathcal T)$
be a thin closed neighborhood of the tree, including small
neighborhoods of its vertices.  We define $D_\varepsilon$ as the
region obtained by subtracting the interior of
$\mathcal N_\varepsilon(\mathcal T)$ from the orbifold, where
$\varepsilon$ denotes the width of the neighborhood.  Since the
neighborhood of a tree on a sphere is a disk, its complement
$D_\varepsilon$ is also a disk. The construction is illustrated for
$N=3$ in figure~\ref{fig:cut-holonomy}(a).  All fixed points lie in
the removed region, and both the metric and the connection are smooth
on $D_\varepsilon$. This disk is contractible, so it admits a single
smooth gauge basis.

As the width of the removed neighborhood $\varepsilon$ tends to zero,
we have
\begin{eqnarray}
  |D_\varepsilon|\longrightarrow{\mathcal A}_N,\qquad 
  \frac{1}{g^2}\int_{D_\varepsilon}\norm{\Phi}^2\dvol
  \longrightarrow V[A].
\end{eqnarray}
Since the gauge field is smooth, its energy density is bounded on the
orbifold, including near the fixed points.  The energy contribution
from the shrinking neighborhood of the cut tree therefore vanishes.

To determine the limiting holonomy along $\partial D_\varepsilon$, let
us first consider a small positively oriented loop $c_i$ around a
fixed point $p_i$ on the orbifold. Its lift $\widetilde c_i$ to the
covering plane starts at a point $u$ close to $p_i$ and ends at
$\gamma_i u$, where $\gamma_i$ is the local rotation defined in
eq.~\eqref{eq:gammaidef}.  The inverse twist identifies the endpoint
of the lifted path with its starting point. As $c_i$ shrinks, the
length of $\widetilde c_i$ tends to zero, so its parallel transport in
a smooth gauge basis tends to $I$.  The holonomy of the positively
oriented loop is therefore
\begin{align}
  W_{c_i}=\Omega_{\gamma_i}(u)^{-1}
  \mathcal P\exp\!\left(i\int_{\widetilde c_i}A\right)
  \xlongrightarrow{\;\; \varepsilon\to0 \;\;} P_i^{-1}.
  \label{eq:smallloopholonomy}
\end{align}
Unlike a shrinking loop around a point in the bulk, a shrinking loop
around an orbifold fixed point can therefore have a nontrivial
holonomy even for a smooth connection. The holonomy of the oppositely
oriented loop approaches $P_i$.

We now follow the boundary of the disk, as illustrated in
figure~\ref{fig:cut-holonomy}(b) and examine the corresponding
holonomy.  The positive orientation of the disk boundary is opposite
to that of the boundary of the removed neighborhood.  In particular,
the boundary passes around each fixed point in the negative direction.
Let $H_i$ denote the parallel transport determined by a connection $A$
along the path in the tree from $Y$ to $p_i$, expressed using the
gauge bases at its two ends. In the limit $\varepsilon\to0$, the two
sides of each cut approach the same path traversed in opposite
directions, so their parallel transport matrices approach $H_i$ and
$H_i^{-1}$, respectively.  The limiting transport associated with an
excursion from $Y$ around $p_i$ and back to $Y$ is thus
\begin{eqnarray}
  Q_i[A]\equiv H_i^{-1}P_iH_i\in\cC_i.
  \label{eq:Qidef}
\end{eqnarray}
For the $N=3$ example in figure~\ref{fig:cut-holonomy}(b), we take
$Y_0$ as the starting point of the boundary path. The points
$Y_0,Y_1,Y_2$ approach the same point $Y$ in the original orbifold as
$\varepsilon\to0$.  The boundary visits the fixed points in the order
$1,2,0$. Since transport matrices act from right to left, its limiting
holonomy, expressed in the original gauge basis at $Y$, is
\begin{eqnarray}
  W_{\mathcal T}[A]
  =H_0^{-1}P_0H_0\,H_2^{-1}P_2H_2\,H_1^{-1}P_1H_1 =Q_0[A]Q_2[A]Q_1[A].
\end{eqnarray}
The analogous construction for $N=2$ gives a product of four such
factors. In general, $W_{\mathcal T}[A]=\prod_i Q_i[A]$ holds, with the
ordering determined by the boundary path. The matrices $H_i$ depend on
the connection, but the conjugacy classes $\cC_i$ of the factors
$Q_i[A]$ are fixed by the boundary conditions. At finite $\varepsilon$
the transports on the two sides of a cut are not generally inverses of
each other; the above expression is obtained only in the limit
$\varepsilon\to0$.

Applying eq.~\eqref{eq:disk} to $D_\varepsilon$ and taking the limit
$\varepsilon\to0$ for each fixed smooth connection, we obtain
\begin{eqnarray}
  d_G\left(I,\prod_iQ_i[A]\right)^2\leq g^2\mathcal A_N V[A].
  \label{eq:dgleqg2AV}
\end{eqnarray}
To obtain a lower bound that depends only on the prescribed boundary
conditions, we minimize the distance over all representatives of the
local conjugacy classes ${\cal C}_i$. This yields
\begin{align}
  \delta_G\equiv\min_{Q_i\in\cC_i}
  d_G\!\left(I,\prod_iQ_i\right),
  \qquad 
  \frac{\delta_G^2}{g^2\mathcal A_N}
  \leq \frac{d_G\left(I,\prod_iQ_i[A]\right)^2}{g^2\mathcal A_N}
  \leq  V[A].
  \label{eq:bound}
\end{align}
Since the conjugacy classes are compact and the distance function is
continuous, there exists a choice of representatives $Q_i\in\cC_i$
that attains the minimum defining $\delta_G$.  In this minimization,
the relative conjugations are allowed to vary independently.
For the lower bound, we need not assume that every such choice is realized by the parallel transports of a compatible connection. For every compatible connection,
the distance appearing in eq.~\eqref{eq:dgleqg2AV} is no smaller than
$\delta_G$. Hence eq.~\eqref{eq:bound} holds for every smooth gauge
field compatible with the prescribed boundary conditions.  We define
$V_{\min}$ as the infimum of $V[A]$ over all smooth connections
compatible with the prescribed boundary
conditions. Equation~\eqref{eq:bound} then gives
\begin{align}
  \frac{\delta_G^2}{g^2\mathcal A_N} \leq   V_{\rm min}.
  \label{eq:bound_min}
\end{align}

In general, for conjugation-invariant subsets $A,B\subset G$, the
identity $ab=b(b^{-1}ab)$ gives $AB\subseteq BA$.  Exchanging $A$ and
$B$ gives the reverse inclusion, and hence $AB=BA$.  Thus, products of
conjugacy classes are independent of their ordering, and the order of
the factors does not affect the minimization defining $\delta_G$. This
does not imply that the transported matrices $Q_i[A]$ commute for a
given connection.  For later use, we take the product in the order
$(0,1,3,2)$ for $N=2$ and $(0,2,1)$ for $N=3$, with the labeling
introduced in section~\ref{sec:twists}.

If $\delta_G>0$, no gauge field compatible with the boundary
conditions can have $F=0$ everywhere. A background configuration that
attains the lower bound in eq.~\eqref{eq:bound} is consequently an
absolute minimum, including variations in all non-Abelian directions.
The inequality alone, however, does not ensure saturation.
A related minimization problem for the supremum norm of the
curvature on a genus-zero surface with prescribed boundary
holonomies was studied in ref.~\cite{Entov2001}.

In the next section, we construct explicit twists within a common
Cartan subgroup and compatible magnetic backgrounds.  These
backgrounds give an upper bound for prescribed fixed-point classes in
section~\ref{sec:fieldsattaining}. Section~\ref{sec:boundsaturation}
allows more general twists and constructs a connection attaining
eq.~\eqref{eq:bound}.

\section{Cartan twists and magnetic backgrounds}
\label{sec:twists}

In this section, we construct twist matrices that accommodate a
constant magnetic field on $T^2/\ZZ_N$. We first solve the consistency
conditions explained in section~\ref{sec:boundarydata} for a class of
diagonal twists and derive the associated fixed-point matrices. We
then discuss a particular Cartan gauge field configuration compatible
with the obtained twists and describe the other fields allowed by the
same twists.  The twists determine which fields can be compared in the
energy minimization of section~\ref{sec:general}.

\subsection{Classification of twists within the Cartan ansatz}
\label{sec:cartanansatz}

We choose a common maximal torus for all the twist matrices. For
$\SU(n)$, this means that, in one gauge basis, all the twists are
simultaneously diagonal.  The Hermitian generators of this torus form
the Cartan subalgebra $\mathfrak t_H$, which for $\SU(n)$ is the space
of diagonal traceless Hermitian matrices. Let us write $T_j$ and $R_0$
given in eq.~\eqref{eq:TjR0def} as
\begin{align}
  T_j(u)=e^{2\pi i f_j(u)},\qquad R_0(u)=e^{2\pi i\rho(u)},
  \label{eq:affineansatz}
\end{align}
where $f_j(u)$ and $\rho(u)$ are elements of $\mathfrak t_H$.  We take
the exponents to be constant plus linear functions of the
dimensionless coordinates and write
\begin{align}
  f_j=a_j+b_{j1}u^1+b_{j2}u^2\quad(j=1,2),\qquad
  \rho=c+d_1u^1+d_2u^2, 
  \label{eq:affinecoefficients}
\end{align}
where the coefficients $a_j$, $b_{jl}$, $c$, and $d_l$ also lie in
$\mathfrak t_H$. In the $T^2/\ZZ_3$ case, the twist for $t_3$ follows
from the relation among the three translations,
$T_3(u+e_1+e_2)T_2(u+e_1)T_1(u)=I$.

The translations $t_1$ and $t_2$ commute. The corresponding cocycle
condition in eq.~\eqref{eq:translationconsistency} gives the
constraints on the exponents in eq.~\eqref{eq:affineansatz}.  To see
this, take the difference of the exponents,
\begin{align}
  f_1(u+e_2)-f_1(u)-\bigl(f_2(u+e_1)-f_2(u)\bigr)=b_{12}-b_{21}. 
  \label{eq:affinetranslationdifference}
\end{align}
The equality in eq.~\eqref{eq:translationconsistency} holds precisely
when
\begin{align}
  e^{2\pi iK}=I, \qquad {\rm where} \qquad K\equiv b_{21}-b_{12}.\label{eq:fluxquantization}
\end{align}
In the fundamental representation of $\SU(n)$ this means
\begin{align}
  K=\diag(k_1,\ldots,k_n),\qquad k_\ell\in\ZZ\quad(\ell=1,\ldots,n),
  \qquad\sum_{\ell=1}^n k_\ell=0.
  \label{eq:integerflux}
\end{align}
The last relation is a consequence of $K\in {\mf t}_H$.

For a maximal torus $T$ of $G$, the generators of gauge rotations that
close at angle $2\pi$ form the cocharacter lattice. For a compact
simply connected $G$, the cocharacter lattice coincides with the
coroot lattice, which is generated by the simple coroots.  In our
Hermitian convention, the coroot lattice is given by\footnote{A
  generator $L$ defines a homomorphism $\U(1)\to T$. Its pairing with
  each electric weight $w$ obeys $w(L)\in\ZZ$, and magnetic charges
  are labeled by these homomorphisms up to Weyl
  transformations~\cite{HorvathyORaifeartaighRawnsley1988}. In
  Goddard--Nuyts--Olive duality this lattice is the electric weight
  lattice allowed by the global form of the dual
  group~\cite{GukovWittenRamification}. For $G=\SU(n)$, whose dual is
  $\SU(n)/\ZZ_n$, this lattice is also called the \emph{magnetic root
    lattice} in the discussion of line
  operators~\cite{AharonySeibergTachikawa2013}.  Here we use the
  coroot lattice to describe the flux quantization in the common
  Cartan ansatz, without invoking a dual gauge description.}
\begin{align}
  \Lambda_{\rm cr}
  =\{L\in\mathfrak t_H:e^{2\pi iL}=I\}.
  \label{eq:cocharacter}
\end{align}
For $\SU(n)$, elements of $\Lambda_{\rm cr}$ are the traceless integer
diagonal matrices in eq.~\eqref{eq:integerflux}. Thus, within the
common Cartan ansatz, the cocycle condition in
eq.~\eqref{eq:translationconsistency} requires $K\in\Lambda_{\rm cr}$.

A change of gauge basis given by $h(u)=e^{2\pi i\chi(u)}$ with
$\chi(u) \in {\mf t}_H$ adds $\chi(u+e_j)-\chi(u)$ to $f_j(u)$, modulo
$\Lambda_{\rm cr}$.  The two translation differences of $\chi$ cancel
in eq.~\eqref{eq:affinetranslationdifference}, so $K$ is invariant
under such changes of gauge basis that preserve the form in
eq.~\eqref{eq:affinecoefficients}.
Different choices of $K$ can nevertheless give 
the same conjugacy class at every labeled fixed point and hence
describe the same gauge bundle over the orbifold, including its
fixed-point boundary conditions, as shown in
section~\ref{sec:equivalenttwists}.  The corresponding gauge fields
constructed in section~\ref{sec:magneticbackgrounds} can have
different energies.

In appendix~\ref{app:affine}, we solve all the cocycle conditions
related to the remaining rotation and mixed space-group relations and
use changes of gauge basis to obtain the twists below. We would like
to stress that these forms exhaust the ansatz in
eq.~\eqref{eq:affinecoefficients}.

\subsection{Cartan twists on \texorpdfstring{$T^2/\ZZ_2$}{T2/Z2}}

For $N=2$, the change of basis removes the symmetric part of $b_{ja}$
and the terms $d_a u^a$ in the rotation exponent. The remaining
parameters in the solution of appendix~\ref{app:affine} are $K$,
$L_0=2c$, and $L_j=2a_j+d_j-b_{jj}$ for $j=1,2$: 
\begin{align}
  T_1(u)=e^{\pi i(L_1-Ku^2)},\qquad
  T_2(u)=e^{\pi i(L_2+Ku^1)},\qquad R_0(u)=R_0=e^{\pi iL_0}, 
  \label{eq:z2twists}
\end{align}
where $K,L_0,L_1,L_2\in \Lambda_{\rm cr}$.  The latter three set the
constant rotation and translation phases, and $R_0(u)$ is a constant
matrix. Each $L_i$ can be taken modulo $2\Lambda_{\rm cr}$ in
eq.~\eqref{eq:z2twists}.

Using the twist matrices in eq.~\eqref{eq:z2twists}, we construct the
rotation twists around the fixed points. For $\Theta_2=-I_2$, the
fixed-point condition in eq.~\eqref{eq:fixedpointdef} is
$2p_i=\ell_{1,i}e_1+\ell_{2,i}e_2$.  The four inequivalent fixed
points and their corresponding space-group elements $\gamma_i$
$(i=0,1,2,3)$ can be represented by
\begin{align}
     \label{eq:z2fixedpoints}
  p_0&=(0,0), &&p_1=(1/2,0), &&p_2=(0,1/2), &&p_3=(1/2,1/2), \\
  \gamma_0&=r, &&\gamma_1=t_1r, &&\gamma_2=t_2r, &&\gamma_3=t_1t_2r.
     \label{eq:z2points}
\end{align}
The space-group elements obey
\begin{align}
  \gamma_0\gamma_1\gamma_3\gamma_2=1.
  \label{eq:gamma0132}
\end{align}
The $\pi$ rotation twists around $p_i$ are denoted by
$R_i(u)\equiv \Omega_{\gamma_i}(u)$. From the cocycle condition in
eq.~\eqref{eq:cocycle}, we find
\begin{align}
  R_1(u)&=T_1(-u)R_0(u)=e^{\pi i(L_0+L_1+Ku^2)}, \\
  R_2(u)&=T_2(-u)R_0(u)=e^{\pi i(L_0+L_2-Ku^1)}, \\
  R_3(u)&=T_1(e_2-u)T_2(-u)R_0(u)=e^{\pi i[L_0+L_1+L_2+K(-u^1+u^2-1)]}.
\end{align}
As the space-group relation in eq.~\eqref{eq:gamma0132} implies, we
have
\begin{align}
  R_0(-u)R_1(e_1+u)R_3(e_2-u)R_2(u)=I.
  \label{eq:z2shiftedidentity}
\end{align}

Finally, we discuss fixed-point matrices $P_i$. From the explicit forms of
$R_i(u)$ and the relation $P_i=R_i(p_i)$, we obtain
\begin{align}
  P_0=e^{\pi iL_0},\qquad P_1=e^{\pi i(L_0+L_1)},\qquad
  P_2=e^{\pi i(L_0+L_2)},\qquad P_3=e^{\pi i(L_0+L_1+L_2-K)}.
                                \label{eq:z2isotropy}
\end{align}
The eigenvalues of each $P_i$ lie in $\{1,-1\}$.
Following the ordering of the holonomy product discussed in
section~\ref{sec:energyoverview}, 
we denote the corresponding product of the fixed-point matrices $P_i$
by $\Pi_N$.  For $N=2$, we obtain
\begin{align}
  \Pi_2\equiv P_0P_1P_3P_2=e^{-\pi iK},
  \label{eq:z2fixedproduct}
\end{align}
which can differ from the identity even though the cocycle is exact.

\subsection{Cartan twists on \texorpdfstring{$T^2/\ZZ_3$}{T2/Z3}}
\label{sec:z3cartantwists}

For $N=3$, the rotation cycles the three translation vectors in
eq.~\eqref{eq:z3latticevectors}. Thus, $T_2$ and $T_3$ are expressed
in terms of $T_1$ and $R_0$.  The change of gauge basis in
appendix~\ref{app:affinez3} gives
\begin{align}
 T_1(u)&=C e^{-\pi i K(u^2+1/3)},&
 T_2(u)&=C e^{\pi i K(u^1-1/3)},\nonumber\\
 T_3(u)&=C e^{-\pi i K(u^1-u^2+1/3)},&
 R_0(u)&=R , 
 \label{eq:z3twists}
\end{align}
where $K=b_{21}-b_{12}\in\Lambda_{\rm cr}$. The constant matrix $R$ is
the gauge rotation at the origin, and $C$ is the common constant phase
after the $K$-dependent offsets have been written explicitly. In the
chosen Cartan subgroup they take the form $C=e^{2\pi iL/3}$ and
$R=e^{2\pi iJ/3}$, where $L$ and $J$ belong to the coroot lattice
$\Lambda_{\rm cr}$ and are defined modulo $3\Lambda_{\rm cr}$. In
particular, $C^3=R^3=I$.

We derive the rotation twists around the fixed points.  The
fixed-point condition on $T^2/\ZZ_3$ in eq.~\eqref{eq:fixedpointdef}
is $(I_2-\Theta_3)p_i=\ell_{1,i}e_1+\ell_{2,i}e_2$. The two components
on the left are $p_i^1+p_i^2$ and $-p_i^1+2p_i^2$.  Since
$\det(I_2-\Theta_3)=3$, there are three inequivalent fixed points.  We
may represent them by the lattice shifts
$(\ell_{1,i},\ell_{2,i})=(0,0),(1,1),(1,0)$.  The corresponding
solutions and rotations are
\begin{align}
 \label{eq:z3fixedpoints}
 p_0&=(0,0),&&p_1=(1/3,2/3),&&p_2=(2/3,1/3),\\
 \gamma_0&=r,&&\gamma_1=t_1t_2r,&&\gamma_2=t_1r .
 \label{eq:z3points}
\end{align}
As on $T^2/\ZZ_2$, we first form $R_i(u)=\Omega_{\gamma_i}(u)$ at a
general point. With $R_0(u)=R$, the cocycle condition in
eq.~\eqref{eq:cocycle} gives
\begin{align}
 R_1(u)&=T_1(\Theta_3u+e_2)T_2(\Theta_3u)R
        = C^2R\,e^{-\pi iK(u^1-1/3)},\nonumber\\
 R_2(u)&=T_1(\Theta_3u)R
        = CR\,e^{-\pi iK(u^1-u^2+1/3)} .
 \label{eq:z3p1twist}
\end{align}
In the first line direct multiplication gives $u^1+5/3$ in the
exponent in place of $u^1-1/3$. The two give the same matrix since
$e^{-2\pi iK}=I$. As $\gamma_2\gamma_1u=\Theta_3^2u$ and
$\gamma_1u=e_1+e_2+\Theta_3u$, the relation $\gamma_0\gamma_2\gamma_1=1$
requires
\begin{align}
 R_0(\Theta_3^2u)\,R_2(e_1+e_2+\Theta_3u)\,R_1(u)=I .
 \label{eq:z3shiftedidentity}
\end{align}
The two $K$-dependent exponents cancel on the left-hand side of the
above, and the remaining factor is $C^3R^3=I$. Evaluating each matrix
at its own fixed point gives the fixed-point matrices:
\begin{align}
 P_0=R,\qquad P_1=C^2R,\qquad P_2=CR e^{-2\pi iK/3},\qquad
\Pi_3\equiv  P_0P_2P_1=e^{-2\pi iK/3}.
 \label{eq:z3isotropy}
\end{align}
The eigenvalues of each $P_i$ lie in $\{1,\omega,\omega^2\}$ since
$P_i^3=I$.  A nonidentity product $\Pi_3=e^{-2\pi iK/3}$ in
eq.~\eqref{eq:z3isotropy} is compatible with the space-group relation
in eq.~\eqref{eq:z3shiftedidentity}.

\subsection[Compatible gauge fields]{Compatible configurations of gauge fields}
\label{sec:magneticbackgrounds}

Under a translation, the boundary condition in eq.~\eqref{eq:bc} reads
\begin{align}
   A_a(t_ju)
 =T_j(u)A_a(u)T_j(u)^{-1}
  -i\bigl(\partial_aT_j(u)\bigr)T_j(u)^{-1}.
  \label{eq:bctrans}
\end{align}
For the twists in eqs.~\eqref{eq:z2twists} and~\eqref{eq:z3twists},
the inhomogeneous terms $-i(\partial_aT_j)T_j^{-1}$ are
$-\pi K\delta_{a2}$ for $j=1$ and $+\pi K\delta_{a1}$ for $j=2$.  For
a general field the first term on the right of eq.~\eqref{eq:bctrans}
also conjugates $A_a$. Here, we discuss gauge-field configurations,
namely connections, consistent with the boundary conditions. We first
focus on Cartan-valued gauge fields and then consider more general
configurations.

Let $\bar A_K$ be a Cartan-valued connection. On the covering plane,
we take
\begin{align}
 \bar A_K=-\frac{2\pi}{N}K\alpha,\qquad
 \alpha\equiv\frac{N}{2}(u^1\dd u^2-u^2\dd u^1).
 \label{eq:magneticpotential}
\end{align}
It is compatible with the twists in eqs.~\eqref{eq:z2twists}
and~\eqref{eq:z3twists}; since $\bar A_K$ commutes with all the twist
matrices, its boundary conditions reduce to
\begin{align}
 \bar A_{K,a}(u+e_1)-\bar A_{K,a}(u)&=-\pi K\delta_{a2},\nonumber\\
 \bar A_{K,a}(u+e_2)-\bar A_{K,a}(u)&=\pi K\delta_{a1},\nonumber\\
 (\Theta_N)^b{}_a\bar A_{K,b}(\Theta_Nu)&=\bar A_{K,a}(u),
 \label{eq:backgroundcompatibility}
\end{align}
where $\delta_{ab}$ is the Kronecker delta.
The first two relations follow by translating the coordinates in
eq.~\eqref{eq:magneticpotential}.
The last line holds because $u^1\dd u^2-u^2\dd u^1$ is invariant
under $\Theta_N$ with $\det\Theta_N=1$ and the rotation twist is
constant. 

We write the field strength obtained from the connection $\bar A_K$ as
$\bar F_K$.  The commutator term in $\bar F_K$
vanishes. Differentiating eq.~\eqref{eq:magneticpotential} and using
the volume form in eq.~\eqref{eq:volumeform}, we obtain 
\begin{align}
  \bar F_K
  &=-2\pi K\,\dd u^1\wedge\dd u^2,\qquad
    \bar\Phi_K\equiv *\bar F_K=-bK,\quad {\rm where} \quad b\equiv2\pi /\Area.
 \label{eq:cartanflux}
\end{align}
On the covering torus, the flux is given by
\begin{align}
 \int_{T^2}\bar F_K&=-2\pi K.
\end{align}
Thus, $-K$ gives the flux in units of $2\pi$, and we call $K$ the flux
matrix of $\bar A_K$. Under a general change of basis the conjugating
matrix can vary from point to point inside the integral.  The energy
is gauge invariant because it involves the norm of the field strength
at each point. To express the energy on the orbifold of area
$\mathcal A_N=\Area/N$, define
\begin{align}
 V_N\equiv\frac{2\mathcal A_N b^2}{g^2}=\frac{8\pi^2}{Ng^2\Area}.
 \label{eq:units}
\end{align}
Substituting the field in eq.~\eqref{eq:action}, we have
\begin{align}
 V[\bar A_K]=\frac{\mathcal A_N b^2}{g^2}\norm{K}^2
            =\frac12\norm{K}^2V_N .
 \label{eq:magnetic}
\end{align}
Combining eqs.~\eqref{eq:z2fixedproduct}
and~\eqref{eq:z3isotropy} with
eq.~\eqref{eq:cartanflux}, we find
\begin{align}
 \Pi_N=e^{-2\pi iK/N}
 =e^{i\mathcal A_N\bar\Phi_K}.
 \label{eq:productflux}
\end{align}
Thus, within the common Cartan construction,
the product of the fixed-point matrices is directly
related to the magnetic flux through the orbifold.
This relation will be useful in constructing magnetic
backgrounds with prescribed fixed-point data in
section~\ref{sec:general}.

Since both $\dd\bar\Phi_K$ and $[\bar A_K,\bar\Phi_K]$ vanish,
$\bar A_K$ satisfies the Yang--Mills equation
\begin{align}
 \bar D\bar\Phi_K
 =\dd\bar\Phi_K-i[\bar A_K,\bar\Phi_K]=0,
\end{align}
where $\bar D$ denotes the exterior covariant derivative
acting on adjoint-valued forms. 
The connection is flat for $K=0$ and has positive
energy for $K\ne0$.
 
Keeping the twist matrices fixed, we consider a finite deformation of the
gauge field configuration. Subtracting eq.~\eqref{eq:bc} for
$\bar A_K$ from the same equation for any compatible $A$ gives
\begin{align}
 A=\bar A_K+a,\qquad
 (J_s)^b{}_a a_b(su)=\Omega_s(u)a_a(u)\Omega_s(u)^{-1}, 
 \label{eq:homogeneousfluctuation}
\end{align}
where $a=a_a(u)\dd u^a$ is a fluctuation or a deformation from $\bar A_K$.   Conversely, adding any
smooth one-form $a$ valued in the gauge Lie algebra obeying this
homogeneous condition gives another compatible field. For $G=\SU(n)$,
each $a_a$ is Hermitian and traceless.  Its amplitude can be
finite. The full field strength is
\begin{align}
 F[A]=\bar F_K+\bar D a-i\,a\wedge a,\qquad 
 \bar D a=\dd a-i(\bar A_K\wedge a+a\wedge\bar A_K).
 \label{eq:finitecurvature}
\end{align}
In components, the term quadratic in $a$
contributes $-i[a_1,a_2]$ to $F_{12}$. The commutator of two off-diagonal generators
can be a diagonal generator. 
Thus, a finite deformation can change even the diagonal part of the
field strength.

For example, if
$\Omega_s(u)=\diag(e^{i\theta_{s,1}(u)},\ldots,e^{i\theta_{s,n}(u)})$,
the $(\ell,m)$ component with $\ell\ne m$ obeys
\begin{align}
 (J_s)^b{}_a a_b^{\ell m}(su)
 =e^{i(\theta_{s,\ell}(u)-\theta_{s,m}(u))}\,a_a^{\ell m}(u).
 \label{eq:offdiagonalbc}
\end{align}
The phase constrains its spatial dependence. Hermiticity fixes the
opposite component by $a_a^{m\ell}=(a_a^{\ell m})^*$.  In particular,
we may choose a sufficiently small region $U$ away from the orbifold
fixed points, such that its distinct images under the space group do
not overlap.  An arbitrary smooth deformation $a$ compactly supported
inside $U$ can be extended to these images using the boundary
condition in eq.~\eqref{eq:homogeneousfluctuation}, and set to zero
elsewhere.  The cocycle condition ensures the consistency of this
extension.

Thus, even when all twist matrices belong to a common Cartan subgroup,
the compatible gauge fields need not be Cartan-valued.  The energy
lower bound in eq.~\eqref{eq:bound} applies to all these fields.  The
Cartan configuration $\bar A_K$ is one stationary field among them.
To decide whether it is an absolute minimum, we must compare its
energy with that of every smooth field obeying the same twists,
including the non-Cartan deformations above. We examine this
variational problem in the next section.

\section{Determining the classical vacuum energy}
\label{sec:general}

We now investigate the minimum energy for a given set of twist
matrices on $T^2/\ZZ_N$ with $N=2,3$. The twists obey the cocycle
condition in the compact simply connected gauge group $G$.  We use
$V_{\min}$ as defined in eq.~\eqref{eq:bound_min}.

To determine the absolute minimum, we compare the energy lower bound
of section~\ref{sec:energyoverview} with the energies of connections
constructed using the Cartan twists of
section~\ref{sec:magneticbackgrounds}.  We then extend our analysis
beyond the common Cartan construction to the full space of compatible
connections.
We show that the lower bound in eq.~\eqref{eq:bound_min}
is always attained for every bundle considered here and characterize
all absolute minima.

The $\SU(5)$ example below first shows why a stationary Cartan background need not be an absolute minimum.

\subsection{An \texorpdfstring{$\SU(5)$}{SU(5)} example on
  \texorpdfstring{$T^2/\ZZ_2$}{T2/Z2}}
\label{sec:su5example}

We first consider an $\SU(5)$ gauge theory on $T^2/\ZZ_2$ as a concrete example for
clarity.  Consider the twists in eq.~\eqref{eq:z2twists} with flux
matrix $K=\diag(1,1,-1,-1,0)$ and discrete parameters $L_0=K$,
$L_1=L_2=0$.  Writing $P=\diag(-1,-1,-1,-1,1)$, we fix the original
twists to be
\begin{align}
 T_1(u)=e^{-\pi iK u^2},\qquad T_2(u)=e^{\pi iK u^1},\qquad
 R_0=e^{\pi iK}=P .
 \label{eq:su5original}
\end{align}
The compatible Cartan connection $\bar A_K$ of
eq.~\eqref{eq:magneticpotential} has energy $2V_2$ by
eq.~\eqref{eq:magnetic}.  As seen below, there exists
another compatible connection with lower energy while obeying
these boundary conditions.

First restrict the connection $A$ to the original diagonal Cartan
subalgebra. The difference $a=A-\bar A_K$ is a periodic one-form on
the covering torus, since conjugation by the translation twist
matrices acts trivially on diagonal matrices. Then $F=\bar F_K+\dd
a$. Since $\bar\Phi_K=*\bar F_K$ is constant and $\int_{T^2}\dd a=0$,
the cross term vanishes on the torus and hence on its quotient. Thus, we obtain
\begin{align}
 V[A]=2V_2+\frac{1}{g^2}\int_{T^2/\ZZ_2}\norm{*\dd a}^2\,\dvol
 \ \ge\ 2V_2 . 
 \label{eq:su5cartanenergy}
\end{align}
This means that any decrease in energy must involve off-diagonal
components in this gauge basis.

We now lift the restriction to Cartan-valued gauge fields and seek a
configuration that saturates the energy lower bound in
eq.~\eqref{eq:bound}. We first estimate the lower bound, which is
determined by the conjugacy classes of the fixed-point matrices. For
the twists in eq.~\eqref{eq:su5original}, the fixed-point matrices in
eq.~\eqref{eq:z2isotropy} give $P_0=P_1=P_2=P$ and $P_3=I_5$. Let
$Q_0,Q_1,Q_2$ be arbitrary conjugates of $P$, chosen independently,
and set $Q_3=I_5$. Each of the first three matrices has a negative
eigenspace of codimension one.  Their intersection must have dimension
at least $5-3=2$.  On this intersection, every vector is a common
eigenvector of $Q_0$, $Q_1$, and $Q_2$ with eigenvalue $-1$.  Hence,
the ordered product $Q_0Q_1Q_3Q_2$ acts as $-I$ on this subspace,
irrespective of whether the matrices commute.  Consequently, any
traceless Hermitian logarithm $X$ satisfying $e^{iX}=Q_0Q_1Q_3Q_2$ has
at least two eigenvalues whose absolute values are no smaller than
$\pi$.  Thus, we obtain $\|X\|^2=\tr_5 X^2\geq 2\pi^2$.  Since this
holds for any choice of the representatives $Q_i$ and any such
logarithm $X$, eqs.~\eqref{eq:groupdistance} and~\eqref{eq:bound} give
\begin{align}
 \delta_{\SU(5)}^2\geq 2\pi^2,\qquad
 V[A]\ge\frac{2\pi^2}{g^2\mathcal A_2}=V_2>0 .
 \label{eq:su5lower}
\end{align}

We have thus established that $V_2\leq V_{\min} \leq 2V_2$.  Since the
lower bound is strictly positive, no compatible flat connection
exists.  We next seek a configuration that realizes the lower bound in
eq.~\eqref{eq:su5lower}.  As we have seen in
eq.~\eqref{eq:su5cartanenergy}, such a configuration cannot be
Cartan-valued in the original gauge basis.  Instead of directly
constructing a non-Cartan connection with the original twists, we seek
another set of Cartan twists that admits a Cartan connection with
energy $V_2$.  If the new twists are equivalent to the original ones,
we can transform the new connection into one compatible with the
original twists without changing its energy.  For this purpose, we use
the fact that two sets of twists are equivalent if and only if their
fixed-point matrices belong to the same conjugacy classes at each
labeled fixed point. A detailed explanation of this fact is given in
appendix~\ref{app:bundle}.

To construct such alternative Cartan twists, we recall that the
product of the fixed-point matrices $\Pi_N$ and the energy of the compatible
Cartan connection $V[\bar A_K]$ are both determined by the flux matrix $K$.
For the Cartan twists in eq.~\eqref{eq:z2twists},
eqs.~\eqref{eq:z2fixedproduct} and~\eqref{eq:magnetic} give
\begin{align}
 \Pi_2= P_0P_1P_3P_2=e^{-\pi iK},\qquad
  V[\bar A_K]=\tfrac12\norm{K}^2 V_2 .
\end{align}
To realize the energy $V_2$, we need a flux matrix with
$\norm{K}^2=2$.  For the original fixed-point matrices, however, we
have $\Pi_2=\diag(-1,-1,-1,-1,1)$.  Any diagonal flux matrix
satisfying $\Pi_2=e^{-\pi iK}$ must have four odd integer entries, and
hence $\norm{K}^2\geq 4$.  Thus, even if we change the flux matrix
while keeping the fixed-point matrices unchanged, the energy of the
corresponding Cartan connection cannot be reduced below $2V_2$.

We therefore seek alternative diagonal fixed-point matrices
$\widetilde P_i$ in the same conjugacy classes whose product has only
two negative eigenvalues.  Table~\ref{tab:su5signs} shows such a
choice.  In what follows, we use a tilde to denote the alternative
twist matrices and the associated quantities.

\begin{table}[!t]
 \centering
 \begin{tabular}{l@{\qquad}c@{\qquad}c}
 \toprule
 & Original & Alternative\\
 \midrule
rotation at $p_0$ & $(-,-,-,-,+)$ & $(-,-,-,-,+)$\\
rotation at  $p_1$ & $(-,-,-,-,+)$ & $(-,-,-,+,-)$\\
rotation at  $p_2$ & $(-,-,-,-,+)$ & $(-,-,+,-,-)$\\
rotation at  $p_3$ & $(+,+,+,+,+)$ & $(+,+,+,+,+)$\\
 \midrule
 Ordered product & $(-,-,-,-,+)$ & $(-,-,+,+,+)$\\
 \bottomrule
 \end{tabular}
 \caption{Diagonal entries of the fixed-point matrices and of their
 product in the order $0,1,3,2$. Each sign denotes an eigenvalue $\pm1$.
 The two choices have the same multiplicities at each labeled point.}
 \label{tab:su5signs}
\end{table}

The product of the alternative fixed-point matrices is
$\widetilde\Pi_2=\diag(-1,-1,1,1,1)$.
By eq.~\eqref{eq:z2fixedproduct}, we can choose the corresponding
flux matrix as
\begin{align}
 \widetilde K=\diag(1,-1,0,0,0),\qquad
 e^{-\pi i\widetilde K}=\widetilde\Pi_2 .
 \label{eq:su5shorter}
\end{align}
Since $\norm{\widetilde K}^2=2$, the corresponding Cartan connection
has the desired energy $V_2$.

To reproduce the individual fixed-point matrices
$\widetilde P_i$ in table~\ref{tab:su5signs},
we choose the discrete parameters $\widetilde L_i$
according to eq.~\eqref{eq:z2isotropy} as
\begin{align}
 \widetilde L_0=\diag(1,1,-1,-1,0),\quad
 \widetilde L_1=\diag(0,0,0,1,-1),\quad
 \widetilde L_2=\diag(0,0,1,0,-1).
\end{align}
Substituting $\widetilde K$ and $\widetilde L_i$
into eq.~\eqref{eq:z2twists}, we obtain the alternative twists
\begin{align}
 \widetilde T_1(u)&=\diag(e^{-\pi iu^2},e^{\pi iu^2},1,-1,-1),
 \nonumber\\
 \widetilde T_2(u)&=\diag(e^{\pi iu^1},e^{-\pi iu^1},-1,1,-1),
 \qquad \widetilde R_0=P .
 \label{eq:su5alternativetwists}
\end{align}
These twists satisfy all the cocycle conditions and reproduce all four
fixed-point matrices in the alternative column of
table~\ref{tab:su5signs}.  From these twists, using the discussion in
section~\ref{sec:magneticbackgrounds}, we find the Cartan connection
$\bar A_{\widetilde K}$ with energy $V_2$.

To obtain a field obeying the original twists in
eq.~\eqref{eq:su5original}, we use the agreement of the conjugacy
classes of the fixed-point matrices $\cC_i$ at each labeled
point.  As proved in appendix~\ref{app:bundle}, this agreement ensures
the existence of a smooth change of gauge basis relating the
alternative twists in eq.~\eqref{eq:su5alternativetwists} to the
original ones in eq.~\eqref{eq:su5original}.  Let $h(u)$ denote the
corresponding transformation.  For each space-group element $s$, the
twists and the connection then transform as
\begin{align}
 \Omega_s(u)=h(su)\widetilde\Omega_s(u)h(u)^{-1},\qquad 
 A_{\min}=h\bar A_{\widetilde K}h^{-1}-i(\dd h)h^{-1}.
 \label{eq:su5transfer}
\end{align}
By construction, $A_{\min}$ is compatible with
the original twists in eq.~\eqref{eq:su5original}.
Since the curvature transforms by conjugation,
we have
$V[A_{\min}]=V[\bar A_{\widetilde K}]=V_2$.
Comparing with eq.~\eqref{eq:su5lower} gives
\begin{align}
 V_2\le V_{\min}\le V[A_{\min}]=V_2,\qquad V_{\min}=V_2>0 .
 \label{eq:su5minimum}
\end{align}
Therefore, the minimum energy is determined, and $A_{\min}$ saturates
the energy lower bound in the original basis.

Under deformations within the original Cartan subalgebra, each
diagonal flux is fixed because $\int_{T^2}\dd a=0$.  By
eq.~\eqref{eq:su5cartanenergy}, every connection attaining the
absolute minimum must therefore have off-diagonal components somewhere
in the original gauge basis.  The particular minimizer $A_{\rm min}$
in eq.~\eqref{eq:su5transfer} is diagonal in the alternative basis. In
their respective diagonal bases, $\bar A_K$ carries two pairs of
opposite unit fluxes through the covering torus and
$\bar A_{\widetilde K}$ carries one. This comparison shows how the
non-Abelian degrees of freedom allow part of the original flux to be
removed on the same bundle. The fixed-point data still require nonzero
curvature.

Since the original Cartan background $\bar A_K$ satisfies the
Yang--Mills equation but has a higher energy than the absolute
minimum, it is either a metastable configuration or an unstable
stationary point.  To distinguish these possibilities, we need to
examine the spectrum of fluctuations around $\bar A_K$.  As we will
see in eq.~\eqref{eq:su5tachyonnum}, the original background
$\bar A_K$ indeed has four complex NO tachyonic modes,
confirming its instability.

We have determined the absolute minimum of the energy without directly
solving the nonlinear Yang--Mills equations for the minimizing
connection in the original gauge basis. In the following subsections,
we generalize the method illustrated in this $\SU(5)$ example to
compact simply connected gauge groups on $T^2/\ZZ_N$ with $N=2,3$. We
first identify the boundary-condition data that determine the
variational problem and derive the criterion for the existence of a
flat connection. We then establish a general procedure for
constructing Cartan twists and compatible magnetic backgrounds from
the prescribed data. Finally, we extend this construction beyond the
common Cartan ansatz and show that the energy lower bound can always
be attained.

\subsection{Fixed-point data and the flatness criterion}
\label{sec:equivalenttwists}

In the previous subsection, we made use of the equivalence of two sets
of twist matrices to determine the absolute minimum of the classical
energy. Here, we show that the conjugacy classes of the fixed-point
matrices at the labeled fixed points are sufficient to determine
the equivalence class of the twists and hence the energy minimization
problem. We then derive a necessary and sufficient condition for
the existence of a compatible flat connection in terms of these data.

For a compact simply connected gauge group $G$ on $T^2/\ZZ_N$ with
$N=2,3$, two sets of twists are equivalent if and only if their
fixed-point matrices belong to the same conjugacy class $\cC_i$ at
each labeled fixed point $p_i$. Here, equivalence means that the two
sets of twists are related by a smooth change of gauge basis in
eq.~\eqref{eq:gaugechange}.  The necessity of this condition follows
from the transformation law of the fixed-point matrices in
eq.~\eqref{eq:piconjug}.  Its sufficiency is established in
appendix~\ref{app:bundle}, where the required smooth change of gauge
basis is constructed.

Since a change of gauge basis preserves the classical energy and gives
a one-to-one correspondence between the spaces of compatible
connections, the energy minimization problem, at fixed metric and
gauge coupling, is completely determined by the conjugacy classes
$\cC_i$.  For $\SU(n)$, these data are simply the eigenvalues of the
fixed-point matrices and their multiplicities.

We now examine the conditions for the existence of a compatible flat
connection.  A flat connection has zero energy, so the lower bound in
eq.~\eqref{eq:bound} immediately gives the necessary condition
$\delta_G=0$.  By the definition of $\delta_G$ in
eq.~\eqref{eq:bound}, $\delta_G=0$ if and only if there exists a
choice of representatives $Q_i\in\cC_i$ whose ordered product is the
identity.  For a compact simply connected $G$ on either orbifold, this
condition is also sufficient.  As shown in
appendix~\ref{app:flatcriterionproof}, representatives with identity
product can be used to construct constant twists $T_j$ and $R_0$
satisfying all the space-group relations.  These constant twists admit
the flat connection $A=0$.  Since their fixed-point matrices belong to
the prescribed conjugacy classes, a smooth change of gauge basis
relates them to the original twists and carries the flat connection to
one compatible with the original boundary conditions.

We have thus obtained the following equivalence:
\begin{align}
 \text{a compatible flat connection exists}
 \quad\Longleftrightarrow\quad I\in\prod_i\cC_i
 \quad\Longleftrightarrow\quad \delta_G=0 .
 \label{eq:flatcriterion}
\end{align}
Here and below the product order is $0,1,3,2$ for $N=2$ and $0,2,1$
for $N=3$.  In particular, $V_{\min}=0$ holds precisely in these flat
sectors, and a smooth connection attains it.  Note that a nonidentity
product for one particular choice of representatives does not by
itself exclude the existence of a flat connection.  For $\SU(n)$, the
existence of a flat connection can be determined from the fixed-point
eigenvalue multiplicities, as shown in
appendices~\ref{app:z2fullproof} and~\ref{app:flat} for $N=2$ and
$N=3$, respectively.

\subsection{Common Cartan construction}
\label{sec:fieldsattaining}

We now generalize the method illustrated in the $\SU(5)$ example in
section~\ref{sec:su5example}. Given the conjugacy classes $\cC_i$, we
first construct Cartan twists and compatible magnetic backgrounds and
calculate their energies.  The construction applies to any allowed
classes, including the case with $\delta_G=0$.

Choose a maximal torus $T$ of $G$. Since every conjugacy class
intersects $T$, we can choose a representative $P_i\in\cC_i\cap T$
independently at each labeled fixed point.  In $\SU(n)$, the given
eigenvalues can be freely arranged among the diagonal entries of each
$P_i$.  For a given choice of $P_i$, we form their ordered product
$\Pi_N$ as in eqs.~\eqref{eq:z2fixedproduct}
and~\eqref{eq:z3isotropy}. Since the $P_i$ commute and $P_i^N=I$, we
have $\Pi_N^N=I$.

We first construct Cartan twists that reproduce these particular
representatives $P_i$, without imposing any additional condition on
their product. Let $\mathfrak t_H$ be the Hermitian Cartan subalgebra
of $T$.  Since the exponential map onto $T$ is surjective, we can
choose a Hermitian generator $X\in \mathfrak t_H$ with $e^{iX}=\Pi_N$,
although $X$ is not uniquely determined.
Using the relation $\Pi_N=e^{-2\pi iK/N}$ in
eq.~\eqref{eq:productflux}, we choose the corresponding flux matrix as
\begin{align}
 K=-\frac{N}{2\pi}X\in\Lambda_{\rm cr},\qquad
 e^{2\pi iK}=\Pi_N^{-N}=I .
 \label{eq:reconstructK}
\end{align}
If $e^{iX}=\Pi_N$, then $X'=X+2\pi\lambda$ with
$\lambda\in\Lambda_{\rm cr}$ also satisfies $e^{iX'}=\Pi_N$.  Under
the replacement $X\to X'$, all the chosen $P_i$ remain unchanged while
$K$ shifts by $-N\lambda$.

For a given $K$, the constant factors in the twist matrices are
uniquely determined by the chosen $P_i$.  For $N=2$,
eq.~\eqref{eq:z2isotropy} leads to $e^{\pi iL_0}=P_0$ and
$e^{\pi iL_j}=P_jP_0^{-1}$ ($j=1,2$).  Since these constant factors
square to the identity, the required $L_0,L_1,L_2\in\Lambda_{\rm cr}$
exist.  We thus obtain the Cartan twists in eq.~\eqref{eq:z2twists} as
\begin{align}
 T_1(u)=P_1P_0^{-1}e^{-\pi iKu^2},\qquad
 T_2(u)=P_2P_0^{-1}e^{\pi iKu^1},\qquad
 R_0=P_0 .
 \label{eq:reconstructZ2}
\end{align}
For $N=3$, eq.~\eqref{eq:z3isotropy} leads to $R=P_0$ and
$C=P_2P_0^{-1}\Pi_3^{-1}$.  Since $R^3=C^3=I$, these matrices can be
written as $R=e^{2\pi iJ/3}$ and $C=e^{2\pi iL/3}$ with
$J,L\in\Lambda_{\rm cr}$.  We thus obtain the Cartan twists in
eq.~\eqref{eq:z3twists} as
\begin{align}
 T_1(u)&=Ce^{-\pi iK(u^2+1/3)},&
 T_2(u)&=Ce^{\pi iK(u^1-1/3)},\nonumber\\
 T_3(u)&=Ce^{-\pi iK(u^1-u^2+1/3)},&
 R_0&=P_0 .
 \label{eq:reconstructZ3}
\end{align}
In both cases, the choice of the flux matrix $K$ in
eq.~\eqref{eq:reconstructK} ensures that the remaining fixed-point
matrix ($P_3$ for $N=2$ and $P_1$ for $N=3$) is also correctly
reproduced.  Thus, the constructed twists satisfy the cocycle
condition in $G$ and reproduce all the chosen fixed-point matrices
$P_i$.

The reconstructed twists admit the connection $\bar A_K$ of
eq.~\eqref{eq:magneticpotential}, with constant magnetic field
$\bar\Phi_K=-bK=X/\mathcal A_N$.  The corresponding energy is
\begin{align}
 V[\bar A_K]=\frac{\norm{X}^2}{g^2\mathcal A_N}.
 \label{eq:reconstructedenergy}
\end{align}
Together with the equivalence of twists in
section~\ref{sec:equivalenttwists}, this construction shows that every
smooth gauge bundle considered here admits a presentation by the
Cartan twists of section~\ref{sec:twists}.  A smooth change of gauge
basis makes the constructed connection compatible with the original
twists without changing its energy.  Note, however, that the existence
of such a presentation does not imply that every compatible connection
or every absolute minimum can be described within the common Cartan
construction. We will address this issue in the next subsection. 

We now seek the lowest-energy configuration among the Cartan
backgrounds constructed above.  As in section~\ref{sec:su5example},
the energy minimization can be performed in two steps.  In the first
step, we keep the representatives $P_i$ and hence their product
$\Pi_N$ fixed, and seek the smallest $\norm{X}$ among the Hermitian
generators $X$ in $\mathfrak t_H$ satisfying $e^{iX}=\Pi_N$.  A
shortest logarithm can always be chosen in this subalgebra without
changing the representatives $P_i$, as shown in
appendix~\ref{app:logs}.  By eq.~\eqref{eq:reconstructedenergy}, the
least energy supplied by the construction for this product is
\begin{align}
 E(\Pi_N)\equiv
 \min_{\substack{X\in\mathfrak t_H\\ e^{iX}=\Pi_N}}
 \frac{\norm{X}^2}{g^2\mathcal A_N}
 =\frac{d_G(I,\Pi_N)^2}{g^2\mathcal A_N}.
 \label{eq:fixedproductenergy}
\end{align}
For $\SU(n)$, explicit expressions for $E(\Pi_N)$ in terms of the
eigenvalue multiplicities of $\Pi_N$ are given in
appendix~\ref{app:sunlogs}.

In the second step, we vary the fixed-point matrices $P_i$ within the
given conjugacy classes $\cC_i$, while keeping all of them in the same
maximal torus $T$.  For $\SU(n)$, this amounts to changing the
arrangement of the diagonal entries of each $P_i$ independently, as
illustrated in table~\ref{tab:su5signs}.  In general, there are only
finitely many choices of $P_i$ in each $\cC_i\cap T$, related by Weyl
transformations.  From eq.~\eqref{eq:fixedproductenergy}, we see that
the lowest energy is obtained by choosing the $P_i$ such that their
product is closest to the identity.  We define the corresponding
distance as
\begin{align}
 \delta_{G,T}\equiv
 \min_{P_i\in\cC_i\cap T}
 d_G\!\left(I,\prod_i P_i\right).
 \label{eq:deltaGTdef}
\end{align}
Since all maximal tori are related by conjugation,
and the distance is invariant under conjugation,
the value of $\delta_{G,T}$ does not depend on
the choice of $T$.
Thus, the minimum energy among the Cartan backgrounds
constructed in this subsection is given by
\begin{align}
 \min_{P_i\in\cC_i\cap T} E(\Pi_N)
 =\frac{\delta_{G,T}^2}{g^2\mathcal A_N}.
 \label{eq:cartandistance}
\end{align}
Since the minimization is over finitely many choices of the
representatives $P_i$, this minimum can be attained.  The resulting
connection can be transformed into a connection compatible with the
original twists without changing its energy.  The energy in
eq.~\eqref{eq:cartandistance} therefore gives an upper bound on
$V_{\min}$.

\subsection{Attainment of the energy lower bound}
\label{sec:boundsaturation}

The distance $\delta_G$ in eq.~\eqref{eq:bound} allows arbitrary
representatives at the fixed points, whereas $\delta_{G,T}$ in
eq.~\eqref{eq:deltaGTdef} restricts them to a common maximal torus.
Combining the energy lower bound derived in
section~\ref{sec:energyoverview} with the upper bound obtained in the
previous subsection, we find
\begin{align}
 \frac{\delta_G^2}{g^2\mathcal A_N}\ \le\ V_{\min}\ \le\
 \frac{\delta_{G,T}^2}{g^2\mathcal A_N}.
 \label{eq:energybracket}
\end{align}
When the two distances agree, the common Cartan construction already
gives a configuration attaining the lower bound.  If they differ,
however, we need to go beyond this construction to attain the lower
bound.  Moreover, even when the two distances agree, there may exist
other absolute minima outside the common Cartan family.  Any
configuration attaining the lower bound must satisfy the Yang--Mills
equation.  We therefore investigate the general form of gauge-field
configurations satisfying the Yang--Mills equation, without requiring
the twist matrices to belong to a common maximal torus.

A stationary point of $V[A]$, which we call a critical connection,
satisfies the Yang--Mills equation $D_A\Phi=0$, irrespective of
whether it minimizes the energy.  On the covering plane, we can impose
the radial gauge condition about the origin, $u^a A_a(u)=0$, by a
smooth change of gauge basis. The twist matrices are also transformed
under this change of gauge basis.  In this gauge, the radial component
of the Yang--Mills equation gives $u^aD_a\Phi=u^a\partial_a\Phi=0$.
Thus, the magnetic field is constant along each radial line from the
origin.  Since the field is smooth at the origin, we have
$\Phi(u)=\Phi(0)$ everywhere on the covering plane.

Defining $X\equiv\mathcal A_N\Phi(0)$, we obtain $F_{12}=NX$.  As
shown in appendix~\ref{app:criticalnormal}, reconstructing the
connection from this field strength in the radial gauge, we find
$A=X\alpha$, with $\alpha$ defined in
eq.~\eqref{eq:magneticpotential}.  Thus, the connection has the same
form as the Cartan connection constructed in
section~\ref{sec:magneticbackgrounds}.

We next examine the form of the twist matrices in this gauge basis.
From the boundary conditions for the field strength, we have
\begin{align}
 F_{12}(\gamma_i u)
 = R_i(u)F_{12}(u)R_i(u)^{-1}.
\end{align}
Since $F_{12}=NX$ is constant in this gauge basis, we obtain
$[R_i(u),X]=0$. In addition, under the rotation $\gamma_i$ about
$p_i$, the two-form $\dd\alpha=N\dd u^1\wedge\dd u^2$ is invariant.
Therefore, the change of the one-form $\alpha$ under this rotation is
a closed one-form.  Since we are working on the covering plane
$\mathbb R^2$, this change can be written as an exact one-form
$\dd f_i$. Choosing the integration constant by $f_i(p_i)=0$, we have
the explicit form of $f_i$ shown in
eq.~\eqref{eq:criticalnormalform}.

As a result, the boundary condition for the connection reduces to
\begin{align}
 -i(\dd R_i)R_i^{-1}=X\dd f_i.
\end{align}
Integrating this equation, we obtain $R_i(u)=e^{iXf_i(u)}Q_i$, where
$Q_i=R_i(p_i)$ is a constant matrix commuting with $X$.

We have thus shown that every smooth critical connection can be
brought, by a smooth change of gauge basis, to the form
\begin{align}
 A=X\alpha,\qquad
 \Phi=\frac{X}{\mathcal A_N},\qquad
 R_i(u)=e^{iXf_i(u)}Q_i, 
 \label{eq:vacuumcanonicalform}
\end{align}
which we call the normal form. 
Since $f_i(p_i)=0$ and $Q_i=R_i(p_i)$, the matrices $Q_i$ are the fixed-point matrices
in this gauge basis.  They must therefore belong to the prescribed
conjugacy classes $\cC_i$ and satisfy $Q_i^N=I$.
Furthermore, the twist matrices in eq.~\eqref{eq:vacuumcanonicalform}
must satisfy the cocycle condition.  As shown in
appendix~\ref{app:criticalnormal}, the coordinate-dependent factors in
the rotation twists contribute a factor $e^{-iX}$ to the ordered
product relation, which requires $\prod_i Q_i=e^{iX}$.
Collecting these results, we obtain the following conditions on the
constant data:
\begin{align}
 Q_i\in\cC_i,\qquad Q_i^N=I,\qquad
 [Q_i,X]=0,\qquad \prod_iQ_i=e^{iX}.
 \label{eq:vacuumtupleconditions}
\end{align}
The product has order $(0,1,3,2)$ for $N=2$ and $(0,2,1)$ for $N=3$.

We show in appendix~\ref{app:criticalnormal} that the conditions in
eq.~\eqref{eq:vacuumtupleconditions} are also sufficient: for any
constant data $(X,Q_i)$ satisfying these conditions, the construction
in eq.~\eqref{eq:vacuumcanonicalform} gives a smooth connection
satisfying the Yang--Mills equation and twist matrices satisfying all
the cocycle conditions.  Since the fixed-point conjugacy classes agree
with the prescribed ones, a smooth change of gauge basis makes the
constructed connection compatible with the original twists, as
discussed in section~\ref{sec:equivalenttwists}.

Thus, all smooth critical connections compatible with the prescribed
boundary conditions can be described in terms of the constant data $X$
and $Q_i$ satisfying
eq.~\eqref{eq:vacuumtupleconditions}.\footnote{The matrices $Q_i$ are
  the fixed-point matrices in the gauge basis of
  eq.~\eqref{eq:vacuumcanonicalform}.  In general, they need not
  coincide with the matrices $P_i$ in the original gauge basis or with
  the matrices $Q_i[A]$ defined in eq.~\eqref{eq:Qidef}.}  No
condition of energy minimization has been imposed so far.  For a
connection of the form in eq.~\eqref{eq:vacuumcanonicalform}, the
energy is given by
\begin{align}
 V[A]=\frac{\norm{X}^2}{g^2\mathcal A_N}.
 \label{eq:criticalenergy}
\end{align}

The construction in the previous subsection is recovered by
restricting the matrices $Q_i$ and the generator $X$ to a common
maximal torus and its Cartan subalgebra, respectively, with
$X=-2\pi K/N$.  In the more general construction considered here, the
matrices $Q_i$ are required to commute with $X$, but need not commute
with one another.  Consequently, although each $Q_i$ satisfies
$Q_i^N=I$, their ordered product need not satisfy $(\prod_i Q_i)^N=I$.
By eq.~\eqref{eq:vacuumtupleconditions}, this means that $e^{iNX}$
need not be the identity.  Thus, also for a general critical
connection, we define the flux matrix by $K=-NX/(2\pi)$.  Even when
$K$ is brought into the Cartan subalgebra by a constant change of
gauge basis, it need not belong to the coroot lattice
$\Lambda_{\rm cr}$.
An explicit example is discussed in
sections~\ref{sec:su2z3} and~\ref{sec:rankreduction}.

We now show that the energy lower bound in
eq.~\eqref{eq:energybracket} can always be attained.  From
eq.~\eqref{eq:criticalenergy}, we see that it suffices to find
constant data $X$ and $Q_i$ satisfying
eq.~\eqref{eq:vacuumtupleconditions} with $\norm{X}=\delta_G$.
Instead of starting with a gauge-field configuration, we now determine
these constant data directly from the prescribed conjugacy classes
$\cC_i$.  We choose representatives $Q_i\in\cC_i$ whose ordered
product $U$ minimizes the distance in eq.~\eqref{eq:bound}, and let
$X$ be any shortest Hermitian logarithm of $U$, satisfying
\begin{align}
    e^{iX}=U=\prod_iQ_i,\qquad \norm X=\delta_G.
    \label{eq:minimizingUdef}
\end{align}
With this choice, all the conditions in
eq.~\eqref{eq:vacuumtupleconditions} except for the commutation
condition $[Q_i,X]=0$ are manifestly satisfied.  In general, a
shortest logarithm of a product of group elements need not commute
with each of its factors.  However, as derived in
appendix~\ref{app:attainment}, we show that the minimality of the
group distance implies
\begin{align}
 \Ad_{Q_i}X=Q_iXQ_i^{-1}=X
 \qquad\text{for every }i.
 \label{eq:minimizingcentralizer}
\end{align}
Thus, all the conditions in eq.~\eqref{eq:vacuumtupleconditions}
are satisfied for any shortest Hermitian logarithm of the
minimizing product $U$.

The commutation condition has a natural physical interpretation.
The Yang--Mills equation in two dimensions, $D_A\Phi=0$, means that
parallel transport carries the magnetic field at the starting point
to that at the endpoint.  In particular, transporting the magnetic
field around a closed path must return it to its original value.
Applying this observation to the limiting holonomies $Q_i[A]$ in
eq.~\eqref{eq:Qidef}, we obtain
$Q_i[A]\Phi(Y)Q_i[A]^{-1}=\Phi(Y)$.
Remarkably, the minimization of the group distance yields an analogous
algebraic condition $[Q_i,X]=0$, even before a gauge-field
configuration is constructed.  Recall that $X$ represents the
magnetic field through $\Phi=X/\mathcal A_N$ in
eq.~\eqref{eq:vacuumcanonicalform}.

Using the constant data $X$ and $Q_i$ obtained above, we construct a
connection of the form in eq.~\eqref{eq:vacuumcanonicalform}.  As
discussed above, this connection can be transformed into a connection
$A_{\min}$ compatible with the original twists without changing its
energy.  From eqs.~\eqref{eq:criticalenergy}
and~\eqref{eq:minimizingUdef}, we obtain
\begin{align}
 V[A_{\min}]=\frac{\norm{X}^2}{g^2\mathcal A_N}
 =\frac{\delta_G^2}{g^2\mathcal A_N}.
\end{align}
Combining this result with the bounds in
eq.~\eqref{eq:energybracket}, we obtain
\begin{align}
 \frac{\delta_G^2}{g^2\mathcal A_N}=V_{\min}\leq  \frac{\delta_{G,T}^2}{g^2\mathcal A_N}.
 \label{eq:attainedminimum}
\end{align}
For $\delta_G=0$, the above construction reduces to that of a flat
connection discussed in section~\ref{sec:equivalenttwists}.  For
$\delta_G>0$, however, the boundary conditions necessarily require a
nonzero magnetic field in the classical vacuum.  The above
construction explicitly gives a covariantly constant magnetic field
attaining the absolute minimum of the energy.  We refer to such vacua
as magnetized vacua. 

We next show that the above construction exhausts all absolute minima.
Consider an arbitrary connection attaining the absolute minimum.
Since it must satisfy the Yang--Mills equation, it can be brought to
the form in eq.~\eqref{eq:vacuumcanonicalform}.  Using
eqs.~\eqref{eq:vacuumtupleconditions}, \eqref{eq:criticalenergy}, and
\eqref{eq:attainedminimum}, we obtain
\begin{align}
 \delta_G\le d_G(I,e^{iX})\le\norm{X}
 =\sqrt{g^2\mathcal A_N V_{\min}}=\delta_G.
 \label{eq:minimumlogchain}
\end{align}
Thus, both inequalities must be saturated.  This means that the
representatives $Q_i$ must minimize the group distance in
eq.~\eqref{eq:bound} and that $X$ must be a shortest Hermitian
logarithm of their ordered product.  Conversely, as shown above, any
such choice of $Q_i$ and $X$ gives a configuration attaining the
absolute minimum of the energy.

We have thus reduced the problem of determining the classical vacuum
configurations for prescribed boundary conditions to a
finite-dimensional problem in the gauge group $G$.  All absolute
minima can be constructed from the constant data $X$ and $Q_i$
satisfying eq.~\eqref{eq:vacuumtupleconditions} with
$\norm{X}=\delta_G$.  Although these configurations have the same
energy, they need not be gauge equivalent and may preserve different
gauge symmetries.  In the next section, we investigate the structure
of the classical vacua using these constant data.

\section{General structure of classical vacua}
\label{sec:vacuumclassification}

In the previous section, we determined the absolute minimum of the
classical energy and showed how to construct all configurations
attaining it. In this section, we investigate the general structure of
the classical vacua.

We first examine the gauge symmetry preserved by a given background
and show that the minimum energy among rank-preserving connections
coincides with that in the common Cartan construction in
eq.~\eqref{eq:cartandistance}. Thus, a strict inequality
$\delta_G<\delta_{G,T}$ implies rank reduction at every absolute
minimum.

We then characterize the gauge equivalence and vacuum moduli space in
terms of the constant data $X$ and $Q_i$. In particular, the magnetic
field in the classical vacuum is uniquely determined up to
conjugation, even when gauge-inequivalent vacua exist.  Finally, we
examine how central fixed-point matrices constrain the vacuum
structure.

\subsection{Residual gauge symmetry}
\label{sec:residual}

To investigate the physical meaning of the difference between
$\delta_G$ and $\delta_{G,T}$, we first examine the gauge symmetry
preserved by a given background gauge field $A$. We call this the
residual gauge symmetry, which, as we will see below, is realized as
the gauge symmetry of the low-energy effective theory.

Consider a gauge transformation $h(u)$ in eq.~\eqref{eq:gaugetransformation}
that is compatible with the
prescribed boundary conditions, namely, it satisfies
\begin{align}
  h(su)=\Omega_s(u)h(u)\Omega_s(u)^{-1}=\Ad_{\Omega_s(u)}h(u).
  \label{eq:gtbccompatibility}
\end{align}
The background is invariant under this transformation if
$A^h=hAh^{-1}-i(\dd h)h^{-1}=A$ holds.
This condition can be rewritten as
\begin{align}
    D_A h \equiv \dd h-i[A,h]=0 .
    \label{eq:compatiblegt}
\end{align}
We call the group of such gauge transformations the stabilizer
of $A$ and denote it by $G_{\rm stab}(A)$.

For an infinitesimal gauge transformation, $h(u)=e^{i\epsilon t(u)}$,
the condition for preserving the background reduces to $D_A t=0$,
while eq.~\eqref{eq:gtbccompatibility} implies the boundary conditions 
$t(su)=\Ad_{\Omega_s(u)}t(u)$.  Thus, the Lie algebra of
$G_{\rm stab}(A)$ is given by
\begin{align}
  \mathfrak g_{\rm stab}(A)=\{t\mid D_A t=0\},
\end{align}
where $t(u)$ is understood to satisfy the boundary conditions given
above.

The generators in $\mathfrak g_{\rm stab}(A)$ have a direct physical
interpretation in the low-energy effective theory.
We consider the fluctuations of the gauge field along
the directions in ${\cal M}_{D-2}$ and expand them as
\begin{align}
  a_\mu(x,u)=\sum_\ell a_\mu^{(\ell)}(x)t_\ell(u).
\end{align}
The wavefunctions $t_\ell(u)$ obey the same boundary
conditions as the generators $t(u)$ discussed above.  For each mass
eigenmode, its squared mass is given by
\begin{align}
  m_\ell^2=
  \frac{\displaystyle
    \int \dvol\, g^{ab}(D_a t_\ell,D_b t_\ell)}
  {\displaystyle
    \int \dvol\, (t_\ell,t_\ell)} .
\end{align}
Since the numerator is nonnegative, a mode is massless if and only if
$D_A t_\ell=0$.  Thus, the wavefunctions of the massless gauge bosons
on the orbifold span precisely $\mathfrak g_{\rm stab}(A)$.  The
residual gauge symmetry is therefore realized as the gauge symmetry of
the massless gauge bosons in the low-energy effective theory.

We now express the stabilizer $G_{\rm stab}(A)$ in terms of the
holonomy of the background gauge field and show that $G_{\rm stab}(A)$
is isomorphic to the centralizer of the holonomy group.  Choose a base
point $Y$ away from the orbifold fixed points and fix a gauge basis at
$Y$.  Since $D_A h=0$, the value of $h$ at another point $u$ is
determined by parallel transport $h(u)=U_\gamma h(Y)U_\gamma^{-1}$,
where $U_\gamma$ is the parallel transport matrix along a path
$\gamma$ on the covering plane from $Y$ to $u$. For $h(u)$ to be
independent of the choice of path, $h(Y)$ must commute with the
holonomy along every closed path based at $Y$.

Let $\operatorname{Hol}_A$ denote the full holonomy group at $Y$,
including the gauge transformations associated with the orbifold
identifications.  In particular, a path from $Y$ to $sY$ on the
covering plane gives a closed transport on the orbifold when combined
with the inverse twist $\Omega_s(Y)^{-1}$.  Conversely, given an
element $h_0\in G$ commuting with all elements of
$\operatorname{Hol}_A$, we define
\begin{align}
  h(u)=U_\gamma h_0 U_\gamma^{-1},
  \label{eq:huconstructionbyhol}
\end{align}
where $\gamma$ is a path from $Y$ to $u$.  For two different paths
$\gamma_1$ and $\gamma_2$ from $Y$ to $u$, the combination
$U_{\gamma_2}^{-1}U_{\gamma_1}$ is an element of
$\operatorname{Hol}_A$ and hence commutes with $h_0$. This shows that
the definition of $h(u)$ is independent of the choice of path.

To see the compatibility of $h(u)$ in
eq.~\eqref{eq:huconstructionbyhol} with the boundary conditions, let
$\gamma'$ be a path from $Y$ to $su$.  Since $u$ and $su$ are
identified on the orbifold, the combination
$ W=U_\gamma^{-1}\Omega_s(u)^{-1}U_{\gamma'}$ is also an element of
$\operatorname{Hol}_A$.  Using $Wh_0W^{-1}=h_0$, we obtain
$h(su)=\Ad_{\Omega_s(u)}h(u)$.  The resulting $h(u)$ therefore
satisfies the prescribed boundary conditions.  It is smooth, since
locally the parallel transport can be taken along smoothly varying
paths, and satisfies $D_A h=0$ by construction.  Thus, evaluation at
$Y$ gives the group isomorphism
\begin{align}
  G_{\rm stab}(A)\simeq C_G(\operatorname{Hol}_A),
  \label{eq:centralholgroup}
\end{align}
where $C_G(\operatorname{Hol}_A)$ is the centralizer of the holonomy
group in $G$.  Equation~\eqref{eq:centralholgroup} shows that the
residual gauge symmetry of an arbitrary smooth background gauge field
is completely determined by its full holonomy group.

We denote by $G_{\rm stab}(A)^0$ the connected component of
$G_{\rm stab}(A)$ containing the identity.  Its Lie algebra is
$\mathfrak g_{\rm stab}(A)$, which corresponds to the massless gauge
bosons as discussed above.  We call the background $A$ rank preserving
if
\begin{align}
  \operatorname{rank}G_{\rm stab}(A)^0
  =\operatorname{rank}G.
\end{align}

Let us examine the condition for rank preservation in terms of the
holonomy group.  By eq.~\eqref{eq:centralholgroup}, rank preservation
requires $C_G(\operatorname{Hol}_A)$ to contain a maximal torus $T'$
of $G$, $T'\subseteq C_G(\operatorname{Hol}_A)$.  Every element of $\operatorname{Hol}_A$ must then commute
with every element of $T'$, namely,
\begin{align}
  \operatorname{Hol}_A\subseteq C_G(T')=T',
\end{align}
where $C_G(T')$ is the centralizer of $T'$ in $G$. Here, we have used
the fact that a maximal torus of a compact connected Lie group is its
own centralizer.  Conversely, if $\operatorname{Hol}_A$ is contained
in a maximal torus $T'$, its centralizer $C_G(\operatorname{Hol}_A)$
contains $T'$, and hence the rank is preserved.  We thus obtain
\begin{align}
  \operatorname{rank}G_{\rm stab}(A)^0=\operatorname{rank}G
  \quad\Longleftrightarrow\quad
  \operatorname{Hol}_A\subseteq T'
  \quad\text{for some maximal torus }T'\subset G.
  \label{eq:rankholonomy}
\end{align}
This condition is independent of the choice of base point and gauge
basis. In particular, rank preservation does not require
the connection and the prescribed twist matrices to lie in a common
Cartan subalgebra and its associated maximal torus, respectively, in
the chosen gauge basis.

\subsection{Energy criterion for rank preservation and reduction}
\label{sec:rankenergy}

We first focus on rank-preserving configurations and investigate their
minimum energy, which is denoted by $V_{\rm min}^{\rm RP}$.  Since
rank preservation is a weaker requirement than the restrictions
imposed in the common Cartan construction of
section~\ref{sec:fieldsattaining}, one might expect that a lower
energy could be attained without reducing the rank.  We show, however,
that the minimum energies coincide:
\begin{align}
 V_{\min}^{\rm RP}
 \equiv\min_{\operatorname{rank}G_{\rm stab}(A)^0=
                         \operatorname{rank}G}V[A]
 =\frac{\delta_{G,T}^2}{g^2\mathcal A_N}.
 \label{eq:rankminimum}
\end{align}

To prove the lower bound for the energy, let $A$ be rank
preserving. Choose the maximal torus $T'$ in
eq.~\eqref{eq:rankholonomy}, which satisfies
$\operatorname{Hol}_A\subseteq T'$. We recall that the matrices
$Q_i[A]=H_i^{-1}P_iH_i$ in eq.~\eqref{eq:Qidef} are obtained as the
limits of the holonomies along closed paths based at $Y$ that go
around the fixed points $p_i$, as discussed in
section~\ref{sec:energyoverview}.  Since
$\operatorname{Hol}_A\subseteq T'$ and $T'$ is closed, we have
$Q_i[A]\in T'$ for every $i$.  Together with $Q_i[A]\in{\cal C}_i$ and
the fact that $\delta_{G,T}$ is independent of the choice of maximal
torus, eqs.~\eqref{eq:deltaGTdef} and~\eqref{eq:dgleqg2AV} give
\begin{align}
\delta_{G,T}^2
 \leq d_G\!\left(I,\prod_iQ_i[A]\right)^2
 \leq  g^2\mathcal A_N V[A].
 \label{eq:rankenergybound}
\end{align}

The bound in eq.~\eqref{eq:rankenergybound} holds for every
rank-preserving connection $A$. Moreover, this bound can be attained
by the common Cartan construction in
section~\ref{sec:fieldsattaining}.  In this construction, since the
connection and the twist matrices lie in a common Cartan subalgebra
and its associated maximal torus $T$, respectively, any constant gauge
transformation $h(u)=h_0\in T$ satisfies
eqs.~\eqref{eq:gtbccompatibility} and~\eqref{eq:compatiblegt}.  The
constructed background therefore preserves the rank.  By choosing the
representatives and a shortest logarithm that minimize the energy in
this construction, we obtain a rank-preserving background with energy
$\delta_{G,T}^2/(g^2\mathcal A_N)$.  The smooth change of gauge basis
that brings this background to the prescribed twist matrices preserves
both its energy and the rank of its residual gauge symmetry.  This
establishes $V_{\min}^{\rm RP}$ in eq.~\eqref{eq:rankminimum}.

Combining eq.~\eqref{eq:rankminimum} with the unrestricted minimum in
eq.~\eqref{eq:attainedminimum}, we obtain
\begin{align}
 \begin{aligned}
 \delta_G=\delta_{G,T}
 &\quad\Longleftrightarrow\quad
   \text{a rank-preserving absolute minimum exists},\\
 \delta_G<\delta_{G,T}
 &\quad\Longleftrightarrow\quad
   \text{every absolute minimum has reduced rank}.
 \end{aligned}
 \label{eq:saturationcriterion}
\end{align}
The above result gives a physical interpretation of the distance
$\delta_{G,T}$ introduced in section~\ref{sec:fieldsattaining}.
Although it was originally used in the construction of Cartan
backgrounds, it determines the minimum energy over all smooth
compatible connections that preserve the rank.  Thus, the difference between
the two minimum energies,
\begin{align}
 \Delta V_{\rm RP}
 \equiv V_{\min}^{\rm RP}-V_{\min}
 =\frac{\delta_{G,T}^2-\delta_G^2}{g^2\mathcal A_N}\geq 0,
 \label{eq:rankenergygap}
\end{align}
measures the additional energy required to preserve the full rank of
the gauge symmetry.  If this quantity is strictly positive, the system can
lower its energy below that of any rank-preserving configuration only
by reducing the rank.  Note that this energy difference does not
necessarily correspond to an energy barrier between configurations.

While eq.~\eqref{eq:saturationcriterion} determines whether a
rank-preserving vacuum exists, it does not fully determine the
symmetry of the vacuum.  Even when $\delta_G=\delta_{G,T}$,
rank-preserving and rank-reducing vacua may coexist on the same
bundle.  When $\delta_G<\delta_{G,T}$, the rank must be reduced at
every absolute minimum, but the amount of rank reduction is not
determined by this criterion.  In either case, further information is
needed to identify the residual gauge groups and to determine whether
the vacuum is unique up to gauge equivalence.
To address these questions, we next investigate
the vacuum configurations in terms of the constant
data $X$ and $Q_i$ introduced in
section~\ref{sec:boundsaturation}.

\subsection{Gauge equivalence and the vacuum moduli space}
\label{sec:gaugequotient}

In section~\ref{sec:boundsaturation}, we showed that all
configurations attaining the absolute minimum of the energy can be
constructed from the constant data $X$ and $Q_i$ satisfying
eq.~\eqref{eq:vacuumtupleconditions} with $\norm{X}=\delta_G$.
Different choices of these data, however, need not describe physically
distinct vacua.  We therefore first investigate under what conditions
two such configurations are gauge equivalent.

Recall that, in the construction in section~\ref{sec:boundsaturation},
the connection and the twist matrices are expressed in a gauge basis
that may depend on the choice of $X$ and $Q_i$.  Nevertheless, as
discussed in appendix~\ref{app:curvatureorbit}, gauge equivalence on
the original bundle can be examined directly in the normal form of
eq.~\eqref{eq:vacuumcanonicalform}, by considering smooth changes of
gauge basis relating both the connections and the twist matrices.

Suppose that a smooth change of gauge basis $h(u)$ relates two such
configurations specified by $(X,Q_i)$ and $(X',Q'_i)$.  The
transformation law for the magnetic field requires
$X'=h(u)Xh(u)^{-1}$.  Substituting this relation into the
transformation law for the connection, we obtain
\begin{align}
 X'\alpha=hXh^{-1}\alpha-i(\dd h)h^{-1}
         =X'\alpha-i(\dd h)h^{-1}.
\end{align}
It follows that $\dd h=0$, so that $h(u)=h_0\in G$ is independent of
the coordinates.  The transformation law for the twist matrices then
gives $Q'_i=h_0Q_ih_0^{-1}$.  Conversely, if such a constant matrix
$h_0$ exists, the two configurations are related by a change of gauge
basis.

Thus, two configurations of the normal form are gauge equivalent if
and only if there exists a single element $h_0\in G$ satisfying
\begin{align}
 X'=h_0Xh_0^{-1},\qquad
 Q'_i=h_0Q_ih_0^{-1}\quad\text{for all }i.
\label{eq.gteq_normal}
\end{align}
Note the difference between this condition and the equivalence of
twist matrices discussed in section~\ref{sec:equivalenttwists}.  In
the latter case, the fixed-point matrices need only be conjugate
independently at each fixed point.  For gauge equivalence of the
normal-form configurations, however, the relative orientations of $X$
and all the $Q_i$ must also be preserved.

The above discussion also allows us to determine the stabilizer
$G_{\rm stab}(A)$ of a critical connection, as defined in
section~\ref{sec:residual}.  Setting $X'=X$ and $Q'_i=Q_i$ in
eq.~\eqref{eq.gteq_normal}, we find that the gauge transformations
preserving the configuration are precisely the constant
transformations that commute with $X$ and all the $Q_i$.  Hence, the
stabilizer is given by
\begin{align}
 G_{\rm stab}(X,Q)
 \equiv C_G(X)\cap\bigcap_i C_G(Q_i), 
 \label{eq:normalstabilizer}
\end{align}
where $C_G(X)$ and $C_G(Q_i)$ are the centralizers of $X$ and $Q_i$ in
$G$, respectively.  This group is therefore isomorphic to
$G_{\rm stab}(A)$, but is represented by constant gauge
transformations in the gauge basis of
eq.~\eqref{eq:vacuumcanonicalform}.

For any smooth critical connection, we obtain two consequences of
eq.~\eqref{eq:normalstabilizer}.  First, $X$ is called regular if its
centralizer $C_G(X)$ is a maximal torus $T$. In $\SU(n)$ this means
that $X$ has distinct eigenvalues.  Since $[Q_i,X]=0$ by
eq.~\eqref{eq:vacuumtupleconditions}, all the $Q_i$ belong to $T$ if
$X$ is regular.  Equation~\eqref{eq:normalstabilizer} then gives
$G_{\rm stab}(X,Q)=T$, and the rank is preserved.  Rank preservation
can also occur for nonregular $X$, as in the magnetized $\SU(3)$
vacuum discussed in section~\ref{sec:centralminima}.\footnote{ As we
  show below, the magnetic field in the classical vacuum is uniquely
  determined up to conjugation.  Thus, if $X$ is regular in one
  absolute minimum, every absolute minimum preserves the rank. For
  $\SU(n)$ on the two orbifolds considered here, $X$ in the classical
  vacuum can be regular only for $n\le3$.  Since all the $Q_i$ belong
  to a common maximal torus and satisfy $Q_i^N=I$, we have
  $e^{iNX}=I$.  Thus, $K=-NX/(2\pi)$ has distinct integer eigenvalues.
  Since $X$ is a shortest logarithm, the difference between any two
  eigenvalues of $K$ cannot exceed $N$, as follows from the norm
  comparisons in appendix~\ref{app:logs}.  Thus, $n\le N+1$. For $N=3$
  and $n=4$, the four distinct integers must be consecutive, so their
  sum cannot vanish.  This further excludes $n=4$.}

Second, we consider a critical connection with a nonzero magnetic
field, namely, $X\ne 0$.  Since $[X,Q_i]=0$ by
eq.~\eqref{eq:vacuumtupleconditions}, the gauge transformations
$h=e^{i\epsilon X}$ belong to the stabilizer in
eq.~\eqref{eq:normalstabilizer}.  Thus, $X$ itself is a nonzero
generator of the residual gauge symmetry.  Furthermore, by
eq.~\eqref{eq:normalstabilizer}, all the generators of the residual
gauge symmetry commute with $X$.  We therefore have, in the gauge
basis of eq.~\eqref{eq:vacuumcanonicalform},
\begin{align}
 X\ne 0,\qquad X\in\mathfrak g_{\rm stab}(A),\qquad
 [X,t]=0\quad\text{for all }t\in\mathfrak g_{\rm stab}(A).
 \label{eq:nonflatcenter}
\end{align}
Hence, the Lie algebra of the residual gauge symmetry
$\mathfrak g_{\rm stab}(A)$ contains at least one $\mathfrak u(1)$
factor spanned by $X$.  In particular, a nonzero magnetic field cannot
completely break the continuous gauge symmetry at a critical
connection.

We next examine whether the magnetic field at the absolute minimum is
uniquely determined up to conjugation.
Equation~\eqref{eq:minimumlogchain} shows that all absolute minima
have the same value of $\norm{X}$. In general, two generators with the
same norm are not necessarily related by conjugation. Nevertheless, we
show below that the curvature parameters $X$ of all absolute minima
are related by conjugation in $G$.

Let $\mathfrak A$ denote the closed fundamental Weyl alcove in a
chosen Cartan subalgebra.  Every conjugacy class of $G$ is represented
uniquely by $e^{iY}$ with $Y\in\mathfrak A$, and we have
$d_G(I,e^{iY})=\norm{Y}$.  Furthermore, all shortest logarithms of a
given group element are related by conjugation in $G$.  Let
$\mathcal P_{\cC}$ be the set of points $Y\in\mathfrak A$ such that
$e^{iY}$ belongs to the product of the prescribed conjugacy classes
$\prod_i\cC_i$.  An important mathematical result is that
$\mathcal P_{\cC}$ is a compact convex polytope
\cite{MeinrenkenWoodward1998,TelemanWoodward2003}; for $\SU(n)$, the
inequalities describing this polytope were obtained in
ref.~\cite{AgnihotriWoodward1998}. Thus, the minimization of the
group distance defining $\delta_G$ can be expressed as
\begin{align}
 \delta_G^2=\min_{Y\in\mathcal P_{\cC}}\norm{Y}^2.
\end{align}
Since the squared norm is a strictly convex function and
$\mathcal P_{\cC}$ is convex, this minimum is attained at a unique
point, which we denote by $X_*$.  We denote the corresponding flux
matrix in the classical vacuum by $K_*\equiv -NX_*/(2\pi)$.  Further
details of the above argument are given in
appendix~\ref{app:curvatureorbit}.

Combining the uniqueness of $X_*$ with eq.~\eqref{eq:minimumlogchain},
we find that the curvature parameter $X$ of every absolute minimum is
conjugate to $X_*$. Thus, the magnetic fields of all absolute minima
can be brought to the same constant matrix $\Phi=X_*/\mathcal A_N$
by appropriate choices of gauge basis.
This does not, however, imply gauge equivalence of all absolute
minima, since gauge equivalence requires simultaneous conjugation
of $X$ and all the $Q_i$, as shown in eq.~\eqref{eq.gteq_normal}.
Although the centralizer of the magnetic field is uniquely
determined up to conjugation by the prescribed fixed-point conjugacy
classes, the residual gauge symmetry can still depend on the
remaining constant data $Q_i$, as seen from
eq.~\eqref{eq:normalstabilizer}.

As shown above, we can choose a gauge basis for every absolute minimum
in which $X=X_*$. Let us denote the centralizer of $X_*$ by
$H_{X_*}\equiv C_G(X_*)$. Within the normal form, the remaining
freedom in the choice of gauge basis consists of constant
transformations belonging to $H_{X_*}$.  By
eq.~\eqref{eq:vacuumtupleconditions}, the remaining constant data
$Q_i$ must belong to $\cC_i\cap H_{X_*}$ and their ordered product
must be $e^{iX_*}$.  Conversely, any such choice of $Q_i$ gives an
absolute minimum. Therefore, the space of absolute minima modulo gauge
equivalence, which we denote by $\mathcal M_{\min}$, is written as
follows:
\begin{align}
\mathcal M_{\min}\simeq
\frac{
\left\{
(Q_i)\;\middle|\;
Q_i\in\mathcal C_i\cap H_{X_*},
\;
\prod_i Q_i=e^{iX_*}
\right\}
}{H_{X_*}}.
 \label{eq:vacuummoduli}
\end{align}
Here, the quotient is taken with respect to simultaneous conjugation
by elements of $H_{X_*}$. Note that the intersection
$\cC_i\cap H_{X_*}$ need not be a single conjugacy class of $H_{X_*}$.
All elements of this intersection must therefore be included in the
classification.

We have thus reduced the classification of all absolute minima to a
finite-dimensional problem in the corresponding compact simply
connected Lie group $G$.  For a given set of fixed-point conjugacy
classes, the minimum energy is uniquely determined, and the magnetic
field is uniquely determined up to conjugation. However, the relative
orientations of the matrices $Q_i$ within the centralizer of the
magnetic field can still distinguish gauge-inequivalent vacua. In
particular, these vacua may have different residual gauge symmetries,
as seen from eq.~\eqref{eq:normalstabilizer}.  In the next subsection,
we use these results to derive general properties of the classical
vacua from the fixed-point data.

\subsection{Rank preservation and vacuum uniqueness from fixed-point data}
\label{sec:vacuumcriteria}

As shown in eq.~\eqref{eq:normalstabilizer}, the residual gauge
symmetry of a critical connection is determined by the constant data
$X$ and $Q_i$.  In general, the prescribed conjugacy classes $\cC_i$
do not uniquely determine the relative orientations of the matrices
$Q_i$.  However, if a fixed-point matrix $P_i$ belongs to the center
of $G$, its conjugacy class consists of a single element, and hence
$Q_i=P_i$ for any critical connection.  Thus, the freedom in choosing
the matrices $Q_i$ is restricted when some of the fixed-point matrices
belong to the center of $G$.  In this subsection, we investigate what
general statements can be made about the residual gauge symmetry and
the structure of the classical vacua in such cases.

An element of $G$ is called central if it belongs to the center of
$G$, denoted by $Z(G)$. We first consider the case in which at most
two fixed-point matrices $P_i$ are noncentral.  We show that
\begin{align}
 \#\{i\mid P_i\notin Z(G)\}\leq 2
 \quad\Longrightarrow\quad
 \operatorname{rank} G_{\rm stab}(A)^0=\operatorname{rank} G,
 \label{eq:rankpreservationcenter}
\end{align}
for every smooth critical connection $A$.
Thus, every absolute minimum preserves the rank of $G$.

To prove this, consider a critical connection in the normal form of
eq.~\eqref{eq:vacuumcanonicalform}. It suffices to show that all the
$Q_i$ and the one-parameter subgroup $\{e^{itX}\mid t\in\mathbb R\}$
lie in a common maximal torus of $G$.  By
eq.~\eqref{eq:vacuumtupleconditions}, all the $Q_i$ commute with $X$
and hence belong to the centralizer $H\equiv C_G(X)$.  Since $H$ is
the centralizer of the torus obtained as the closure of the
one-parameter subgroup $\{e^{itX}\mid t\in\mathbb R\}$, it is
connected and has the same rank as $G$~\cite{BorelFriedmanMorgan2002}.
Suppose that two matrices $Q_j$ and $Q_k$ do not belong to $Z(G)$, and
let $z\in Z(G)$ denote the product of all the other fixed-point
matrices.  Since $z$ commutes with all the elements of $G$, the
product condition in eq.~\eqref{eq:vacuumtupleconditions} can be
written as
\begin{align}
 e^{iX}=zQ_jQ_k,
\end{align}
where $j$ and $k$ are chosen according to the order of the product.
Since $H$ is connected, we can choose a maximal torus $T$ of $H$
containing $Q_j$.  By the definition of $H$, the elements $e^{itX}$
belong to the center of $H$ and hence belong to $T$ for any $t$.
Furthermore, since $H$ has the same rank as $G$, $T$ is also a maximal
torus of $G$ and contains every element of $Z(G)$.  In particular, we
have $z\in T$.  It then follows that
\begin{align}
 Q_k=z^{-1}Q_j^{-1}e^{iX}\in T.
 \label{eq:twononcentraltoral}
\end{align}
Thus, all the $Q_i$ belong to the same maximal torus $T$, and $X$
belongs to its Hermitian Cartan subalgebra.  By
eq.~\eqref{eq:normalstabilizer}, the stabilizer $G_{\rm stab}(X,Q)$
contains $T$, and hence the rank of $G$ is preserved.  The same
argument applies when fewer than two fixed-point matrices do not
belong to $Z(G)$, by replacing the absent matrices in the above
argument by the identity. In this derivation, no condition of energy
minimization has been imposed, so the result holds for all smooth
critical connections.

Since an absolute minimum always exists,
eq.~\eqref{eq:saturationcriterion} implies that
$\delta_G=\delta_{G,T}$ for such boundary conditions.  Combining
eq.~\eqref{eq:rankpreservationcenter} with the discussion of regular
$X$ in section~\ref{sec:gaugequotient}, we find that rank reduction at
a critical connection is possible only if at least three fixed-point
matrices do not belong to $Z(G)$ and $X$ is not regular.  These two
conditions are necessary but not sufficient for rank reduction, as we
will see in an example in section~\ref{sec:rankreduction}.

We next consider the case in which at most one fixed-point matrix
$P_i$ does not belong to $Z(G)$.  In this case, we can explicitly
determine the minimum energy and establish the following result:
\begin{align}
 \#\{i\mid P_i\notin Z(G)\}\leq 1
 \quad\Longrightarrow\quad
\text{a unique vacuum up to gauge equivalence}.
 \label{eq:vacuumuniquenesscenter}
\end{align}

To see this, let $P$ denote the fixed-point matrix that does not
belong to $Z(G)$, and let $z\in Z(G)$ be the product of all the other
fixed-point matrices.  If all the fixed-point matrices belong to
$Z(G)$, we take $P=I$ and let $z$ be their product.  Since $z$ belongs
to $Z(G)$, the ordered product of any choice of representatives
$Q_i\in\cC_i$ is conjugate to $zP$.
Thus, $\delta_G=d_G(I,zP)$ holds, and
from eq.~\eqref{eq:attainedminimum}, we have
\begin{align}
    V_{\min}=\frac{d_G(I,zP)^2}{g^2\mathcal A_N}.
    \label{eq:centraltheorem}
\end{align}

We next examine the uniqueness of the classical vacuum.  As shown in
the previous subsection, we can choose a gauge basis in which $X=X_*$
for every absolute minimum.  All the matrices $Q_i\in Z(G)$ are
uniquely determined by their conjugacy classes.  If there is one
fixed-point matrix $P$ that does not belong to $Z(G)$, the
corresponding representative $Q\in[P]$ must satisfy $zQ=e^{iX_*}$.
Thus, we obtain $Q=z^{-1}e^{iX_*}$, and this matrix is also uniquely
determined once $X_*$ is fixed.  Consequently, there is only one
possible choice of the constant data $X$ and $Q_i$ in this gauge
basis.  By the gauge-equivalence condition in
eq.~\eqref{eq.gteq_normal}, the classical vacuum is therefore unique
up to gauge equivalence.

We now determine the residual gauge symmetry of this vacuum.  By
construction, all the $Q_i$ except possibly one belong to $Z(G)$ and
hence commute with every element of $G$.  The remaining matrix
$Q=z^{-1}e^{iX_*}$, if present, commutes with every element of
$C_G(X_*)$.  Thus, by eq.~\eqref{eq:normalstabilizer}, we obtain
\begin{align}
 G_{\rm stab}(X_*,Q)=C_G(X_*).
\end{align}
In this case, the residual gauge symmetry of the classical
vacuum is completely determined by the magnetic field.

For later use, we consider the special case in which only one
fixed-point matrix differs from the identity.  Let $P$ denote this
matrix, and choose its representative in the conjugacy class such that
$e^{iX_*}=P$.  The minimum energy and the corresponding flux matrix
are then given by
\begin{align}
 V_{\min}=\frac{d_G(I,P)^2}{g^2\mathcal A_N},\qquad
 K_*=-\frac{N}{2\pi}X_*,\qquad e^{iX_*}=P.
 \label{eq:single}
\end{align}
Explicit expressions for the group distance in $\SU(n)$ are given in
appendix~\ref{app:sunlogs}.

Another interesting case is that in which all the fixed-point matrices
belong to the center of $G$.  If their product is the identity, the
unique classical vacuum has $X_*=0$ and preserves the full gauge
symmetry $G$.  Otherwise, the boundary conditions require a nonzero
magnetic field in the classical vacuum.  Although the full gauge
symmetry is allowed locally at every fixed point, the magnetic field
can break the gauge symmetry while preserving its rank.  We discuss
this mechanism in more detail in section~\ref{sec:centralminima}.

For more general boundary conditions, to determine the minimum energy,
we must examine the possible relative orientations of the
representatives $Q_i$ of the prescribed conjugacy classes.  In the
next section, we focus on $\SU(n)$ gauge theories and explicitly
determine the minimum energy for various choices of the fixed-point
eigenvalues.

\section{Classical vacua in \texorpdfstring{$\SU(n)$}{SU(n)}
  gauge theories}
\label{sec:sunclassification}

In this section, we apply the general results obtained in the
preceding sections to $\SU(n)$ gauge theories on $T^2/\ZZ_2$ and
$T^2/\ZZ_3$.  For $T^2/\ZZ_2$, we derive an explicit formula for the
minimum energy for arbitrary $n$ and show that every magnetized vacuum
is unique up to gauge equivalence and preserves the rank.  For
$T^2/\ZZ_3$, we determine the minimum energy for all possible choices
of the fixed-point conjugacy classes in $\SU(2)$ and $\SU(3)$ gauge
theories and investigate the uniqueness and residual gauge symmetries
of the vacua.  We also show that $\SU(4)$ is the smallest $\SU(n)$
gauge group for which rank reduction can be required by energy
minimization on these orbifolds.

These results also show that bundles admitting no flat connection are
not rare among the allowed choices of fixed-point conjugacy classes.
In particular, on $T^2/\ZZ_2$, the fraction of such bundles approaches
$1/3$ in the large-$n$ limit.

Before presenting these results, we note a general property of flat
vacua in $\SU(n)$ gauge theories on the two orbifolds.  In
ref.~\cite{Kawamura:2022OrbifoldBC}, it is shown that each equivalence
class of constant twists on these two orbifolds admits a diagonal
representative, in a formulation allowing global $U(n)$
transformations.\footnote{ The orbifolds $T^2/\ZZ_4$ and $T^2/\ZZ_6$
  are also discussed in ref.~\cite{Kawamura:2022OrbifoldBC}.  In those
  cases, it is shown that constant twists that have no diagonal
  representative exist.} In appendix~\ref{app:flat}, we show directly
in our setting that, whenever a bundle admits a flat connection, one
can construct diagonal constant twists with the same fixed-point
conjugacy classes at each labeled fixed point.  By the bundle
equivalence established in section~\ref{sec:equivalenttwists}, these
twists give a rank-preserving flat vacuum on the original
bundle. Thus,
\begin{align}
 \delta_{\SU(n)}=0\quad\Longrightarrow\quad
 \delta_{\SU(n),T}=0\qquad (N=2,3).
 \label{eq:sunflatRP}
\end{align}
This does not imply that every flat vacuum preserves the rank, since
gauge-inequivalent flat vacua on the same bundle can have different
residual gauge symmetries, as we will see in
section~\ref{sec:rankreduction}. However, the above result implies
that rank reduction can be required by minimizing the classical energy
only when the boundary conditions forbid a flat connection. In other
words, unavoidable rank reduction requires a nonzero magnetic field in
the vacuum.

\subsection{Vacua on \texorpdfstring{$T^2/\ZZ_2$}{T2/Z2}}
\label{sec:z2fullminimum}

In this subsection, we determine the minimum energy for arbitrary
fixed-point conjugacy classes in $\SU(n)$ gauge theories on
$T^2/\ZZ_2$.  Since each fixed-point matrix satisfies $P_i^2=I$ and
$\det P_i=1$, its conjugacy class is specified by the even number of
negative eigenvalues, which we denote by $2r_i$. Thus, we have
\begin{align}
 \cC_i&=\bigl[\diag(-I_{2r_i},I_{n-2r_i})\bigr],
 \qquad
 0\leq r_i\leq\lfloor n/2\rfloor,
 \qquad i=0,1,2,3.
 \label{eq:z2fullclasses}
\end{align}
Here and below, we use $\diag(A_1,\ldots,A_s)$ to denote a
block-diagonal matrix with diagonal blocks $A_1,\ldots,A_s$.  We
denote the $k\times k$ identity and zero matrices by $I_k$ and $0_k$,
respectively.  Blocks of size zero are omitted.

For $r_{\rm tot}=\sum_i r_i$, $r_{\max}=\max_i r_i$, and
$r_{\min}=\min_i r_i$, we define
\begin{align}
 q&\equiv \max\{0,\,2r_{\max}-r_{\rm tot},\,
                   r_{\rm tot}-2r_{\min}-n\}.
 \label{eq:z2fullq}
\end{align}
As shown in appendix~\ref{app:z2fullproof},
the two distances introduced in the preceding sections
are given by
\begin{align}
 \delta_{\SU(n)}^2=\delta_{\SU(n),T}^2=2q\pi^2.
 \label{eq:z2fulldistance}
\end{align}
Thus, by eq.~\eqref{eq:saturationcriterion}, every $\SU(n)$ bundle on
$T^2/\ZZ_2$ admits a rank-preserving vacuum.

By eqs.~\eqref{eq:attainedminimum} and~\eqref{eq:units}, 
the absolute minimum of the energy is given by
\begin{align}
 V_{\min}=qV_2.
 \label{eq:z2fullenergy}
\end{align}
A flux matrix attaining this minimum and the corresponding
curvature parameter are given by
\begin{align}
 K_*=\diag(I_q,-I_q,0_{n-2q}),\qquad
 X_*=-\pi K_*.
 \label{eq:z2fullK}
\end{align}
Here and in the other explicit examples, we use $X_*$ and $K_*$ for
convenient representatives of their conjugacy classes, without
requiring $X_*\in\mathfrak A$ introduced in section~\ref{sec:gaugequotient}.
Thus, the integer $q$ counts the number of pairs of opposite unit
fluxes in the classical vacuum.
A compatible flat connection exists if and only if $q=0$,
or equivalently,
\begin{align}
 2r_{\max}\leq r_{\rm tot},\qquad
 r_{\rm tot}-2r_{\min}\leq n.
 \label{eq:z2fullflat}
\end{align}
The multiplicities of the fixed-point eigenvalues therefore determine
not only whether a flat connection exists but also the amount of
magnetic energy required in the vacuum when flat connections are
forbidden.  This result holds for arbitrary $n$ and for any allowed
choice of the four fixed-point conjugacy classes.

As an application of eq.~\eqref{eq:z2fullenergy}, consider the
magnetic background with $K=\diag(I_r,-I_r,0_{n-2r})$ in $\SU(n)$,
where $1\leq r\leq\lfloor n/2\rfloor$.  Its energy is $rV_2$.  Let us
consider two different bundles that admit this same magnetic
background and compare their minimum energies.  For $L_0=L_1=L_2=0$ in
eq.~\eqref{eq:z2twists}, the fixed-point multiplicities are
$(r_0,r_1,r_2,r_3)=(0,0,0,r)$, and the minimum energy is
$V_{\min}=rV_2$.  On the other hand, choosing $L_0=K$ and $L_1=L_2=0$
gives $(r_0,r_1,r_2,r_3)=(r,r,r,0)$.  In this case, the minimum energy
is
\begin{align}
 V_{\min}=\max(0,3r-n)V_2.
\end{align}
This reduction of the minimum energy can be understood by decomposing
the background gauge field and its twist matrices into blocks.  By
reordering the diagonal entries of $K$, the original background can be
written as a direct sum of $r$ two-dimensional blocks with flux matrix
$\diag(1,-1)$ and $n-2r$ trivial one-dimensional blocks with vanishing
flux and identity twists.  For the choice $L_0=K$ and $L_1=L_2=0$,
each two-dimensional block has the fixed-point matrices
$(-I_2,-I_2,-I_2,I_2)$ and contributes $V_2$ to the energy.  We call
such a block a magnetic block.

A magnetic block together with a trivial one-dimensional block can be
replaced by a three-dimensional block with the fixed-point matrices
\begin{align}
 \bigl(
 \diag(-1,-1,1),\
 \diag(-1,1,-1),\
 \diag(1,-1,-1),\
 I_3
 \bigr).
\end{align}
Since the product of these four matrices is the identity, we can
choose a flat connection for this block.  We call it a flat block.
This replacement preserves the eigenvalue multiplicities at every
fixed point and reduces the energy by $V_2$.  Thus, of the original
$r$ magnetic blocks, $\min(r,n-2r)$ can be replaced by flat blocks,
yielding a configuration with precisely $q=\max(0,3r-n)$ magnetic
blocks that attains the absolute minimum.

This shows that embedding the same magnetic background into a larger
gauge group can lower the minimum energy and can even remove the
obstruction to flatness.  The $\SU(5)$ example in
section~\ref{sec:su5example} illustrates this reduction of the minimum
energy with $r=2$ and $n=5$, where one of the two magnetic blocks is
replaced by a flat block, giving $V_{\min}=V_2$.

As discussed in section~\ref{sec:vacuumcriteria} and further examined
in section~\ref{sec:centralminima}, magnetized vacua can appear when all
the fixed-point matrices belong to the center of $G$.  On the other
hand, magnetized vacua can arise even when none of the four fixed-point
matrices are central.  Restricting
$1\leq r_i\leq\lfloor(n-1)/2\rfloor$ in eq.~\eqref{eq:z2fullq}, one
finds that such magnetized vacua are possible for odd $n\geq 7$ and even
$n\geq 10$.  For example, in $\SU(7)$ with
$(r_0,r_1,r_2,r_3)=(3,3,3,1)$, eq.~\eqref{eq:z2fullq} gives $q=1$.

We can also count the number of bundles with a given minimum energy.
Writing $n=2m+\varepsilon$, where $\varepsilon=0,1$, we have $(m+1)^4$
possible choices of the four fixed-point conjugacy classes, with
fixed-point permutations counted separately.  The two nontrivial terms
in the maximum in eq.~\eqref{eq:z2fullq} cannot both be positive,
since their sum is $2(r_{\max}-r_{\min})-n\leq0$.  Consider first the
case $2r_{\max}-r_{\rm tot}=k>0$.  The index attaining $r_{\max}$ is
unique, and the corresponding $r_i$ equals the sum of the other three
$r_j$ plus $k$.  The other three nonnegative integers must therefore
have a sum no greater than $m-k$, giving $4\binom{m-k+3}{3}$ choices.
For the second case, the replacement $r_i\to m-r_i$ reduces the
counting to the first case with $k$ replaced by $k+\varepsilon$.
Thus, the number $\mathcal N_k$ of bundles with $V_{\min}=kV_2$ is
\begin{align}
 \mathcal N_k
 =4\left[
 \binom{m-k+3}{3}
 +\binom{m-k+3-\varepsilon}{3}
 \right],
 \qquad k=1,\ldots,m.
 \label{eq:z2sectorcount}
\end{align}
Here a binomial coefficient is understood to vanish when its upper
argument is smaller than its lower argument.

Summing over the positive values of $k$, we obtain the total number
$\mathcal N_{\rm mag}$ of bundles requiring a nonzero magnetic field
in the classical vacuum:
\begin{align}
 \mathcal N_{\rm mag}
 =4\left[
 \binom{m+3}{4}
 +\binom{m+3-\varepsilon}{4}
 \right].
 \label{eq:z2magneticcount}
\end{align}
The remaining $(m+1)^4-\mathcal N_{\rm mag}$ bundles admit flat
connections.  It is noteworthy that
$\mathcal N_{\rm mag}/(m+1)^4\to 1/3$ as $n\to\infty$.  Thus, even at
large $n$, a substantial fraction of the allowed choices of
fixed-point conjugacy classes require nonzero curvature in the
classical vacuum.

As noted above, every $\SU(n)$ bundle on $T^2/\ZZ_2$ admits a
rank-preserving vacuum.  For $q>0$, as shown in
appendix~\ref{app:z2fullproof}, we can establish a stronger result:
the magnetized vacuum is unique up to gauge equivalence and necessarily
preserves the rank.  Its residual gauge group is given by
\begin{align}
    G_{\rm stab}\simeq
    \mathrm S\left(\mathrm{U}(q)\times\mathrm{U}(q)
        \times\prod_{i=0}^3\mathrm{U}(a_i(\tilde p))\right),
 \label{eq:z2magneticstabilizer}
\end{align}
where $\tilde p$ is the unique sign pattern satisfying
$\prod_i \tilde p_i=-1$ and
$\ell_{\tilde p}=n-\sum_{i=0}^3 a_i(\tilde p)=2q>0$, and
$a_i(\tilde p)$ is defined in eq.~\eqref{eq:z2neighborsizes}.  Factors
with vanishing dimensions are omitted.  Thus, the coexistence of
rank-preserving and rank-reducing vacua on the same bundle is possible
only in the flat sectors on this orbifold.  Furthermore, as we will
show in section~\ref{sec:scalars}, none of these magnetized vacua has
physical massless scalar modes.

As a simple application of the above results, consider $\SU(2)$ gauge
theories.  In this case, every fixed-point matrix belongs to the
center of $\SU(2)$ and can be written as $P_i=\epsilon_i I_2$, where
$\epsilon_i=\pm1$.  The minimum energy in eq.~\eqref{eq:z2fullenergy}
reduces to
\begin{align}
 V_{\min}=\frac{1-\epsilon}{2}V_2,\qquad
 \epsilon\equiv\prod_{i=0}^3\epsilon_i.
 \label{eq:su2minimum}
\end{align}
Of the 16 possible choices of the fixed-point signs, eight admit flat
connections and the remaining eight require a magnetic field with
minimum energy $V_2>0$.  Furthermore, by
eq.~\eqref{eq:vacuumuniquenesscenter}, the vacuum is unique up to
gauge equivalence for every choice of the fixed-point signs.  The
residual gauge symmetry is $\SU(2)$ for $\epsilon=1$ and $\U(1)$ for
$\epsilon=-1$.  The latter case is an example of gauge symmetry
breaking induced by a magnetic field while preserving the full gauge
symmetry at every fixed point, which we discuss in
section~\ref{sec:centralminima}.

The flat sectors can also be studied in connection with the
classification of constant orbifold
twists~\cite{Kawamura:2022OrbifoldBC,TakeuchiInagaki2024Trace}.
Products of involution classes have also been studied in the context
of complex Grassmannians~\cite{LimLuYe2026}.  Our result in
eq.~\eqref{eq:z2fullenergy} determines the minimum energy also in the
sectors that do not admit flat connections.

For the common Cartan backgrounds with the twists in
eq.~\eqref{eq:z2twists}, the absence of NO tachyons provides
another criterion for attaining the absolute minimum.  We discuss this
result in section~\ref{sec:scalars}; see
eq.~\eqref{eq:z2modecriterion}.

\subsection{Vacua on \texorpdfstring{$T^2/\ZZ_3$}{T2/Z3}}
\label{sec:su2z3}

We next consider $\SU(n)$ gauge theories on $T^2/\ZZ_3$.  Since each
fixed-point matrix satisfies $P_i^3=I$,
its eigenvalues lie in $\{1,\omega,\omega^2\}$,
where $\omega=e^{2\pi i/3}$.  We first
determine the minimum energy for all possible choices of the
fixed-point conjugacy classes in $\SU(2)$ and $\SU(3)$ gauge theories.
We then present an $\SU(4)$ example in which energy minimization
necessarily leads to rank reduction.

\paragraph{The \texorpdfstring{$\SU(2)$}{SU(2)} sectors.}

For $\SU(2)$, the possible conjugacy classes are $[I_2]$ and $[Q]$,
where $ Q=\diag(\omega,\omega^{-1})$.  Let $t$ denote the number of
fixed points with the conjugacy class $[Q]$.  There are $2^3=8$
possible choices of the fixed-point conjugacy classes, and the minimum
energy is given by
\begin{align}
 V_{\min}=
 \begin{cases}
  V_3 & (t=1),\\
  0   & (t=0,2,3).
 \end{cases}
 \label{eq:su2z3minimum}
\end{align}
For $t=1$, the result follows directly from eq.~\eqref{eq:single}.
For $t=2$ and $t=3$, we can choose representatives such that their
products are $QQ^{-1}=I$ and $Q^3=I$, respectively.  Thus, three of
the eight bundles require a nonzero magnetic field in the classical
vacuum, while the remaining five admit flat connections.

In every sector, the minimum energy can be attained by the common
Cartan construction, and hence $\delta_{\SU(2)}=\delta_{\SU(2),T}$.
In particular, rank reduction is never required by energy minimization
in $\SU(2)$ gauge theories on $T^2/\ZZ_3$.  For the three sectors that
do not admit flat connections, the vacuum is unique up to gauge
equivalence and the residual gauge symmetry is $\U(1)$, by the results
of section~\ref{sec:vacuumcriteria}.

\paragraph{The \texorpdfstring{$\SU(3)$}{SU(3)} sectors.}

For $\SU(3)$, the four possible conjugacy classes are
$Z_a$ $(a=0,1,2)$ and $\mathcal D$, which are given by 
\begin{align}
  Z_a=\{\omega^a I_3\},\qquad
  \mathcal D=[D],\qquad D=\diag(1,\omega,\omega^2).
 \label{eq:su3classes}
\end{align}
Here, the first three classes consist of elements of the center of
$\SU(3)$.  Since there are three labeled fixed points, we have 
$4^3=64$ possible choices of the fixed-point conjugacy classes.  We
classify these choices according to the number $t$ of fixed points
with the conjugacy class $\mathcal D$.

The minimum energies and the properties of the corresponding vacua are
summarized in table~\ref{tab:64}.  For $t=0,1$, the minimum energy and
the residual gauge symmetry follow directly from
eqs.~\eqref{eq:vacuumuniquenesscenter}--\eqref{eq:single} and from the
expressions for the group distance in appendix~\ref{app:sunlogs}.
Here and below, $\mathrm{S}(\U(p)\times \U(q))$ denotes the subgroup of
$\SU(p+q)$ consisting of block-diagonal matrices $\diag(A,B)$ with
$A\in \U(p)$, $B\in \U(q)$, and $\det A\,\det B=1$.  In particular,
$\mathrm{S}(\U(2)\times \U(1))$ is isomorphic to
$(\SU(2)\times \U(1))/\ZZ_2$, where the $\ZZ_2$ subgroup is generated
by $(-I_2,-1)$.  For $t=2$, we can choose representatives
$\omega^a I_3$, $D$, and $\omega^{-a}D^{-1}$ at the corresponding
fixed points, whose product is the identity.  For $t=3$, the choice
$(D,D,D)$ also gives the identity product.  Thus, all the sectors with
$t=2,3$ admit flat connections.

For $t\leq 1$, the vacuum is unique up to gauge equivalence by
eq.~\eqref{eq:vacuumuniquenesscenter}.  For $t=2$, let $z$ denote the
central fixed-point matrix and $Q,Q'$ the other two representatives.
At a flat vacuum, they satisfy $QQ'=z^{-1}$.  Once $Q=D$ is chosen by
a simultaneous conjugation, $Q'=z^{-1}D^{-1}$ is uniquely determined.
It follows from the gauge-equivalence condition in
eq.~\eqref{eq.gteq_normal} that the vacuum is unique also in these
sectors.  The residual gauge symmetry is the maximal torus $\U(1)^2$.

The sector with $t=3$ has a different property.  Although all three
fixed-point conjugacy classes are specified and the magnetic field
vanishes at the absolute minimum, the vacuum is not unique up to gauge
equivalence.  As we will see in section~\ref{sec:rankreduction}, flat
vacua with different residual gauge symmetries can coexist on this
bundle.

\begin{table}[tbp]
 \centering
 \small
 \setlength{\tabcolsep}{5pt}
 \begin{tabular*}{\linewidth}
 {@{\extracolsep{\fill}}clccl@{}}
   \toprule
   $t$ & Condition & Number & $V_{\min}/V_3$
   & Minima and stabilizer\\
   \midrule
   0 & $a+b+c=0\pmod3$ & 9 & 0
   & Unique, $\SU(3)$\\
   0 & $a+b+c\ne0\pmod3$ & 18 & 3
   & Unique, $\mathrm{S}(\U(2)\times \U(1))$\\
   1 & Any $Z_a,Z_b$ & 27 & 1
   & Unique, $\U(1)^2$\\
   2 & Any $Z_a$ & 9 & 0
   & Unique, $\U(1)^2$\\
   3 & $(\mathcal D,\mathcal D,\mathcal D)$ & 1 & 0
   &
     $\mathcal M_{\min}\simeq T^2/\ZZ_3$,
     ranks $2$ and $0$\\
 \bottomrule
 \end{tabular*}
 \caption{The 64 labeled $\SU(3)$ bundles on $T^2/\ZZ_3$.
 The integer $t$ denotes the number of fixed points
 with the conjugacy class $\mathcal D$ in
 eq.~\eqref{eq:su3classes}.
 For $t=0$, the three conjugacy classes are
 $(Z_a,Z_b,Z_c)$.
 Fixed-point permutations are counted separately.
 Uniqueness is understood up to gauge equivalence.
 The vacuum moduli space in the last row is
determined in section~\ref{sec:rankreduction}.
}
 \label{tab:64}
\end{table}

It is noteworthy that 45 of the 64 bundles do not admit flat
connections and therefore require nonzero magnetic fields in their
classical vacua. In addition, in all 64 sectors, the minimum energy
can be attained by the common Cartan construction, so that
$\delta_{\SU(3)}=\delta_{\SU(3),T}$.  Thus, as in the $\SU(2)$ case,
rank reduction is never required by energy minimization.  The
coexistence of vacua with different ranks in the sector with $t=3$,
however, illustrates that the equality of the two distances does not
imply that every vacuum preserves the rank.

In the 63 sectors with a unique vacuum, at least one fixed-point
matrix belongs to the center of $\SU(3)$.  As shown in
section~\ref{sec:scalars}, the vacua in these sectors have no physical
scalar zero modes.  In contrast, in the sector with $t=3$, the rank
can be reduced by continuously varying Wilson line phases without
changing the vacuum energy, as we will see in
section~\ref{sec:rankreduction}.

Among the 64 bundles, only eight can be obtained by embedding the
$\SU(2)$ twists discussed above into a root $\SU(2)$ subgroup of
$\SU(3)$.  They correspond to the choices involving only $Z_0$ and
$\mathcal D$. In particular, although the vacuum flux matrix in all 27
sectors with $t=1$ is conjugate to the coroot $\diag(1,-1,0)$, only
three of these sectors can be obtained by such an embedding.  Thus, a
magnetic field taking values in the Lie algebra of a root $\SU(2)$
subgroup does not necessarily imply that the underlying orbifold
bundle can be obtained from that subgroup.

\paragraph{Unavoidable rank reduction in \texorpdfstring{$\SU(4)$}{SU(4)}.}

In all the cases examined so far, there exists at least one
rank-preserving vacuum.  We now show that this is no longer true for
$\SU(4)$ gauge theories on $T^2/\ZZ_3$.

Consider the fixed-point conjugacy classes specified by
\begin{align}
 \operatorname{spec}(P_0)
 =\operatorname{spec}(P_2)
   =(1,\omega,\omega,\omega),\qquad 
 \operatorname{spec}(P_1)
 =(1,1,\omega,\omega^2), 
 \label{eq:su4classes}
\end{align}
where $\operatorname{spec}(P_i)$ denotes the eigenvalues
of $P_i$, counted with multiplicity and without regard
to their ordering.
As shown in appendix~\ref{app:su4gap}, the two distances for these
conjugacy classes are different:
\begin{align}
 \delta_{\SU(4)}^2
 =\frac{2\pi^2}{3}
 <\frac{8\pi^2}{9}
 =\delta_{\SU(4),T}^2.
 \label{eq:su4distances}
\end{align}
Thus, by the general results of section~\ref{sec:rankenergy}, we
obtain
\begin{align}
 V_{\min}=\frac34 V_3
 <V_{\min}^{\rm RP}=V_3.
 \label{eq:su4summary}
\end{align}
This means that every absolute minimum on this bundle has reduced
rank.  The minimum energy among all rank-preserving configurations is
higher than the absolute minimum by $V_3/4$.

The difference between the two energies can be understood from the
corresponding magnetic fields.  A rank-preserving configuration
attaining $V_{\min}^{\rm RP}$ has a flux matrix $K=\diag(-1,0,1,0)$,
up to a permutation of its diagonal entries.  On the other hand, the
flux matrix at the absolute minimum is given by
\begin{align}
 K_*=\diag\left(-\frac12,-\frac12,1,0\right).
 \label{eq:su4minimumflux}
\end{align}
Since $K_*$ does not belong to the coroot lattice of $\SU(4)$, it
cannot be realized within the common Cartan construction of
section~\ref{sec:fieldsattaining}.  However, its two equal eigenvalues
allow noncommuting representatives $Q_i$ while satisfying the
commutation condition in eq.~\eqref{eq:minimizingcentralizer}.  As
shown in appendix~\ref{app:su4gap}, the resulting vacuum is unique up
to gauge equivalence and has the residual gauge symmetry $\U(1)^2$.
Thus, the rank is reduced from 3 to 2.  In
section~\ref{sec:rankreduction}, we examine how the fractional flux is
compatible with the exact $\SU(4)$ cocycle and how rank reduction
arises.

Together with the results for $T^2/\ZZ_2$ and those for $\SU(2)$ and
$\SU(3)$ on $T^2/\ZZ_3$, this example shows that $\SU(4)$ is the
smallest $\SU(n)$ gauge group for which rank reduction can be required
by energy minimization on the two orbifolds considered here.
Furthermore, eq.~\eqref{eq:sunflatRP} shows that this phenomenon
requires a nonzero magnetic field in the classical vacuum.  We thus
obtain the following necessary conditions:
\begin{align}
 \delta_{\SU(n)}<\delta_{\SU(n),T}
 \qquad\Longrightarrow\qquad
 N=3,\quad n\geq4,\quad \delta_{\SU(n)}>0,
 \qquad (N=2,3).
 \label{eq:sunRRnecessary}
\end{align}
These conditions are not sufficient for the strict inequality to hold
for a given choice of the fixed-point conjugacy classes.  When
$\delta_{\SU(n)}<\delta_{\SU(n),T}$, the vacuum magnetic field is
nonzero, so eq.~\eqref{eq:nonflatcenter} also implies that its
residual gauge symmetry contains at least one Abelian Lie algebra
factor.  The rank of the residual gauge symmetry is therefore between
one and $n-2$.

\begin{table}[tbp]
 \centering
 \small
 \setlength{\tabcolsep}{4pt}
 \begin{tabular}{@{}
 >{\raggedright\arraybackslash}p{1.45cm}c
 >{\raggedright\arraybackslash}p{4.1cm}c
 >{\raggedright\arraybackslash}p{5.9cm}@{}}
 \toprule
 $G$ & $N$ & Fixed-point data
 & $\delta_G$ vs. $\delta_{G,T}$
   &  Properties of the minima 
   \\
 \midrule
 Any $G$ & $2,3$
 & At most two $P_i$ outside $Z(G)$ & $=$
 & Every critical connection is RP\\
 Any $G$ & $2,3$
 & At most one $P_i$ outside $Z(G)$ & $=$
 & Unique vacuum, with group $C_G(X_*)$\\
 $\SU(n)$ & $2$
 & All labeled bundles & $=$
 & $V_{\min}=qV_2$, an RP vacuum exists;
   unique vacuum for $q>0$\\
 $\SU(2)$ & $3$
 & All eight labeled sectors & $=$
 & An RP vacuum exists in each sector\\
 $\SU(3)$ & $3$
 & All 64 labeled sectors & $=$
 & 63 unique RP vacua, one sector with
   vacua of different ranks\\
 $\SU(n)$ & $3$
 & Every flat sector & $=$
 & An RP flat vacuum exists\\
 $\SU(4)$ & $3$
 & The data in eq.~\eqref{eq:su4classes} & $<$
 & Unique RR vacuum with group $\U(1)^2$\\
 \bottomrule
 \end{tabular}
 \caption{Summary of the general results in
   section~\ref{sec:vacuumcriteria} and the results for $\SU(n)$ gauge
   theories in this section.  RP and RR mean rank preserving and rank
   reducing, respectively.  The first two rows apply to any compact
   connected simply connected gauge group $G$ in the present setting.
   The existence of a rank-preserving vacuum does not imply that every
   vacuum preserves the rank.}
 \label{tab:saturationcases}
\end{table}

Table~\ref{tab:saturationcases} summarizes the results obtained in
this and the preceding section.  The examples discussed above show
that the fixed-point conjugacy classes can impose nontrivial
constraints not only on the energy and the magnetic field in the
classical vacuum, but also on the residual gauge symmetry.  In the
next section, we investigate the physical mechanisms of symmetry
breaking associated with these constraints.

\section{Physical aspects of classical vacua}
\label{sec:magneticvacua}

In the preceding sections, we determined the classical vacuum energy
and investigated the general structure of the vacuum configurations.
In this section, we examine their physical properties, focusing on the
residual gauge symmetry and the mass spectrum of gauge-field
fluctuations.  We first investigate the patterns of gauge symmetry
breaking induced by a vacuum magnetic field when the full gauge
symmetry is allowed at every fixed point.  We then examine two
distinct mechanisms of rank reduction: one associated with familiar
continuous Wilson-line moduli~\cite{ForsteNillesWingerter2005} and the
other driven by the minimization of the magnetic energy. In the latter
case, we will see how a nontrivial 't~Hooft
flux~\cite{tHooft1979,Gersdorff} can emerge through energy
minimization, even though the original gauge bundle carries no such
flux.  Finally, we study the spectrum of scalar modes, focusing on the
presence or absence of massless modes and the relation between the
absence of NO modes and absolute energy minimality.

\subsection{Flux-induced symmetry breaking despite full fixed-point gauge symmetry}
\label{sec:centralminima}

Suppose that every fixed-point matrix $P_i$ belongs to the center of
$G$. The full gauge symmetry is then allowed at every fixed point,
since $G_i\equiv C_G(P_i)=G$.  As shown in
section~\ref{sec:vacuumcriteria}, even in this case, the boundary
conditions can require a nonzero magnetic field in the classical
vacuum. The resulting magnetic field breaks the low-energy gauge
symmetry.  We now investigate which symmetry breaking patterns can be
realized in this case.

We denote the product of the fixed-point matrices by
$\Pi_N=\prod_i P_i$. Since all the $P_i$ belong to $Z(G)$ and satisfy
$P_i^N=I$, we have
\begin{align}
 \Pi_N\in Z(G),\qquad \Pi_N^N=I.
\end{align}
By the results of section~\ref{sec:vacuumcriteria}, the classical
vacuum is rank preserving and is unique up to gauge equivalence for
each choice of the fixed-point data.  Its curvature parameter $X_*$ is
a shortest Hermitian logarithm of $\Pi_N$, and we have
\begin{align}
 V_{\min}
 =\frac{d_G(I,\Pi_N)^2}{g^2\Area_N},\qquad 
 G_{\rm stab}
 =C_G(X_*)=C_G(K_*).
\end{align}
For $\Pi_N=I$, the vacuum is flat and preserves the full gauge
symmetry.  For $\Pi_N\ne I$, the vacuum has a nonzero magnetic
field. If $G$ is simple, the residual gauge symmetry is necessarily
smaller than $G$, although its rank is preserved.

Thus, the vacuum energy, the magnetic field up to conjugation, and the
residual gauge group are determined by the central product $\Pi_N$.
Conversely, every element of $Z(G)$ satisfying $\Pi_N^N=I$ can be
realized as such a product, by choosing one fixed-point matrix to be
$\Pi_N$ and all the others to be the identity.  We can therefore
determine all possible symmetry breaking patterns induced by the
vacuum magnetic field, while allowing the full gauge symmetry at every
fixed point, by examining the nonidentity elements of the center
satisfying this condition.

For a first example take $G=\SU(3)$ on $T^2/\ZZ_3$ and set
\begin{align}
 K_H=\diag(1,1,-2),\qquad \omega=e^{2\pi i/3}.
 \label{eq:KH}
\end{align}
Choosing $C=R=I$ in eq.~\eqref{eq:z3twists} gives
\begin{align}
 (P_0,P_1,P_2)=(I,I,\omega^2 I_3).
 \label{eq:KHlocalz3}
\end{align}
A shortest traceless logarithm of $\omega^2I_3$ has eigenangles
$(-2\pi/3,-2\pi/3,4\pi/3)$. Therefore
\begin{align}
 d_{\SU(3)}(I,\omega^2I_3)^2=\frac{8\pi^2}{3},\qquad
 V_{\min}=3V_3=V[\bar A_{K_H}], 
 \label{eq:KHminimum}
\end{align}
where $\bar A_{K_H}$ is the Cartan-valued connection in
eq.~\eqref{eq:magneticpotential}.  This connection $\bar A_{K_H}$
realizes the unique classical vacuum up to gauge equivalence.
Although the full $\SU(3)$ symmetry is allowed at all three fixed
points, the vacuum magnetic field breaks the low-energy gauge symmetry
to $\mathrm{S}(\U(2)\times \U(1))$.

The $\SU(n)$ answer also has a simple general form. Write
$\Pi_N=e^{2\pi ia/n}I_n$, with $0\le a<n$ and $Na=0\bmod n$.  Every
traceless logarithm has eigenangles $2\pi(a/n+m_j)$, where $m_j\in\ZZ$
and $\sum_jm_j=-a$. If two integers differ by at least two, bringing
them one unit closer lowers the squared norm without changing the
sum. A shortest logarithm therefore has $a$ entries $m_j=-1$ and $n-a$
entries $m_j=0$. Up to conjugation, we obtain
\begin{align}
  V_{\min}=\frac{\norm{X_a}^2}{g^2\Area_N}
           =\frac{N^2a(n-a)}{2n}\,V_N , 
 \label{eq:suncentralminimum}
\end{align}
where
\begin{align}
   X_a&\equiv 2\pi\,\diag\!\left(\tfrac an I_{n-a},
                          (\tfrac an-1) I_a\right),
       \qquad K_*\equiv -\tfrac{N}{2\pi}X_a. 
\end{align}
Here $\norm{X_a}^2=4\pi^2a(n-a)/n$, and $Na/n\in\ZZ$ ensures
$K_*\in\Lambda_{\rm cr}$.  For $a=0$, the vacuum is flat and preserves
$\SU(n)$.  For $0<a<n$, the residual gauge group is
$\mathrm{S}(\U(n-a)\times \U(a))$.

The condition $Na=0\bmod n$ restricts the possible symmetry breaking
patterns.  In particular, a nonzero vacuum magnetic field is possible
if and only if $\gcd(n,N)>1$.  For $N=2$, a magnetized vacuum is
possible only for $n=2m$, with $a=m$.  For $N=3$, it is possible only
for $n=3m$, with $a=m$ or $2m$.  The corresponding residual gauge
groups are
\begin{align}
 G_{\rm stab}
 &=
 \begin{cases}
 \mathrm{S}(\U(m)\times \U(m)), & N=2,\quad n=2m,\\
 \mathrm{S}(\U(2m)\times \U(m)), & N=3,\quad n=3m.
 \end{cases}
 \label{eq:suncentralbreaking}
\end{align}
Thus, the ratio of the two block sizes is fixed to $1:1$ for $N=2$ and
$2:1$ for $N=3$.

The analysis can be extended to other simply connected simple gauge
groups using the relation
\begin{align}
 Z(G)\simeq\Lambda_{\rm cw}/\Lambda_{\rm cr},
 \label{eq:centerlattice}
\end{align}
where $\Lambda_{\rm cw}$ and $\Lambda_{\rm cr}$ are
the coweight and coroot lattices, respectively.
We write
\begin{align}
 \Pi_N=\exp(-2\pi i\mu),\qquad
  N\mu\in\Lambda_{\rm cr},
  \label{eq:adepiNdef}
\end{align}
and choose $\mu$ to be a shortest vector in its coset
$\mu+\Lambda_{\rm cr}$.
The vacuum is then characterized by
\begin{align}
 K_*&=N\mu,\qquad
 V_{\min}=\frac{N^2}{2}\norm{\mu}^2V_N,\qquad
 G_{\rm stab}=C_G(\mu).
 \label{eq:centralcoweightminimum}
\end{align}

In appendix~\ref{app:centralexamples}, we determine the magnetized vacua
and their residual gauge groups for the simply connected simple ADE
groups. For these groups, every nonzero coset in
$\Lambda_{\rm cw}/\Lambda_{\rm cr}$ has a shortest representative that
is a minuscule fundamental coweight. For such a coweight $\mu$, the
neutral root system is obtained by deleting the corresponding node
from the Dynkin diagram. The Lie algebra of $C_G(\mu)$ consists of the
semisimple Lie algebra associated with this root system and an
additional $\mathfrak u(1)$ factor.  The global form of the residual
gauge group can also be determined from the coroot lattice.

\begin{table}[!tbp]
\centering
\normalsize
\begin{tabular*}{\linewidth}{@{\extracolsep{\fill}}lcccc@{}}
\toprule
$G$ & $N$ & $K_*$ & $V_{\min}/V_N$ & $G_{\rm stab}$ \\
\midrule
$\mathrm{S}\U(2m)$
 & 2 & $(I_m,-I_m)$ & $m$
 & $\mathrm{S}(\U(m)\times \U(m))$ \\

$\SU(3m)$
 & 3 & $(I_{2m},-2I_m)$ & $3m$
 & $\mathrm{S}(\U(2m)\times \U(m))$ \\

$\mathrm{Spin}(2n)$
 & 2 & $2e_1$ & $2$
 & $(\mathrm{Spin}(2n-2)\times \U(1))/\ZZ_2$ \\

$\mathrm{Spin}(2n)$ ($n$ even)
 & 2 & $2\mu_\pm$ & $n/2$
 & $(\SU(n)\times \U(1))/\ZZ_{n/2}$ \\

$E_6$
 & 3 & $3\mu_6$ & $6$
 & $(\mathrm{Spin}(10)\times \U(1)_\psi)/\ZZ_4$ \\

$E_7$
 & 2 & $2\mu_7$ & $3$
 & $(E_6\times \U(1))/\ZZ_3$ \\
\bottomrule
\end{tabular*}
\caption[Magnetized vacua with center-valued fixed-point matrices]
{Classification of magnetized vacua with center-valued fixed-point
  matrices for simply connected simple ADE groups on $T^2/\ZZ_N$ with
  $N=2,3$.  The central product is $\Pi_N=\exp(-2\pi iK_*/N)$.  For
  each choice of the fixed-point data, the vacuum is unique up to
  gauge equivalence.  Reversing the sign of $K_*$ inverts $\Pi_N$
  without changing the energy or the stabilizer.  Here $m\geq1$ and
  $n\geq4$.  Parentheses in the $\SU(n)$ flux column denote diagonal
  blocks.  The energy units are those of eq.~\eqref{eq:units}, with
  long roots of length squared two.  The vectors $e_1$,
  $\mu_\pm$, $\mu_6$, and $\mu_7$ are defined in
  appendix~\ref{app:centralexamples}.}
\label{tab:centralminima}
\end{table}

Table~\ref{tab:centralminima} gives all the magnetized vacua classified
by the nonidentity central products for the simply connected ADE
groups at $N=2,3$.  For $\mathrm{Spin}(2n)$, the center is $\ZZ_4$ for
odd $n$ and $\ZZ_2\times\ZZ_2$ for even $n$.  The former has one
nonidentity element of order two, while the latter has three,
corresponding to the vector and the two spinor coweights.  The centers
of $E_6$ and $E_7$ are $\ZZ_3$ and $\ZZ_2$, respectively, whereas the
center of $E_8$ is trivial.  Together with the $\SU(n)$ result, this
exhausts all nonidentity central elements satisfying $\Pi_N^N=I$.  The
derivation of the entries in the table is given in
appendix~\ref{app:centralexamples}.

These results show that symmetry breaking with full gauge symmetry at
every fixed point is possible only for particular combinations of the
gauge group and the orbifold. Even when it is possible, the allowed
symmetry breaking patterns are strongly restricted.

The residual groups in table~\ref{tab:centralminima} are selected by
energy minimization, rather than by imposing a particular magnetic
field.  They determine the gauge symmetry generated by the massless
bulk vectors.  As shown in section~\ref{sec:scalars}, these vacua also
have no physical scalar zero modes, and thus have
no continuous Wilson-line moduli.

An important feature of these magnetized vacua is that, in contrast to
symmetry breaking by noncentral orbifold twists, the full gauge
symmetry $G$ constrains operators localized at every fixed point, even
when the low-energy gauge group is smaller than $G$.  In particular,
for simple $G$, gauge invariance forbids a localized term linear in
$\Phi$ with no other fields.  Thus, the localized $\U(1)$ tadpole
terms that can be radiatively generated in several orbifold gauge
theories~\cite{ScruccaEtAl2004GHU,BiggioQuiros2004} are forbidden,
even when the residual gauge group contains a $\U(1)$ factor.  This
feature may be important for phenomenological applications of these
magnetized vacua.

\subsection{Rank reduction in classical vacua}
\label{sec:rankreduction}

We now examine how rank reduction can arise in classical vacua and
whether it is required by energy minimization.  As shown in
eq.~\eqref{eq:saturationcriterion}, when $\delta_G=\delta_{G,T}$, a
rank-preserving vacuum exists, but other vacua on the same bundle can
have reduced rank.  When $\delta_G<\delta_{G,T}$, every absolute
minimum must have reduced rank.  We first illustrate the former
situation on a flat $\SU(3)$ bundle, then investigate the magnetized
$\SU(4)$ vacuum for which the latter inequality holds.

\paragraph{Coexisting ranks on a flat bundle.}
Take $G=\SU(3)$, $N=3$, and choose the conjugacy class of
$D=\diag(1,\omega,\omega^2)$ at all three fixed points, with
$\omega=e^{2\pi i/3}$. This bundle corresponds to the case with $t=3$
in section~\ref{sec:su2z3}.  Let $C$ cyclically permute the three
fundamental basis vectors, with $Ce_1=e_2$, $Ce_2=e_3$, and
$Ce_3=e_1$.  Consider the flat connection $A=0$ with the following
family of constant twists:
\begin{align}
 R_0&=C,\qquad
 T_1=\diag(a,b,c),\qquad
 T_2=CT_1C^{-1}=\diag(c,a,b),
 \nonumber\\
 &\qquad\qquad {\rm where} \qquad a,b,c\in \U(1),\qquad abc=1.
 \label{eq:coexistencefamily}
\end{align}
These matrices satisfy the space-group relations in
eq.~\eqref{eq:z3spacegroup}.  The corresponding fixed-point matrices
are
\begin{align}
 P_0=C,\qquad P_1=T_1T_2C,\qquad P_2=T_1C.
 \label{eq:coexistencefixedpoints}
\end{align}
Each of them has vanishing trace and eigenvalues $1,\omega,\omega^2$.
Thus, all members of this family describe flat vacua on the same
smooth gauge bundle, as explained in section~\ref{sec:su2z3}.

The residual gauge group is the common centralizer of $T_1$, $T_2$,
and $R_0$.  The joint eigenvalues of $T_1$ and $T_2$ are $(a,c)$,
$(b,a)$, and $(c,b)$.  Unless $a=b=c$, these three pairs are distinct;
a matrix commuting with both translations must then be diagonal, and
requiring it to commute also with $C$ restricts it to the center of
$\SU(3)$, namely $\ZZ_3$.  For $a=b=c$, on the other hand, both
translations belong to the center, and the residual gauge group is the
centralizer of $C$, which is isomorphic to $\U(1)^2$.  We thus obtain
\begin{align}
 G_{\rm stab}\simeq
 \begin{cases}
 \U(1)^2, & a=b=c,\\
 \ZZ_3,  & \text{otherwise}.
 \end{cases}
 \label{eq:coexistencestabilizer}
\end{align}
Since $abc=1$, there are three points in the parameter space with rank
two, namely, $a=b=c\in\{1,\omega,\omega^2\}$.  At all other points the
continuous gauge symmetry is completely broken, and the rank is
reduced.

We next show that the family in eq.~\eqref{eq:coexistencefamily}
exhausts all the classical vacua on this bundle.  Since the minimum
energy vanishes, every vacuum is flat and admits a presentation with
constant twists.  The two translation matrices commute and can
therefore be simultaneously diagonalized.  By the space-group
relations, the rotation matrix $R_0$ permutes their joint eigenspaces.
Since $R_0^3=I$, each orbit of this permutation has length one or
three.

If there is an orbit of length three, the three joint eigenspaces are
mutually orthogonal and have the same dimension, since they are
related by $R_0$. Thus, the three joint eigenspaces must be
one-dimensional in the three-dimensional representation space of
$\SU(3)$.  Choosing their basis vectors to be cyclically related by
$R_0$, we obtain the form in eq.~\eqref{eq:coexistencefamily}.

If every orbit has length one, $R_0$ preserves each joint eigenspace,
so that $T_1$, $T_2$, and $R_0$ can be simultaneously diagonalized.
The space-group relations then imply $T_2=T_1$ and $T_1^3=I$.  Since
$P_0=R_0$ belongs to the conjugacy class of $D$, we can write
\begin{align}
 R_0=D,\qquad
 T_1=T_2=\diag(\omega^{s_0},\omega^{s_1},\omega^{s_2}),
 \qquad s_0+s_1+s_2=0\pmod3,
 \label{eq:coexistencediagonal}
\end{align}
where $s_j\in\{0,1,2\}$.  The determinant condition implies that the
three $s_j$ are either all equal or all distinct.  In the latter case,
they can be written as $s_j=j+d$ or $s_j=-j+d$ modulo three.  Then
either $P_1=T_1^2R_0$ or $P_2=T_1R_0$ belongs to the center of
$\SU(3)$, in contradiction with the prescribed fixed-point conjugacy
classes.  Hence $s_0=s_1=s_2$, and these vacua are precisely the three
rank-preserving vacua ($a=b=c\in\{1,\omega,\omega^2\}$) already found
in eq.~\eqref{eq:coexistencestabilizer}.

Finally, we examine the gauge equivalence within the family in
eq.~\eqref{eq:coexistencefamily}.  By the results of
section~\ref{sec:gaugequotient}, it suffices to consider simultaneous
conjugation by constant $\SU(3)$ matrices.  The simultaneous
conjugation by $C$ or $C^2$ cyclically permutes $(a,b,c)$ without
changing $R_0$.  For noncentral translations, the joint eigenspaces
are one-dimensional. Thus, the conjugation matrix $U$ relating two
members of the family must map each basis vector to another basis
vector, up to a phase.  To preserve $R_0=C$, we require $UC=CU$.
Since $e_2=Ce_1$ and $e_3=C^2e_1$, once the image of $e_1$ under $U$
is chosen, the images of $e_2$ and $e_3$ are also determined. Hence
only cyclic permutations are allowed.  For central translations,
conjugation leaves both translation matrices unchanged, so the three
choices are mutually inequivalent.  Consequently, the vacuum moduli
space is
\begin{align}
 \mathcal M_{\min}
 \simeq
 \frac{\{(a,b,c)\in \U(1)^3\mid abc=1\}}{\ZZ_3}
 \simeq T^2/\ZZ_3,
 \label{eq:coexistencemodulispace}
\end{align}
where $\ZZ_3$ acts by cyclic permutations.  The three fixed points of
this action correspond to the vacua with $a=b=c$, where enhanced gauge symmetry
$\U(1)^2$ is realized,
while all other points have residual gauge group $\ZZ_3$.

The phases $a,b,c$ appearing in the translation matrices in
eq.~\eqref{eq:coexistencefamily} can be interpreted as Wilson-line
phases.  In this example, rank reduction occurs through continuous
variations of these phases without any change in the classical energy.
Rank reduction is therefore possible but is not required by energy
minimization at the classical level. As shown in table~\ref{tab:64},
the sector $(\mathcal D,\mathcal D,\mathcal D)$ is the only one among
the 64 labeled $\SU(3)$ bundles on $T^2/\ZZ_3$ that admits continuous
Wilson-line moduli. A one-loop effective potential for Wilson-line
phases in this sector was examined in
ref.~\cite{KawamuraKinamiMiura2008}.  Rank reduction through
continuous Wilson lines has also been studied in electroweak and grand
unified models on $T^2/\ZZ_2$; for example, see
refs.~\cite{ForsteNillesWingerter2005,Hosotani:2004wv}.\footnote{ Some
  other six-dimensional gauge--Higgs unification models employ more
  general types of twists than those considered here.  For instance,
  the twists in the $\SU(3)$ models on $T^2/\ZZ_3$ of
  ref.~\cite{ScruccaEtAl2004GHU} and the $\SU(4)$ models of
  refs.~\cite{Akamatsu:2023ird,Akamatsu:2026sjg} satisfy the cocycle
  condition only up to center elements when represented by $\SU(n)$
  matrices.  In the diagonal embedding model of
  ref.~\cite{KojimaTakenagaYamashita2023}, the orbifold twist involves
  a global permutation symmetry of the gauge-group factors.}  These
examples are in contrast to the magnetized vacuum discussed
below, where every absolute minimum necessarily has reduced rank.

\paragraph{Rank reduction through emergent 't~Hooft flux.}
We now turn to the magnetized $\SU(4)$ vacuum on $T^2/\ZZ_3$ discussed
in section~\ref{sec:su2z3}, for which rank reduction is required by
energy minimization. As derived in appendix~\ref{app:su4gap} and
summarized in eq.~\eqref{eq:su4summary}, the absolute minimum is
$3V_3/4$, whereas the minimum energy among rank-preserving
configurations is $V_3$. We examine the underlying mechanism
responsible for this difference.

The flux matrix of a rank-preserving configuration attaining
$V_{\min}^{\rm RP}$ and that of the absolute minimum are,
respectively,
\begin{align}
 K_{\rm RP}=\diag(-1,0,1,0),\qquad
 K_*=\diag(-\tfrac12,-\tfrac12,1,0).
 \label{eq:su4fluxcomparison}
\end{align}
The reduction of the magnetic energy is achieved by distributing a
unit of magnetic flux equally between the first two diagonal
components. Such a distribution is energetically favorable because the
energy is quadratic in the magnetic field.  Although the resulting
flux matrix does not belong to the coroot lattice of $\SU(4)$, this
fractional flux is compatible with the exact $\SU(4)$ cocycle, as we
show below.

To understand the flux quantization in this vacuum, we recall that the
magnetic field is covariantly constant.  The associated vector bundle $E$
in the fundamental representation therefore decomposes into subbundles
corresponding to the distinct eigenvalues of the magnetic field.
In
the present case, we have
\begin{align}
 E=E_2\oplus L_1\oplus L_2,
 \label{eq:su4eigenbundles}
\end{align}
where $E_2$ is a rank-two vector bundle and $L_1$ and $L_2$ are line
bundles.  We refer to each curvature eigenbundle as a block.  The
degrees of these blocks on the covering torus are given by
\begin{align}
 \deg(E_2)=1,\qquad
 \deg(L_1)=-1,\qquad
 \deg(L_2)=0.
 \label{eq:su4bundledegrees}
\end{align}
Here, the degree of each block is defined by
$(2\pi)^{-1}\int_{T^2}\tr F_{\rm block}$, and $F_{\rm block}$ is the
curvature on the corresponding block.  This is the first Chern number
of the bundle on the covering torus and is therefore an
integer~\cite{Nakahara2003}.  In the normal form of the critical
connection, we have $F=-2\pi K_*\,du^1\wedge du^2$, so that the degree
of each block is given by $-\tr K_{*,{\rm block}}$.  The sum of these
degrees vanishes, as required for an $\SU(4)$ bundle.

The half-integer entries of $K_*$ thus reflect the equal distribution
of a unit of magnetic flux within the rank-two bundle $E_2$.  They do
not describe two independent line bundles carrying half-integral
degrees.  The total magnetic flux in $E_2$, as measured by its degree,
is quantized.  Suppose that $E_2$ could be decomposed into two line
bundles in such a way that parallel transport does not mix them,
namely, that the connection preserves the decomposition.  Since the
curvature of $E_2$ is proportional to the identity, each line bundle
would then have degree $1/2$, which is impossible.

The nontrivial structure of $E_2$ can be seen explicitly in the
translation twists.  The centralizer of the magnetic field is
\begin{align}
 H=C_G(X_*)=S(\U(2)\times \U(1)\times \U(1)),
 \qquad X_*=-\frac{2\pi}{3}K_*.  
\end{align}
As shown in appendix~\ref{app:criticalnormal}, the translation twists
in the normal form of the critical connection are
\begin{align}
 T_j(u)=
 \exp\!\left[\frac{3i}{2}X_*(e_j\wedge u)\right]C_j,
 \qquad C_j\in H.
 \label{eq:su4translationtwists}
\end{align}
The cocycle condition implies eq.~\eqref{eq:translationconstants},
which in the present case reads
\begin{align}
 C_1C_2=e^{-3iX_*}C_2C_1,\qquad
 e^{-3iX_*}=\diag(-I_2,1,1).
 \label{eq:su4translationcommutator}
\end{align}
Denoting the two-dimensional blocks of $C_j$ by $C_j^{(2)}$, we obtain
\begin{align}
 C_1^{(2)}C_2^{(2)}
 =-C_2^{(2)}C_1^{(2)}.
 \label{eq:su4clockshift}
\end{align}
This is precisely the clock--shift algebra associated with a
nontrivial $\ZZ_2$ 't~Hooft flux~\cite{tHooft1979,Gersdorff}.

The appearance of this algebra has a geometric interpretation in terms
of the projective bundle associated with $E_2$.  Let us first consider
the pullback of $E_2$ to the covering torus.  Since the
transition functions of the original bundle in the normal form belong
to $H=S(\U(2)\times\U(1)\times\U(1))$, their two-dimensional blocks
define the transition functions of $E_2$, taking values in $\U(2)$.
By identifying matrices that differ only by an element of the center
$\U(1)_{\rm center} =\{e^{i\theta}I_2\mid\theta\in\mathbb R\}$, we can
represent each equivalence class by an $\SU(2)$ matrix, unique up to a
sign.  Thus, we obtain transition functions taking values in
\begin{align}
 \mathrm{PU}(2)
 \equiv \mathrm{U}(2)/\mathrm{U}(1)_{\rm center}
 \simeq \SU(2)/\ZZ_2
 =\mathrm{PSU}(2).
\end{align}
These transition functions define the projective bundle associated
with $E_2$.  While the transition functions of $E_2$ act on vectors
$v\in\mathbb C^2$, those of the projective bundle act on the complex
lines $\ell_v=\operatorname{span}_{\mathbb C}(v)$ spanned by nonzero
vectors.  Since $\ell_{e^{i\theta}v}=\ell_v$, an overall $\U(1)$ phase
acts trivially on these lines. Writing $v=(v_1,v_2)^T$, each line is
specified by the complex ratio $v_2/v_1$, including the point at
infinity for $v_1=0$.  Thus, the fiber of the projective bundle is
$\mathbb{CP}^1\simeq S^2$, the space of complex lines in
$\mathbb C^2$.

The connection on $E_2$ also induces a connection on the projective
bundle.  Locally, the $U(2)$ connection and its curvature can be
decomposed into their trace and traceless parts.  Since the overall
$\U(1)$ phase is identified with the identity in $\mathrm{PU}(2)$,
only the traceless part of the curvature contributes to the curvature
of the projective connection.  In the present vacuum, the curvature of
$E_2$ is proportional to the identity, and hence
\begin{align}
 F_{\rm proj}
 =F_{E_2}-\frac{1}{2}\tr(F_{E_2})I_2
 =0.
 \label{eq:su4projectivecurvature}
\end{align}
Thus, although the connection on $E_2$ has nonzero curvature, the
induced connection on its projective bundle is flat.

We next examine whether this projective bundle can be lifted to an
$\SU(2)$ bundle.  Such a lift would mean that its transition functions
can be represented by $\SU(2)$ matrices satisfying the exact cocycle
condition in $\SU(2)$, rather than only in $\mathrm{PSU}(2)$.

Suppose that such an $\SU(2)$ lift exists.  Denote the corresponding
rank-two vector bundle by $\widetilde E_2$.  Since $E_2$ and
$\widetilde E_2$ define the same projective bundle, their transition
functions, in compatible local trivializations, differ only by overall
$\U(1)$ phases.  Since both sets of transition functions satisfy the
exact cocycle condition, these relative phases also satisfy the
cocycle condition and hence define a line bundle $L$.  We therefore
have
\begin{align}
 E_2\simeq\widetilde E_2\otimes L.
\end{align}
Since the transition functions of $\widetilde E_2$ have unit
determinant, taking the determinant of each transition matrix
of $E_2$ gives the square of the corresponding $\U(1)$
transition function of $L$.
Consequently, their degrees must satisfy
\begin{align}
 \deg(E_2)=2\deg(L).
\end{align}
This is impossible in the present case, since $\deg(E_2)=1$ as in
eq.~\eqref{eq:su4bundledegrees} and the degree of a line bundle on the
covering torus must be an integer.  The projective bundle associated
with $E_2$ therefore admits no lift to an $\SU(2)$ bundle.
Conversely, if $\deg(E_2)$ is even, we can choose a line bundle $L$ on
the covering torus with $\deg(L)=\deg(E_2)/2$.  Multiplying the
transition functions of $E_2$ by the inverse of those of $L$ gives new
$\U(2)$ transition functions satisfying the exact cocycle condition.
The determinants of these matrices define a line bundle of degree
$\deg(E_2)-2\deg(L)=0$.  Since smooth complex line bundles on $T^2$
are classified by their degrees, this line bundle is trivial.  We can
therefore choose local gauge bases, differing only by overall $\U(1)$
phases, in which all the new transition matrices have unit
determinant.
Since the above construction only modifies the overall $\U(1)$ phases
of the transition functions, the projective bundle remains unchanged.
This provides an $\SU(2)$ lift.

Thus, the obstruction to such a lift on the covering torus is
characterized by the degree of $E_2$ modulo two. In our case, the
obstruction is nontrivial:
\begin{align}
 \deg(E_2)\bmod 2=1.
 \label{eq:su4projectiveflux}
\end{align}
This is precisely a nontrivial $\ZZ_2$ 't~Hooft flux of the
$\mathrm{PSU}(2)$ bundle~\cite{Gersdorff,BorelFriedmanMorgan2002}.

The anticommutation relation in eq.~\eqref{eq:su4clockshift} provides
an explicit realization of this obstruction.  In the rank-two block,
the coordinate-dependent factors in the translation twists in
eq.~\eqref{eq:su4translationtwists} are proportional to the identity
and hence are identified with the identity in $\mathrm{PU}(2)$.  In a
gauge on the covering plane where the projective connection vanishes,
the resulting constant translation twists commute as elements of
$\mathrm{PU}(2)\simeq\mathrm{PSU}(2)$, in agreement with the flatness
of the projective connection shown in
eq.~\eqref{eq:su4projectivecurvature}.  We now examine whether these
commuting $\mathrm{PSU}(2)$ translation twists can be represented by
commuting $\SU(2)$ matrices.  Their $\SU(2)$ representatives are given
by
\begin{align}
 S_j=\frac{C_j^{(2)}}{\sqrt{\det C_j^{(2)}}}
 \in\SU(2).
\end{align}
Since $S_j$ differs from $C_j^{(2)}$ only by an overall phase,
their commutator is unchanged:
\begin{align}
 S_1S_2S_1^{-1}S_2^{-1}=-I_2.
\end{align}
Changing the sign of either $S_j$ leaves the commutator
unchanged. Thus, the commuting translation matrices in
$\mathrm{PSU}(2)$ cannot be lifted to a commuting pair in $\SU(2)$.
This reproduces the lift obstruction $\deg(E_2)\bmod 2=1$ and
explicitly realizes the nontrivial $\ZZ_2$ 't~Hooft flux.

It is important to distinguish this structure from a 't~Hooft flux
introduced through the  global form of the original gauge group.  The
full translation twists in eq.~\eqref{eq:su4translationtwists} satisfy
\begin{align}
 T_1(u+e_2)T_2(u)=T_2(u+e_1)T_1(u),  
\end{align}
exactly in $\SU(4)$.  The coordinate-dependent factors compensate for
the noncommutativity of
the constant factors of the translation twists defined just before
eq.~\eqref{eq:su4translationcommutator}.  Moreover, $\diag(-I_2,1,1)$
is central in $H$ but not in $\SU(4)$.  Thus, the original theory is
formulated on an $\SU(4)$ bundle with an exact cocycle, while a
nontrivial 't Hooft flux appears in the projective bundle associated
with a curvature eigenbundle selected by energy minimization.  We
refer to this phenomenon as an emergent 't Hooft flux.

We can now understand the rank reduction in the classical vacuum.  The
magnetic field itself preserves the rank, since its centralizer $H$
has rank three.  However, as discussed in
section~\ref{sec:gaugequotient}, a gauge transformation preserving the
vacuum in the normal form is constant and must therefore commute with
both translation twists, and hence with their constant factors $C_j$.
The anticommuting matrices $C_1^{(2)}$ and $C_2^{(2)}$ cannot have a
common eigenvector, since the corresponding nonzero eigenvalues would
have to anticommute.  Thus, their common unitary centralizer consists
only of scalar matrices.  Consequently, only a common phase survives
in the rank-two curvature block.  The other two curvature eigenvalues
are distinct, so the transformations commuting with the magnetic field
and both translation factors are of the form $\diag(zI_2,u,v)$.  Since
these transformations are proportional to the identity within each
curvature block, they also commute with all the fixed-point matrices.
Thus, the full stabilizer is
\begin{align}
 G_{\rm stab}
 =\{\diag(zI_2,u,v):z,u,v\in\U(1),\ z^2uv=1\}
 \simeq\U(1)^2.
 \label{eq:su4vacuumstabilizer}
\end{align}
The rank is therefore reduced from three to two by the nontrivial
projective holonomy within the degenerate curvature eigenspace.

As shown in appendix~\ref{app:su4gap}, the classical vacuum on this
bundle is unique up to gauge equivalence.  Furthermore, the analysis
in section~\ref{sec:scalars} shows that there are no physical scalar
zero modes.  In contrast to the flat $\SU(3)$ example discussed above,
rank reduction here does not arise through continuous variations of
Wilson-line phases.  Rather, the system lowers its magnetic energy by
distributing the flux equally within a higher-rank curvature
eigenbundle, whose nontrivial projective flux in turn requires a
reduction of the rank.

The above interpretation can be generalized to a rank-$k$ curvature
eigenbundle $E_k$ in an $\SU(n)$ vacuum.  Writing $d=\deg(E_k)$, the
corresponding block of the flux matrix is $-(d/k)I_k$. The associated
projective bundle has a flat $\mathrm{PSU}(k)$ connection, and the
obstruction to its $\SU(k)$ lift on the covering torus is
characterized by $d\bmod k$. Thus, whenever $d$ is not divisible by
$k$, an emergent $\ZZ_k$ 't Hooft flux appears and requires rank
reduction.  The common centralizer of the two translation factors
within $\U(k)$ has rank $\gcd(k,d)$, which may be further reduced by
the rotation twist~\cite{Gersdorff}.

\subsection{Scalar modes and classical stability}
\label{sec:scalars}

In the preceding sections, we determined the classical vacua and their
residual gauge symmetries. We now examine the scalar spectrum around
these vacua and other smooth critical connections.  By scalar modes we
mean the modes arising from fluctuations $a_a$ of the gauge-field
components along the compact directions, which behave as scalars in
the noncompact spacetime.  A detailed derivation of the scalar
spectrum is given in appendix~\ref{app:spectrum}. As shown there,
physical modes with negative mass squared can arise only from the
lowest Landau level of one of the two polarizations along the
compact directions in the sectors charged under the background
magnetic field.  We refer to these tachyonic modes as NO
modes. An absolute minimum of the classical energy has no NO
modes. The absence of massless scalar modes, however, does not follow
from energy minimality or even from the uniqueness of the vacuum. In
this section, we examine the presence or absence of massless scalar
modes and relate the absence of NO modes to energy
minimization. Throughout, we consider pure bulk Yang--Mills theory at
fixed geometry and coupling.

\paragraph{Massless scalar modes.}
Consider a general smooth critical connection in the normal form of
eq.~\eqref{eq:vacuumcanonicalform}. 
The magnetic field is given by $\Phi=X/\Area_N$.  We call the
components commuting with $X$ neutral and the remaining components
charged. For a charged sector, let $B>0$ be the magnitude of the
corresponding eigenvalue of $\operatorname{ad}_\Phi$, where
$\operatorname{ad}_\Phi(Y)=[\Phi,Y]$.  In the background Feynman gauge,
the mass-squared eigenvalues of the two polarizations on the covering
torus are
\begin{align}
    (2j-1)B,\qquad (2j+3)B,\qquad j=0,1,\ldots,
    \label{eq:landaulevelmass1}
\end{align}
as derived in eq.~\eqref{eq:chargedhelicitylevels}.  Although these
spectra include would-be NG modes, neither sequence
contains massless modes.  Since the orbifold projection can only
remove modes, there are no charged massless modes on the orbifold,
even when the twist matrices mix components within a charged sector.

It remains to consider the neutral components. In the normal form,
their mass-squared operator reduces to the ordinary Laplacian on
fields satisfying the twisted boundary conditions. As shown in
appendix~\ref{app:scalarkernel}, all physical massless scalar modes
are given by constant pairs of Lie algebra components $a_1,a_2$
satisfying
\begin{align}
 [X,a_a]=0,\qquad
 \Ad_{C_j}a_a=a_a\quad(j=1,2),\qquad
  (\Theta_N)^b{}_a a_b=\Ad_{Q_i}a_a
\quad\text{for all }i,
\end{align}
where $C_j$ are the constant factors of the translation twists
defined just before eq.~\eqref{eq:translationconstants},
and $Q_i$ is the fixed-point
matrix at $p_i$ in the normal form. The last condition includes
the spatial rotation acting on the components $a_a$,
in contrast to the condition for massless gauge bosons arising from
the gauge-field components along the noncompact $D-2$ dimensions.

An immediate consequence is that if at least one fixed-point matrix
$P_i$ belongs to the center of $G$, no physical massless scalar mode
exists. At such a fixed point the adjoint action is trivial, so a
constant one-form on the covering plane must be invariant under the
spatial rotation alone. This requires both components to vanish for
$N=2,3$. This criterion, eq.~\eqref{eq:centralnomassless}, applies to
every smooth critical connection in such a sector. In particular, it
applies to all the magnetized vacua of
section~\ref{sec:centralminima} and to the vacua in the 63
$\SU(3)$ sectors with a central fixed-point matrix in
section~\ref{sec:su2z3}.

For $\SU(n)$ gauge theories on $T^2/\ZZ_2$, we can establish the
absence of massless scalar modes in every magnetized vacuum,
even when none of the fixed-point matrices is central.  As shown in
appendix~\ref{app:z2fullproof}, for $q>0$ with $q$ defined in
eq.~\eqref{eq:z2fullq}, the magnetized vacuum is unique up to
gauge equivalence and preserves the rank.  Thus, we can use the common
Cartan construction in section~\ref{sec:fieldsattaining}, and all the
$Q_i$ can be simultaneously diagonalized with $X$.  The sign pattern
of each fundamental component is either the unique pattern $\tilde p$
satisfying $\prod_i \tilde p_i=-1$ and $\ell_{\tilde p}=2q>0$ or a
pattern differing from $\tilde p$ at exactly one fixed point.  Thus,
the sign patterns of any two fundamental components can differ at no
more than two fixed points.

On the other hand, since $\Theta_2=-I_2$, a constant neutral component
$a_a$ must satisfy
\begin{align}
 \Ad_{Q_i}a_a=-a_a
 \qquad\text{for all }i.
\end{align}
A nonzero off-diagonal entry of $a_a$ would therefore require two
fundamental components whose signs differ at all four fixed points.
No such pair exists in the magnetized vacuum.  The diagonal entries are
also projected out.  Together with the absence of charged massless
modes, this establishes the absence of physical massless scalar modes
in all magnetized vacua of $\SU(n)$ gauge theories on $T^2/\ZZ_2$.

The rank-reducing $\SU(4)$ vacuum on $T^2/\ZZ_3$ of
section~\ref{sec:rankreduction} also has no central fixed-point
matrix. However, as shown there, the noncommuting translation factors
in the rank-two curvature block restrict the constant neutral
generators invariant under both translations to the two Abelian
generators of eq.~\eqref{eq:su4vacuumstabilizer}. These also commute
with every fixed-point matrix, so the corresponding constant
components $a_a$ are projected out by the spatial rotation. Thus, the
scalar zero modes are absent also in this vacuum.  Since all the vacua
mentioned above attain the absolute minimum, all their physical scalar
modes have strictly positive mass squared.

\paragraph{Nielsen--Olesen modes and the role of boundary conditions.}
\label{sec:su3}
\label{sec:sameflux}
We next examine explicitly how the orbifold projection removes NO
modes.  For the magnetic backgrounds $\bar A_K$ with common Cartan
twists constructed in section~\ref{sec:twists}, the number of
surviving NO modes can be computed separately for each charged root
pair. Let $E_\alpha$ be a root generator satisfying
$[K,E_\alpha]=\alpha(K)E_\alpha$, and choose the member of the pair
for which $\alpha(K)<0$, defining $M\equiv-\alpha(K)>0$.  There are
$M$ independent complex NO modes for this pair on the covering
torus, each with mass squared $-Mb$, where $b=2\pi/\Area$.  As in
eq.~\eqref{eq:localrootphase}, we define the integers $s_i$ by
\begin{align}
 \Ad_{P_i}E_\alpha=\zeta^{s_i}E_\alpha,
 \qquad \zeta=e^{2\pi i/N},\qquad s_i\in\{0,1,\ldots,N-1\}.
\end{align}
The local rotation phase of the NO wavefunction is
$\zeta^{s_i-1}$, where the extra factor $\zeta^{-1}$ comes from the
rotation of the polarization.  In appendix~\ref{app:spectrum}, we
derive the counting formula, eq.~\eqref{eq:localNO}, for the number of
independent complex NO modes surviving the orbifold projection:
\begin{align}
 \mathcal N_{{\rm NO},\alpha}
  =1+\frac{M-\sum_i[s_i-1]_N}{N},
  \label{eq:coutingformula73}
\end{align}
where $[x]_N$ denotes the least nonnegative residue of $x$ modulo $N$.
Thus, in addition to the flux seen by a charged component, the adjoint
action of the fixed-point matrices determines its NO multiplicity.
The total number of independent complex NO modes
is then given by
\begin{align}
 \mathcal N_{\mathrm{NO}}(\bar A_K)
 \equiv \sum_{\alpha:\,\alpha(K)<0}
 \mathcal N_{\mathrm{NO},\alpha}.
\end{align}

First, we can directly verify the absence of NO modes for the magnetized
vacua in table~\ref{tab:centralminima}. Every charged root has
$M=|\alpha(K_*)|=N$, since $K_*=N\mu$ with a minuscule coweight $\mu$,
for which $\alpha(\mu)\in\{0,\pm1\}$. Since all the fixed-point
matrices are central, $s_i=0$ for every $i$, and the counting formula gives
\begin{align}
 \mathcal N_{{\rm NO},\alpha}
 =1+\frac{N-n_{\rm fp}(N-1)}{N}=0,
 \label{eq:centralmodes}
\end{align}
where $n_{\rm fp}$ is the number of fixed points, equal to four for
$N=2$ and three for $N=3$. The orbifold projection therefore removes
all the NO modes present on the covering torus, in agreement with the
absolute minimality established in section~\ref{sec:centralminima}.

We next return to the $\SU(5)$ example in
section~\ref{sec:su5example}, where two magnetic backgrounds with
different energies were constructed on the same bundle.  For the
original background with $K=\diag(1,1,-1,-1,0)$, the fixed-point
matrices are given by $P_0=P_1=P_2=\diag(-1,-1,-1,-1,1)$ and $P_3=I_5$.  The
four charged root pairs connecting the entries $+1$ and $-1$ of $K$
have $M=2$ and $s_i=0$ at every fixed point.  The counting formula
gives no NO modes for these pairs.  On the other hand, the four
charged root pairs connecting a nonzero entry to the zero entry have
$M=1$ and $(s_0,s_1,s_2,s_3)=(1,1,1,0)$.  Each of these pairs gives
$\mathcal N_{{\rm NO},\alpha}=1$ complex NO mode with mass squared
$-b$.  Thus, we obtain
\begin{align}
    \mathcal N_{\mathrm{NO}}(\bar A_K)=4.
    \label{eq:su5tachyonnum}
\end{align}
This confirms the instability of the original background, whose energy
is $2V_2$.  In contrast, the background with
$\widetilde K=\diag(1,-1,0,0,0)$ attains the absolute minimum $V_2$
and has no NO modes. More generally, for the background with
$K=\diag(I_r,-I_r,0_{n-2r})$ and $L_0=K$, $L_1=L_2=0$ considered in
section~\ref{sec:z2fullminimum}, the same counting gives
$\mathcal N_{\mathrm{NO}}(\bar A_K)=2r(n-2r)$, with mass squared $-b$
for every surviving NO mode.

It is also interesting to compare the residual gauge symmetries of
these two backgrounds.  The original background preserves
$\mathrm{S}(\U(2)\times\U(2)\times\U(1))$.  For the background
attaining the absolute minimum, the three fundamental components
carrying zero flux have distinct pairs of translation eigenvalues, as
seen from eq.~\eqref{eq:su5alternativetwists}.  The residual gauge
group is therefore $\U(1)^4$.  Thus, the reduction of the magnetic
energy is accompanied by further gauge symmetry breaking, although the
rank is preserved.

As a final example, we see that the same magnetic flux can have
different stability properties for different boundary
conditions. Consider the $\SU(3)$ example with $K_H=\diag(1,1,-2)$ in
section~\ref{sec:centralminima}. On the torus, its two charged root
pairs each give three complex NO modes, and a flat connection is
allowed on the same smooth $\SU(3)$ bundle. On $T^2/\ZZ_2$, choosing
$L_0=L_1=L_2=0$ in eq.~\eqref{eq:z2twists} gives
\begin{align}
 (P_0,P_1,P_2,P_3)=(I,I,I,\diag(-1,-1,1)).
\end{align}
Each charged pair has $M=3$ and $(s_0,s_1,s_2,s_3)=(0,0,0,1)$.
The counting formula thus gives one complex NO mode per pair. The
background has energy $3V_2$, whereas the absolute minimum is $V_2$,
attained by $K=\diag(1,-1,0)$ with the same $L_i$. In contrast, for the
$\ZZ_3$ boundary conditions of eq.~\eqref{eq:KHlocalz3}, all three
fixed-point matrices are central, so that $s_i=0$ at every fixed
point. As in eq.~\eqref{eq:centralmodes}, all six NO modes on the
covering torus are projected out, in agreement with the absolute
minimality of $\bar A_{K_H}$. The NO modes before projection have mass
squared $-3b$ in all three cases. As summarized in table~\ref{tab:KH},
the obstruction to flatness alone does not guarantee the stability
of a given magnetic background.

\begin{table}[!tbp]
\centering
{\normalcolor
\begin{tabular}{@{}lccc@{}}
\toprule
 & $T^2$ & $T^2/\ZZ_2$ & $T^2/\ZZ_3$\\
\midrule
Flat connection allowed & Yes & No & No\\
Complex NO modes of $\bar A_{K_H}$ & 6 & 2 & 0\\
Absolute minimum attained by $\bar A_{K_H}$ & No & No & Yes\\
$V[\bar A_{K_H}]$ & $24\pi^2/(g^2\Area)$ & $3V_2$ & $3V_3$\\
$V_{\min}$ & 0 & $V_2$ & $3V_3$\\
\bottomrule
\end{tabular}}
\caption[The same flux on the torus and two orbifolds]{Comparison of
  the $\SU(3)$ cases with $K_H=\diag(1,1,-2)$ on the torus and the two
  orbifolds. The orbifold twists have $L_0=L_1=L_2=0$ for $N=2$ and
  $C=R=I$ for $N=3$.  Here $\Area$ is the covering-torus area and
  $V_N$ is defined in eq.~\eqref{eq:units}.
}
\label{tab:KH}
\end{table}

\paragraph{Absence of Nielsen--Olesen modes and absolute minimality.}
Although an absolute minimum has no NO modes, the converse is not
immediate from the fluctuation analysis. Here we show that the
converse holds for the common Cartan backgrounds of $\SU(n)$ gauge
theories on $T^2/\ZZ_2$ with the twists in eq.~\eqref{eq:z2twists}.
Write $K=\diag(k_1,\ldots,k_n)$ and denote by $h$ the number of fixed
points at which the diagonal entries of $P_i$ for two fundamental
indices $a,b$ have opposite signs. For a charged root pair with
$M=|k_a-k_b|>0$, the counting formula of
eq.~\eqref{eq:coutingformula73} reduces to
\begin{align}
 \mathcal N_{{\rm NO},ab}=\frac{M+h-2}{2},
\end{align}
as in eq.~\eqref{eq:z2NOhamming}.  If
$\mathcal N_{\mathrm{NO}}(\bar A_K)$ vanishes, the above formula
implies that any two flux entries differ by at most two, $M\leq 2$.  For a
nonzero traceless integral $K$, the entries must therefore be $+1$,
$-1$, or $0$, with equal numbers of $+1$ and $-1$. As shown in
appendix~\ref{app:z2fullproof}, the additional constraints from the
fixed-point signs fix the number of entries of each nonzero sign to
$q$, as defined in eq.~\eqref{eq:z2fullq}. Consequently,
$V[\bar A_K]=qV_2=V_{\min}$ by eq.~\eqref{eq:z2fullenergy}. For $K=0$,
the background is already flat and attains $V_{\min}=0$. We thus
obtain
\begin{align}
    \mathcal N_{\mathrm{NO}}(\bar A_K)
    =0\quad\Longleftrightarrow\quad
    V[\bar A_K]=qV_2\qquad
    \bigl(\SU(n),\ T^2/\ZZ_2,\ \text{twists of eq.~\eqref{eq:z2twists}}\bigr).
 \label{eq:z2modecriterion}
\end{align}
In this family of backgrounds, the absence of NO modes thus provides a
criterion for global energy minimization.  This equivalence is not
asserted for arbitrary critical connections or for $N=3$.  While
massless scalar modes may exist at flat minima, all magnetized vacua of
$\SU(n)$ gauge theories on $T^2/\ZZ_2$ have strictly positive mass
squared for all physical scalar modes, as shown above.

\section{Discussion and conclusions}
\label{sec:discussion}

In this section, we discuss several extensions and applications of our
results.  Then, we give concluding remarks.

\subsection{Extensions of the analysis}

The present analysis can be extended in several directions.  For the
composite values $N=4,6$, the orbifolds $T^2/\ZZ_N$ contain fixed
points of different orders.  The classification of constant twists
already exhibits a richer structure for these
orbifolds~\cite{Kawamura:2022OrbifoldBC}, and we expect a wide variety
of magnetized vacua as well.

The extension to orbifolds of dimension greater than two raises a more
general question.  In this case, the Yang--Mills equation does not in
general imply covariantly constant curvature, and it remains to be
understood what lower bounds on the energy can be obtained from the
bundle data.

Another natural extension is to gauge groups that are not simply
connected. The nontrivial global form of the gauge group allows
additional bundle data, including prescribed 't~Hooft flux.  Unlike
the emergent 't~Hooft flux discussed in
section~\ref{sec:rankreduction}, such flux is part of the data of the
full gauge bundle.  Its implications for the obstruction to flatness
and the structure of magnetized vacua remain to be explored.

Even within the class of theories studied in this paper, there remain
several questions.  For $\SU(n)$ on $T^2/\ZZ_3$, it would be desirable
to obtain an explicit formula for the minimum energy in terms of the
fixed-point eigenvalue multiplicities, as we have done for
$T^2/\ZZ_2$.  The conditions for unavoidable rank reduction also
deserve a more systematic investigation.  In particular, one may ask
whether a unit of magnetic flux can be distributed among more than two
components at the absolute minimum, giving rise to an emergent
't~Hooft flux in a higher-rank block.

The dynamics leading to the magnetized vacua deserves further
investigation. In particular, understanding how magnetic flux is
redistributed through tachyon condensation
\cite{AlfaroEtAl2007,BuchmullerDudasTatsuta2021} would complement our
analysis of the classical vacua.  Quantum corrections around the
classically stable vacua are another important subject for future
work.

Finally, in a more fundamental theory, one would like to understand
the origin of the bundle data that are treated as prescribed in the
present analysis.  A related question is how the obstruction to
flatness and the resulting vacuum structure are affected by resolving
the orbifold singularities (see, e.g.,
refs.~\cite{SeroneWulzer2005,KobayashiEtAl2023Blowup}).

\subsection{Applications of the magnetized vacua}

The introduction of matter fields into the theories studied in this
paper opens up various possibilities for model building.  Of
particular interest is the realization of chiral fermions in our
magnetized vacua.
For related index theorems and zero-mode counting on orbifolds,
see refs.~\cite{Sakamoto:2020Counting,SakamotoTakeuchiTatsuta2021,
  ImaiEtAl2023Index,AokiTakeuchi2024Index}.
One may ask how the
pattern of gauge symmetry breaking and the generation structure of
fermions are related through the magnetic field in the vacuum.

The symmetry-breaking patterns in magnetized vacua may provide new
possibilities for constructing grand-unified models.  The patterns
discussed in section~\ref{sec:centralminima} are particularly
attractive in this respect, since they allow the full gauge symmetry
at every fixed point and strongly restrict the possible
symmetry-breaking patterns.  It is also worth exploring other
symmetry-breaking patterns in theories with larger gauge groups and
noncentral fixed-point matrices.  In particular, rank reduction
through energy minimization accompanied by an emergent 't~Hooft flux
may be useful for constructing novel models.

Besides inducing gauge symmetry breaking, magnetic flux has been
considered as a mechanism for supersymmetry
breaking~\cite{Bachas1995,BuchmullerEtAl2017Magnetic}.  In the present
analysis, the bundle data can require a nonvanishing magnetic field
and hence a positive minimum of the Yang--Mills energy.  This raises
the question of whether spontaneous supersymmetry breaking can be
enforced by the bundle data in orbifold gauge theories whose boundary
conditions themselves preserve supersymmetry.

Finally, the magnetized vacua may also be relevant to the study of
nonperturbative aspects of Yang--Mills theory.  For example, in
four-dimensional Yang--Mills theory on
$\mathbb R^{1,1}\times(T^2/\ZZ_N)$, they may provide new starting
points for semiclassical analyses at small orbifold areas.
Their relation to the gauge dynamics studied in torus
compactifications with 't~Hooft flux, e.g., 
\cite{TanizakiUnsal2022,HayashiTanizakiUnsal2026,Morikawa:2026mqk}, 
is worth exploring.

\subsection{Concluding remarks}
\label{sec:conclusions}

The classical vacuum structure found in this paper follows from the
pure Yang--Mills action once the gauge bundle is specified.  For the
orbifolds and gauge groups considered here, the gauge bundle is
characterized by the fixed-point conjugacy classes.  These data
determine not only whether a flat connection is compatible with the
bundle, but also the minimum energy and the vacuum magnetic field up
to conjugation.  In particular, a nonzero magnetic field can be
required at the absolute minimum instead of being imposed as a
background. Magnetic energy minimization can even make rank reduction
unavoidable; the $\SU(4)$ example shows how this phenomenon can be
accompanied by an emergent 't~Hooft flux in the rank-two magnetic
block, even though the full $\SU(4)$ twists satisfy the exact cocycle
condition.  We have also determined the residual gauge symmetry and
examined the presence or absence of physical massless scalar modes in
these vacua.

The choice of gauge bundle thus affects not only the fluctuation
spectrum around a given background, but also the minimum energy and
the magnetic field realized in the classical vacuum.  The richness of
the vacuum structure obtained without modifying the local Yang--Mills
Lagrangian motivates studying the interplay between the global
structure of gauge bundles and vacuum dynamics in a wider class of
gauge theories.

\bigskip \bigskip

\begin{center}
    {\bf Acknowledgements}
\end{center}
K.K. thanks Hajime Otsuka and Okuto Morikawa
for helpful discussions.
K.K. acknowledges OpenAI for providing access to AI tools 
through the ChatGPT for Academic Researchers program.

\bigskip 
\begin{center}
    {\bf Use of AI tools}
\end{center}
OpenAI's ChatGPT and Codex were used extensively in this work,
including in the development of research ideas, derivation and
checking of results, literature searches, and manuscript preparation.
The authors directed the research, verified the results presented in
this paper, and take full responsibility for its content.

\bigskip \bigskip
\appendix
%

\section{Derivation of the disk holonomy inequality}
\label{app:diskproof}

In this appendix, we derive the inequality in eq.~\eqref{eq:disk},
which relates the holonomy along the boundary of a disk to the
magnetic field inside the disk. We first consider the Abelian case to
explain the origin of the bound and then extend the argument to a
compact connected gauge group $G$, using the invariant inner product
introduced in section~\ref{sec:gaugefields}.  For a related
derivation, see Proposition~2.4 and Corollary~A-2 in
ref.~\cite{LevyNorris2006}.  We do not assume the Yang--Mills equation
in the following derivation.

\subsection{Abelian flux and the group distance}
\label{app:diskAbelian}

Let $D$ be a smooth oriented disk with physical area $|D|$.  For a
$\U(1)$ gauge field, $F=\dd A$ holds. Consider the holonomy along $\partial D$
\begin{align}
 W_{\partial D}\equiv e^{i\varphi},\qquad
 \varphi\equiv \oint_{\partial D}A=\int_D F=\int_D\Phi\,\dvol,
 \label{eq:diskabelian}
\end{align}
where the boundary is positively oriented and we have used Stokes'
theorem. With a unit-normalized $\U(1)$ generator, the distance on the
Lie group manifold from the identity to $e^{i\varphi}$, denoted by
$d_{\U(1)}(1,e^{i\varphi})$, is the smallest absolute value of an
angle representing the same phase.  We thus obtain
\begin{align}
 d_{\U(1)}(1,e^{i\varphi})
 =\min_{m\in\ZZ}|\varphi+2\pi m|
 \leq |\varphi|\leq\int_D|\Phi|\dvol
 \leq\left(|D|\int_D|\Phi|^2\dvol\right)^{1/2},
 \label{eq:diskabelianbound}
\end{align}
where the last inequality follows from the Cauchy--Schwarz inequality.
Thus, although the boundary phase determines the magnetic flux only
modulo $2\pi$, it gives a lower bound on the magnetic energy.

For a non-Abelian gauge field, the holonomy along $\partial D$ is a
path-ordered exponential. Furthermore, the field strengths at
different points transform by different local gauge
transformations. In general, we cannot express the holonomy as
$\exp(i\int_D F)$ as in the Abelian case. Instead, we derive a bound
on the group distance of the boundary holonomy from the identity,
taking into account parallel transport within the disk.

We first recall the definition of the group distance $d_G$. Consider
an arbitrary piecewise smooth path $q(t)$ in $G$, with $0\leq t\leq1$.
We can describe the change of $q(t)$ along the path by the Hermitian
generator $X(t)=-i\dot q(t)q(t)^{-1}$. Using the norm introduced in
section~\ref{sec:gaugefields}, we define the length of the path and
the distance from $I$ to $W\in G$ by
\begin{align}
 L[q]=\int_0^1\norm{X(t)}\dd t,\qquad
 d_G(I,W)=\inf_{q(0)=I,\,q(1)=W}L[q].
 \label{eq:diskpathlength}
\end{align}
Since the norm is invariant under the adjoint action of $G$, both left
and right multiplication by a constant group element preserve the
length of a path. The resulting distance is therefore bi-invariant.
In particular, conjugating $W$ does not change $d_G(I,W)$.

For a compact connected Lie group with a bi-invariant metric, a
shortest path from $I$ to $W$ can be chosen in the form
$q(t)=e^{itX}$, with a constant generator $X$ satisfying $e^{iX}=W$
\cite[Theorems~2.9 and~2.27]{AlexandrinoBettiol2015}.  The length of
such a path is $\norm X$. Thus, the distance $d_G(I,W)$ is given by
the minimum of $\norm X$ over all Hermitian logarithms of $W$. For
$\SU(n)$, these are traceless Hermitian matrices, leading to
eq.~\eqref{eq:groupdistance}.

\subsection{Field strength in the radial gauge}

We introduce polar coordinates $(r,\theta)$ on $D$, with
$0\leq r\leq1$ and $0\leq\theta<2\pi$, such that $r=1$ corresponds to
the positively oriented boundary. The radial coordinate is
dimensionless. We do not restrict the shape of the disk or its
physical metric. Since the disk is contractible, we can work in a
single smooth gauge basis throughout $D$.

Let $A^{\rm old}$ be an arbitrary smooth gauge field on $D$. The
parallel transport $W_{\rm R}(r,\theta)$ from the center of $D$ to
$(r,\theta)$ along a radial line satisfies
\begin{align}
 \partial_r W_{\rm R}(r,\theta)
 =iA^{\rm old}_r(r,\theta)W_{\rm R}(r,\theta),\qquad
 W_{\rm R}(0,\theta)=I.
 \label{eq:diskradialtransport}
\end{align}
We make a change of gauge basis by $h=W_{\rm R}^{-1}$. Substituting
this expression into eq.~\eqref{eq:gaugetransformation}, we find that
the radial component of the transformed gauge field $A'$ vanishes,
$A'_r=0$. This choice of gauge basis, called the radial gauge, is
smooth on the entire disk, including the center: the parallel
transport along a radial line segment depends smoothly on its
endpoint.

In the radial gauge, the field-strength component is simply
$F'_{r\theta}=\partial_r A'_\theta$. Here $A'_\theta$ is the
coefficient of $\dd\theta$ in the gauge field one-form. Since $A'$ is
smooth at the center, $A'_\theta$ must vanish in the limit $r\to0$.
Integrating the field-strength component along a radial line, we
obtain
\begin{align}
 F'_{r\theta}=\partial_r A'_\theta,\qquad
 A'_\theta(r,\theta)=\int_0^r F'_{r\theta}(\rho,\theta)\dd\rho.
 \label{eq:diskradialcurvature}
\end{align}
Note that the commutator term in $F'_{r\theta}$ vanishes because
$A'_r=0$, not because the field strengths at different points
commute. In fact, the field strength appearing in the integral is
related to the original one by
\begin{align}
 F'_{r\theta}(r,\theta)=W_{\rm R}(r,\theta)^{-1}
 F^{\rm old}_{r\theta}(r,\theta)W_{\rm R}(r,\theta).
\end{align}
Thus, the field strengths in eq.~\eqref{eq:diskradialcurvature}
are expressed in the gauge basis obtained by parallel transport
from the center of the disk.

To relate the right-hand side of eq.~\eqref{eq:diskradialcurvature} to
the physical magnetic field $\Phi'$, we write the volume form and the
field-strength component as
\begin{align}
 \dvol=\sigma(r,\theta)\,\dd r\wedge\dd\theta,\qquad
 F'_{r\theta}=\sigma(r,\theta)\Phi',\qquad \sigma>0\quad(r>0),
 \label{eq:diskdensity}
\end{align}
where $\sigma$ is the area density in the polar coordinates.
Evaluating eq.~\eqref{eq:diskradialcurvature} at $r=1$, taking the
norm, and integrating along the boundary, we obtain
\begin{align}
 \int_0^{2\pi}\norm{A'_\theta(1,\theta)}\dd\theta
 \leq\int_0^{2\pi}\dd\theta\int_0^1\dd r\,
              \norm{F'_{r\theta}(r,\theta)}
 =\int_D\norm{\Phi'}\dvol=\int_D\norm{\Phi}\dvol.
 \label{eq:diskradialnorm}
\end{align}
The first inequality follows from the triangle inequality for the
norm. In the last equality, we used the gauge invariance of the
norm of the magnetic field, $\norm{\Phi'}=\norm{\Phi}$.

\subsection{Derivation of the energy bound}

We now consider the parallel transport along $\partial D$ in the
radial gauge. Starting from $(r,\theta)=(1,0)$, the transport matrix
$W(\theta)$ satisfies
\begin{align}
 \frac{\dd W(\theta)}{\dd\theta}
 =iA'_\theta(1,\theta)W(\theta),\qquad W(0)=I.
 \label{eq:diskboundarytransport}
\end{align}
The endpoint $W(2\pi)$ is the boundary holonomy $W_{\partial D}$ in
this gauge basis.  As $\theta$ varies from $0$ to $2\pi$, the
transport matrix describes a path in $G$ from $I$ to
$W(2\pi)$. According to eq.~\eqref{eq:diskboundarytransport}, the
generator of this path is
$-i(\dd W/\dd\theta)W^{-1}=A'_\theta(1,\theta)$.

The length of this particular path cannot be smaller than the group
distance between its endpoints. Using eqs.~\eqref{eq:diskpathlength}
and \eqref{eq:diskradialnorm}, we thus obtain
\begin{align}
 d_G(I,W_{\partial D})
  \leq L[W]
 =\int_0^{2\pi}\norm{A'_\theta(1,\theta)}\dd\theta
 \leq\int_D\norm{\Phi}\dvol
 \leq\left(|D|\int_D\norm{\Phi}^2\dvol\right)^{1/2},
 \label{eq:diskproofchain}
\end{align}
where we have also used the Cauchy--Schwarz inequality in the last
step. Since the distance from $I$ to the boundary holonomy is
invariant under a change of gauge basis at the starting point, the
inequality holds in any gauge basis. This establishes
eq.~\eqref{eq:disk} without assuming the Yang--Mills equation or the
commutativity of the gauge field at different points.

\subsection{Saturation of the bound for a constant magnetic field}

To illustrate when the inequality can be saturated, consider a round
flat disk of physical radius $R$, with dimensionless radial coordinate
$r\in[0,1]$. Let $B$ be a constant Hermitian generator, and consider
the smooth gauge field
\begin{align}
 A_r=0,\qquad A_\theta=\frac{R^2r^2}{2}B,
 \qquad \dvol=R^2r\,\dd r\wedge\dd\theta,
 \qquad \Phi=B.
 \label{eq:diskconstantfield}
\end{align}
In this case, the magnetic field is constant both in magnitude and in
gauge direction in the radial gauge. With $|D|=\pi R^2$, solving
eq.~\eqref{eq:diskboundarytransport} gives
\begin{align}
    W(\theta)=e^{i\theta |D|B/(2\pi)},\qquad
    W_{\partial D}=e^{i|D|B},\qquad
    L[W]=\norm{|D|B}.
 \label{eq:diskconstanttransport}
\end{align}
Furthermore, we have
\begin{align}
 |D|\int_D\norm{\Phi}^2\dvol=\norm{|D|B}^2.
\end{align}
Thus, both the triangle and Cauchy--Schwarz inequalities in
eq.~\eqref{eq:diskproofchain} are saturated. For the first inequality
to be saturated as well, $|D|B$ must be a shortest logarithm of
$W_{\partial D}$. Consequently, the constancy of the magnetic field
alone does not ensure that the energy bound is attained.
For example, in $\U(1)$, a constant field with $|D|B=2\pi$ has
positive energy but trivial boundary holonomy, so the corresponding
lower bound on the energy is zero.

In section~\ref{sec:energyoverview}, we apply eq.~\eqref{eq:disk} to
the disk $D_\varepsilon$ obtained by cutting the orbifold and then take
the limit $\varepsilon\to0$ to obtain eq.~\eqref{eq:bound}.

\section{Consistency conditions for Cartan twists}
\label{app:affine}

Using the parametrization of the Cartan twists in
eqs.~\eqref{eq:affineansatz} and~\eqref{eq:affinecoefficients}, we
solve the cocycle conditions associated with the space-group relations
in section~\ref{sec:setup}.  For each group relation, the exponent of
the corresponding product of twists, in units of $2\pi i$, must belong
to the coroot lattice $\Lambda_{\rm cr}$ in
eq.~\eqref{eq:cocharacter}.  We then use the change of gauge basis in
eq.~\eqref{eq:gaugechange} to remove redundant coefficients.

\subsection{\texorpdfstring{$T^2/\ZZ_2$}{T2/Z2}}
We first discuss the $T^2/\ZZ_2$ case and determine allowed values of
$a_i$, $b_{ij}$, $c$, and $d_i$ in eq.~\eqref{eq:affinecoefficients},
which are constant elements of the Cartan subalgebra $\mathfrak
t_H$. From the space-group relations on $T^2/\ZZ_2$ in
eq.~\eqref{eq:z2spacegroup} and the cocycle condition in
eq.~\eqref{eq:cocycle}, we obtain
\begin{align}
 T_2(u+e_1)T_1(u)&=T_1(u+e_2)T_2(u),\\
 R_0(-u)R_0(u)&=I,\\
 R_0(u+e_i)T_i(u)&=T_i(-u-e_i)^{-1}R_0(u).
\end{align}
They require
\begin{align}
 K\equiv b_{21}-b_{12}\in\Lambda_{\rm cr},\qquad
 L_0\equiv 2c\in\Lambda_{\rm cr},\qquad
 L_i\equiv 2a_i+d_i-b_{ii}\in\Lambda_{\rm cr}.
\end{align}
The general solution is
\begin{align}
 f_1&=(L_1+b_{11}-d_1)/2+b_{11}u^1+(s_{12}-K/2)u^2,\nonumber\\
 f_2&=(L_2+b_{22}-d_2)/2+(s_{12}+K/2)u^1+b_{22}u^2,\nonumber\\
 \rho&=L_0/2+d_1u^1+d_2u^2, 
\end{align}
where $s_{12}\equiv (b_{12}+b_{21})/2$.  In this solution, $b_{11}$,
$b_{22}$, $s_{12}$, and $d_i$ are unconstrained Cartan elements and
can be removed by a change of gauge basis in
eq.~\eqref{eq:gaugechange}.  Take
\begin{align}
 \chi(u)=-\tfrac12 b_{11}(u^1)^2-s_{12}u^1u^2-\tfrac12 b_{22}(u^2)^2
 +\tfrac12(d_1u^1+d_2u^2), \qquad h(u)=e^{2\pi i \chi(u)}.
\end{align}
The normalized exponents then transform as
\begin{align}
  f_i(u) \to  f_i(u)+\chi(u+e_i)-\chi(u), \qquad 
  \rho(u) \to  \rho(u)+\chi(-u)-\chi(u).
\end{align}
The translation differences of the quadratic terms remove $b_{11}$,
$b_{22}$, and $s_{12}$.  The linear term gives
$\chi(-u)-\chi(u)=-d_1u^1-d_2u^2$, so $R_0(u)$ becomes constant. This
gives eq.~\eqref{eq:z2twists} with the same $K=b_{21}-b_{12}$.  The
resulting twist matrices depend only on $K,L_0,L_1,L_2$.

\subsection{\texorpdfstring{$T^2/\ZZ_3$}{T2/Z3}}
\label{app:affinez3}

We derive the allowed values of $a_i$, $b_{ij}$, $c$, and $d_i$ in
eq.~\eqref{eq:affinecoefficients} on $T^2/\ZZ_3$.  The space-group
relations on $T^2/\ZZ_3$ in eq.~\eqref{eq:z3spacegroup} and the
cocycle condition in eq.~\eqref{eq:cocycle} give
\begin{align}
 T_2(u+e_1)T_1(u)&=T_1(u+e_2)T_2(u),
  \label{eq:transconstt2z3}\\
  R_0(\Theta_3^2u)R_0(\Theta_3u)R_0(u)&=I,
  \label{eq:rotationconstt2z3}\\
  R_0(u+v_j)T_j(u)&=T_{j+1}(\Theta_3u)R_0(u),
    \label{eq:mixedconstt2z3}\\
 T_3(u+e_1+e_2)T_2(u+e_1)T_1(u)&=I,
\end{align}
where $j=1,2,3$ is cyclic in the third relation.  The remaining
translation commutativity conditions follow from the first and third
relations.

Since the rotation matrix $\Theta_3$ in
eq.~\eqref{eq:rotationgeometry} obeys $\Theta_3^3=I_2$ and
$I_2+\Theta_3+\Theta_3^2=0$, the rotation relation in
eq.~\eqref{eq:rotationconstt2z3} gives
\begin{align}
  \rho(u)+\rho(\Theta_3u)+\rho(\Theta_3^2u)
  =3c\in\Lambda_{\rm cr}.
\end{align}
To make $R_0$ constant, use $h(u)=e^{2\pi i\chi(u)}$ in
eq.~\eqref{eq:gaugechange}. The rotation exponent transforms as
$\rho(u)\to\rho'(u)=\rho(u)+\chi(\Theta_3u)-\chi(u)$.  Choose
\begin{align}
  \chi_{\rm lin}(u)=\xi_1u^1+\xi_2u^2,\qquad
  \xi_1=\frac{2d_1+d_2}{3},\quad
  \xi_2=\frac{-d_1+d_2}{3}.
\end{align}
With this choice,
$\chi_{\rm lin}(\Theta_3u)-\chi_{\rm lin}(u)=-d_1u^1-d_2u^2$, so the
rotation exponent is constant,
\begin{align}
   J\equiv3c\in\Lambda_{\rm cr}, \qquad \rho'(u)=J/3.
\end{align}
After the basis change, we write the translation exponents as
$f'_j(u)$.  The translation slopes $b_{ij}$ are unchanged, while their
constant terms become $a'_1=a_1+\xi_1$ and $a'_2=a_2+\xi_2$.

With $R_0$ constant, the mixed relation
in eq.~\eqref{eq:mixedconstt2z3} for $j=1$ reduces to
$T_1(u)=T_2(\Theta_3u)$.  Substituting the exponents,
we obtain
\begin{align}
  b_{11}=b_{22},\qquad b_{11}+b_{12}+b_{21}=0,\qquad
  a'_1-a'_2\in\Lambda_{\rm cr}.
\end{align}
The last condition gives $e^{2\pi i a'_1}=e^{2\pi i a'_2}$, so we may
choose their representatives modulo $\Lambda_{\rm cr}$ so that
$a'_1=a'_2\equiv a_0$.

Translation commutativity in eq.~\eqref{eq:transconstt2z3} gives
$K\equiv b_{21}-b_{12}\in\Lambda_{\rm cr}$, as in the $T^2/\ZZ_2$
case.  Defining $ s_{12}\equiv(b_{12}+b_{21})/2$, we can write the
remaining slopes as
\begin{align}
 b_{11}=b_{22}=-2s_{12},\qquad
 b_{12}=s_{12}-\frac K2,\qquad
 b_{21}=s_{12}+\frac K2.
\end{align}
Thus, the first two translation exponents become
\begin{align}
 f'_1(u)=a_0-2s_{12}u^1+\left(s_{12}-\frac K2\right)u^2,\quad 
 f'_2(u)=a_0+\left(s_{12}+\frac K2\right)u^1-2s_{12}u^2.
\end{align}
The mixed relation in eq.~\eqref{eq:mixedconstt2z3} for $j=2$ then
determines the third translation exponent up to a shift in the coroot
lattice. We choose the representative
\begin{align}
 f'_3(u)=a_0+\left(s_{12}-\frac K2\right)u^1
               +\left(s_{12}+\frac K2\right)u^2.
\end{align}
The remaining $j=3$ relation
in eq.~\eqref{eq:mixedconstt2z3} follows from $\Theta_3^3=I_2$.

We next remove $s_{12}$ without changing the constant $R_0$.  The
quadratic form
\begin{align}
 q(u)=(u^1)^2-u^1u^2+(u^2)^2
\end{align}
is invariant under $\Theta_3$, since $q(u)=|u^1+\omega u^2|^2$ and the
rotation multiplies $u^1+\omega u^2$ by $\omega$.  For
$\chi_{\rm quad}(u)=s_{12}q(u)$, the translation differences are
\begin{align}
 \chi_{\rm quad}(u+e_1)-\chi_{\rm quad}(u)
 &=s_{12}(2u^1-u^2+1),\nonumber\\
 \chi_{\rm quad}(u+e_2)-\chi_{\rm quad}(u)
 &=s_{12}(-u^1+2u^2+1),\nonumber\\
 \chi_{\rm quad}(u-e_1-e_2)-\chi_{\rm quad}(u)
 &=s_{12}(1-u^1-u^2).
\end{align}
The change of basis with $h(u)=e^{2\pi i\chi_{\rm quad}(u)}$ in
eq.~\eqref{eq:gaugechange} adds these differences to $f'_j(u)$ and
removes all $s_{12}$-dependent slopes.  The three constant terms are
shifted by the same amount $s_{12}$.  With $a\equiv a_0+s_{12}$, the
exponents after this second change of basis are
\begin{align}
 f''_1(u)&=a-\frac K2u^2,&
 f''_2(u)&=a+\frac K2u^1,\nonumber\\
 f''_3(u)&=a-\frac K2(u^1-u^2),&
 \rho''(u)&=\rho'(u)=c.  
\end{align}

It remains to impose $t_3t_2t_1=1$.
The sum of its three shifted exponents is
\begin{align}
 f''_3(u+e_1+e_2)+f''_2(u+e_1)+f''_1(u)
 =3a+\frac K2\in\Lambda_{\rm cr}.
\end{align}
Consequently, the independent discrete parameters can be written as
\begin{align}
 K\in\Lambda_{\rm cr},\qquad
 L\equiv3a+\frac K2\in\Lambda_{\rm cr},\qquad
 J\equiv3c\in\Lambda_{\rm cr}.
\end{align}
Putting $a=L/3-K/6$, $C=e^{2\pi iL/3}$, and $R=e^{2\pi iJ/3}$ gives
precisely the twist matrices in eq.~\eqref{eq:z3twists}.  Conversely,
these matrices satisfy all the above relations, since
$e^{2\pi iK}=C^3=R^3=I$.
Thus, eq.~\eqref{eq:z3twists} exhausts the Cartan ansatz
in eqs.~\eqref{eq:affineansatz}
and~\eqref{eq:affinecoefficients}, up to the stated
changes of gauge basis and choices of exponent representatives.

\section{Mathematical foundations of the energy minimization method}
\label{app:foundations}

In this appendix, we derive several results used in
sections~\ref{sec:general} and~\ref{sec:vacuumclassification}.  We
first show that the conjugacy classes of the fixed-point matrices are
sufficient to determine the equivalence class of the twist matrices.
We then establish the criterion for the existence of a flat connection
and examine the choice of a shortest logarithm in the common Cartan
construction. In appendix~\ref{app:criticalnormal}, we derive the
general form of a smooth critical connection and the conditions on its
twist matrices. Appendix~\ref{app:attainment} shows why minimizing the
group distance gives constant data satisfying these
conditions. Finally, appendix~\ref{app:curvatureorbit} examines gauge
equivalence of vacua and the uniqueness of the magnetic field at the
absolute minimum.

\subsection{Equivalence of gauge bundle presentations}
\label{app:bundle}

Let $G$ be a compact simply connected Lie group. Consider two sets of
smooth twist matrices $\Omega_s(u)$ and $\Omega'_s(u)$ on $T^2/\ZZ_N$,
with $N=2,3$, both sets of twists satisfying the cocycle condition in
eq.~\eqref{eq:cocycle}.  We denote the corresponding fixed-point
matrices by $P_i$ and $P'_i$, using the same labeled fixed points and
local rotations $\gamma_i$ for both sets. As discussed in
section~\ref{sec:equivalenttwists}, we wish to show that a smooth
change of gauge basis relating the two sets of twists exists if and
only if the corresponding conjugacy classes coincide,
$\cC_i=[P_i]=[P'_i]$, for every $i$.  Related classification results
for bundles over orbifold Riemann surfaces can be found in
refs.~\cite{FurutaSteer1992,NasatyrSteer1995}.  A classification in
terms of the isotropy representations for compact simply connected
gauge groups on a sphere with cone points is also given in
ref.~\cite[theorem~2]{Marin2026Alphabet}.  We here give a direct proof
for the present setting.

The necessity of this condition follows immediately from
eq.~\eqref{eq:piconjug}. To show sufficiency, suppose that for each
fixed point there exists an element $g_i\in G$ such that
$P'_i=g_iP_i g_i^{-1}$. We first construct a smooth change of gauge
basis in a neighborhood of each fixed point and then extend the
identifications to the rest of the orbifold.

Consider a small disk on the covering plane centered at $p_i$, on
which $\gamma_i$ acts as a rotation. For each of the two bundles, we
choose an auxiliary smooth connection invariant under the local
rotation, including its action on the fibers.  Since $\gamma_i^N=1$
and the twist matrices satisfy the cocycle condition, such a
connection can always be obtained by averaging a connection over the
finite local rotation group.  The auxiliary connections are introduced
only to construct local gauge bases; they are not required to satisfy
the Yang--Mills equation.

Starting from a gauge basis at $p_i$, we define a basis at every other
point of the disk by parallel transport along the radial segment from
$p_i$. Since the connection is invariant under the local rotation,
transport along a rotated segment is related to transport along the
original segment by the action of $\gamma_i$. In the resulting smooth
gauge basis, the rotation matrix is therefore independent of position
and equal to its value at the center. We thus have the constant
rotation matrices $P_i$ and $P'_i$ in the two local bases, respectively.
The condition $P'_ig_i=g_iP_i$ means that the constant change of basis
by $g_i$ relates the two local rotation twists throughout the disk.
It defines a smooth identification of the two bundles in the
neighborhood of the fixed point, including the fixed point itself.

We next extend these local identifications to the whole orbifold.
Remove a small open neighborhood of each fixed point, chosen so that
its boundary lies inside the region where the above identification has
already been constructed. On the remaining 2D surface there are no
orbifold fixed points, and both bundles can be locally described as
ordinary smooth principal $G$ bundles.  We keep the identifications
fixed in neighborhoods of the boundaries and triangulate the rest of
the surface.

At each vertex where the identification is not yet prescribed, we
choose an element of $G$ in local gauge bases of the two bundles.  On
each edge, the two bundles can be described in smooth gauge bases, so
extending the identification along the edge amounts to joining its
prescribed endpoint values by a path in $G$. This is possible because
$G$ is connected. Similarly, in smooth gauge bases on each triangular
face, the identifications already defined on its boundary form a
closed path in $G$.
Since $G$ is simply connected ($\pi_1(G)=0$), this path can be
continuously deformed to a point and hence extended to a
map on the whole face. The resulting extensions can be chosen smooth,
by smoothing them relative to the neighborhoods where the local
identifications are already fixed. In this way, we obtain a smooth
bundle isomorphism over the entire orbifold, leaving the base points
unchanged. Note that the connectedness and simple connectedness of $G$
enter in the extensions over edges and faces, respectively.

On the covering plane, this isomorphism is represented in the original
gauge bases by a smooth function $h(u)\in G$. Its compatibility with
the orbifold identifications requires
$ \Omega'_s(u)=h(su)\Omega_s(u)h(u)^{-1}$ for every space-group
element $s$, which is precisely the change of gauge basis in
eq.~\eqref{eq:gaugechange}. Thus, agreement of the fixed-point
conjugacy classes is also sufficient for equivalence of the twists.

The change of gauge basis establishes a one-to-one correspondence
between the smooth connections compatible with the two sets of twists
and preserves their energy. This is why the energy minimization
problem depends only on the conjugacy classes at the labeled fixed
points. Equivalence of the twist matrices does not, however, mean that
two particular compatible connections are gauge equivalent: the change
of gauge basis must also relate the connections themselves.

\subsection{Proof of the flatness criterion}
\label{app:flatcriterionproof}

The necessity of $\delta_G=0$ for the existence of a flat connection
follows from the energy bound in eq.~\eqref{eq:bound}.  Here we show
its sufficiency by constructing constant twists from representatives
$Q_i\in\cC_i$ whose ordered product is the identity.  For this
purpose, it is convenient to express the space-group relations in
terms of the rotations about the fixed points, rather than the
translations and the rotation about the origin.
For related results on representations of orbifold groups and
parabolic bundles, see ref.~\cite{Boden1991}.

Denote the generators of the space group corresponding to $\gamma_i$
in eq.~\eqref{eq:gammaidef} by $c_i$. The space groups
for $N=2,3$ are given, respectively, by
\begin{align}
 \Gamma_{2222}
 &=\langle c_0,c_1,c_2,c_3\mid
          c_i^2=1,\ c_0c_1c_3c_2=1\rangle,\nonumber\\
 \Gamma_{333}
 &=\langle c_0,c_1,c_2\mid
          c_i^3=1,\ c_0c_2c_1=1\rangle ,
 \label{eq:orbifoldgroup}
\end{align}
where the angle brackets specify the generators of the group and the
relations they must satisfy. The order of the product is the same
as in section~\ref{sec:equivalenttwists}. We show that the relations
in eq.~\eqref{eq:orbifoldgroup} are sufficient to recover all the
space-group relations in eqs.~\eqref{eq:z2spacegroup}
and~\eqref{eq:z3spacegroup}.

For $N=2$, the rotations about the four fixed points are given in
eq.~\eqref{eq:z2points}. They generate the space group, since the
rotation about the origin and both translations can be written in
terms of them. To recover their relations, set $r=c_0$, $x=c_1r^{-1}$,
and $y=c_2r^{-1}$.  The relations $c_i^2=1$ for $i=0,1,2$ imply
$r^2=1$, $rxr^{-1}=x^{-1}$, and $ryr^{-1}=y^{-1}$.  Furthermore,
$c_0c_1c_3c_2=1$ determines the remaining generator as
$c_3=c_1rc_2=xyr$. Its square is $c_3^2=xyrxyr=xyx^{-1}y^{-1}$.  Thus,
$c_3^2=1$ implies $xy=yx$. Identifying $x=t_1$ and $y=t_2$, we recover
all the relations in eq.~\eqref{eq:z2spacegroup}.  Conversely, the
rotations given in eq.~\eqref{eq:z2points} satisfy
eq.~\eqref{eq:orbifoldgroup}.

For $N=3$, using the rotations in eq.~\eqref{eq:z3points}, we set
$r=c_0$, $x=c_2r^{-1}$, $y=rxr^{-1}$, and $w=ryr^{-1}$.  Since
$r^3=1$, conjugation by $r$ cyclically permutes $x,y,w$.  Writing
$c_2=xr$, we find $c_2^3=xyw=1$.  The ordered product condition
$c_0c_2c_1=1$ gives $c_1=c_2^{-1}r^{-1}=w^{-1}r$. Hence the remaining
condition $c_1^3=1$ becomes $c_1^3=w^{-1}x^{-1}y^{-1}=1$.  The two
equations require $xyw=yxw=1$, so that $xy=yx$ and
$w=(xy)^{-1}$. Consequently, $x,y,w$ commute with one another.
Identifying $(x,y,w)=(t_1,t_2,t_3)$, we recover all the relations in
eq.~\eqref{eq:z3spacegroup}. Conversely, the original space-group
relations imply those in eq.~\eqref{eq:orbifoldgroup} for the three
rotations. Thus, for either value of $N$, imposing the relations among
the local rotations is equivalent to imposing the full space-group
relations.

Now suppose that $\delta_G=0$. We can then choose representatives
$Q_i\in\cC_i$ with ordered product $I$. Since each $Q_i^N=I$, the
matrices $Q_i$ satisfy all the relations in
eq.~\eqref{eq:orbifoldgroup}.  The assignment $c_i\mapsto Q_i$
therefore defines a homomorphism $\rho$ from the space group to
$G$. Taking
\begin{align}
  \Omega_s(u)=\rho(s),   
\end{align}
for each space-group element $s$, we obtain constant twist matrices
satisfying the exact cocycle condition. The gauge field $A=0$ is
compatible with these twists, and its fixed-point matrices are
precisely the chosen $Q_i$. Since these matrices belong to the
prescribed conjugacy classes, the result of appendix~\ref{app:bundle}
allows us to transform the flat connection to one compatible with the
original twists. This establishes the sufficiency of $\delta_G=0$ in
eq.~\eqref{eq:flatcriterion}.

\subsection{Shortest logarithms and flux matrices}
\label{app:logs}

In the common Cartan construction in
section~\ref{sec:fieldsattaining}, we choose the fixed-point matrices
$P_i$ in a common maximal torus $T$ of $G$.  For a fixed choice of
these matrices, we minimize the norm of a Hermitian logarithm $X$ of
their product $\Pi_N$ in the corresponding Cartan subalgebra
$\mathfrak t_H$.  We first show that restricting the minimization to
$\mathfrak t_H$ does not change the minimum norm.

Let $Y$ be a shortest Hermitian logarithm of $\Pi_N$,
with no restriction to the Cartan subalgebra. As explained
after eq.~\eqref{eq:diskpathlength}, we have
\begin{align}
 e^{iY}=\Pi_N,\qquad \norm{Y}=d_G(I,\Pi_N).  
\end{align}
By conjugation in $G$, we can bring $Y$ to an element
$Y'\in\mathfrak t_H$ without changing its norm.  Since $e^{iY'}$ and
$\Pi_N$ are conjugate elements of the same maximal torus $T$, they are
related by a Weyl transformation. We can therefore choose a Weyl
transformation $w$ such that $w(e^{iY'})=\Pi_N$.  The generator
$X=w(Y')$ then satisfies
\begin{align}
 X\in\mathfrak t_H,\qquad e^{iX}=\Pi_N,\qquad
 \norm{X}=\norm{Y}.
\end{align}
Thus, a shortest logarithm of $\Pi_N$ can be chosen in the specified
Cartan subalgebra without changing any of the fixed-point matrices
$P_i$.  This justifies eq.~\eqref{eq:fixedproductenergy}.

We next express the minimization in terms of the flux matrix. For a
fixed product $\Pi_N=e^{-2\pi iK/N}$, all its Hermitian logarithms in
$\mathfrak t_H$ are of the form $-2\pi(K+N\lambda)/N$, where
$\lambda\in\Lambda_{\rm cr}$, by the definition of the coroot lattice
in eq.~\eqref{eq:cocharacter}.  Thus,
eq.~\eqref{eq:fixedproductenergy} can be written as
\begin{align}
 E(\Pi_N)=\frac{V_N}{2}
 \min_{\lambda\in\Lambda_{\rm cr}}\norm{K+N\lambda}^2 .
 \label{eq:lattice}
\end{align}
The energy minimization at fixed $P_i$ therefore amounts to finding a
flux matrix of smallest norm among those that differ from $K$ by
elements of $N\Lambda_{\rm cr}$.  The resulting energy attains the
lower bound for the bundle if and only if $d_G(I,\Pi_N)=\delta_G$.

Let $K_{\rm s}$ denote a flux matrix attaining the minimum in
eq.~\eqref{eq:lattice}. Since $K_{\rm s}\pm N\alpha^\vee$ gives the
same product $\Pi_N$ for any coroot $\alpha^\vee$, we have
\begin{align}
 0\leq\norm{K_{\rm s}\pm N\alpha^\vee}^2
       -\norm{K_{\rm s}}^2
 =\pm2N(K_{\rm s},\alpha^\vee)
       +N^2\norm{\alpha^\vee}^2.  
\end{align}
To express the bound in terms of the root $\alpha$, let
$\alpha^\sharp\in\mathfrak t_H$ be the vector corresponding to
$\alpha$ under the invariant inner product, namely,
$\alpha(H)=(\alpha^\sharp,H)$ for $H\in\mathfrak t_H$.
The definition of the coroot,
$\alpha^\vee=2\alpha^\sharp/\norm{\alpha^\sharp}^2$,
implies that
$\alpha(H)=2(H,\alpha^\vee)/\norm{\alpha^\vee}^2$.
Using both signs in the above inequality, we thus obtain
\begin{align}
 |(K_{\rm s},\alpha^\vee)|
 \leq\frac{N}{2}\norm{\alpha^\vee}^2,
 \qquad
 |\alpha(K_{\rm s})|
 =\frac{2|(K_{\rm s},\alpha^\vee)|}
        {\norm{\alpha^\vee}^2}\leq N.
 \label{eq:shortestcondition}
\end{align}

The physical meaning of this bound is simple.
If a flux matrix $K$ satisfies $|\alpha(K)|>N$ for some root
$\alpha$, one of the shifts $K\to K\pm N\alpha^\vee$
reduces its norm without changing the product $\Pi_N$.
In $\SU(n)$, such a shift transfers $N$ units of magnetic flux
from one diagonal component to another.
Thus, at the minimum for a fixed product $\Pi_N$, the difference
between any two diagonal entries of $K_{\rm s}$ cannot exceed
$N$ in absolute value.

Note that $K_{\rm s}$ minimizes the energy at fixed $\Pi_N$ and need
not be the flux matrix $K_*$ of the classical vacuum. Embedding the
background into a larger gauge group can also change the allowed
lattice shifts. In particular, the bound in
eq.~\eqref{eq:shortestcondition} alone does not guarantee stability
against all gauge-field fluctuations.

\subsection{Normal form of critical connections and the exact cocycle}
\label{app:criticalnormal}

In this subsection, we derive the normal form of critical connections
in section~\ref{sec:boundsaturation} and show that the conditions in
eq.~\eqref{eq:vacuumtupleconditions} are necessary and sufficient for
its construction. We consider smooth critical connections on the
prescribed orbifold bundle, with the metric and gauge coupling fixed.
No condition of energy minimization is imposed.

\paragraph{Gauge field in the radial gauge.}
Let $A$ be a critical connection, so that $V[A]$ is stationary under
variations of the gauge field satisfying the boundary conditions. Away
from the fixed points, the gauge field can be varied freely in a
sufficiently small region, as explained in
section~\ref{sec:magneticbackgrounds}.  Thus, the usual variational
argument gives the Yang--Mills equation $D_A\Phi=0$ away from the
fixed points.  By smoothness on the covering plane, the equation also
holds at the fixed points.

As in appendix~\ref{app:diskproof}, we can choose a smooth gauge basis by parallel
transport along radial lines from the origin. In this gauge,
$u^aA_a(u)=0$ holds everywhere on the covering plane. The twist matrices
are transformed along with the gauge field. The radial component of
the Yang--Mills equation then reads
\begin{align}
 u^aD_a\Phi=u^a\partial_a\Phi=0.
 \label{eq:radialcriticalconstancy}
\end{align}
Thus, $\Phi$ is constant along each radial line, and smoothness at the
origin requires $\Phi(u)=\Phi(0)$ for all $u$.
Defining $X=\Area_N\Phi(0)$, we have $F_{12}=NX$.

In the radial gauge, differentiating $u^bA_b(u)=0$ gives
$u^b\partial_a A_b=-A_a$. The commutator term in $u^bF_{ba}$ also
vanishes, so that
\begin{align}
 u^bF_{ba}(u)=(u^b\partial_b+1)A_a(u),\qquad
 \frac{\dd}{\dd t}[tA_a(tu)]=t\,u^bF_{ba}(tu).
\end{align}
Integrating the latter relation and using smoothness at $u=0$, we obtain
\begin{align}
 A_a(u)=\int_0^1\dd t\,t\,u^bF_{ba}(tu).
 \label{eq:radialreconstruction}
\end{align}
Substituting the constant field strength, we find $A=X\alpha$, where
$\alpha=\frac N2(u^1\dd u^2-u^2\dd u^1)$ is defined in eq.~\eqref{eq:magneticpotential}, with
$\dd\alpha=N\dd u^1\wedge\dd u^2=\dvol/\Area_N$.

\paragraph{Twist matrices in the same gauge basis.}
We next determine the twists compatible with this gauge field.  Since
every space-group element preserves the metric and orientation, the
boundary condition for the constant magnetic field requires
$[\Omega_s(u),X]=0$ for every $s$. We write $H=C_G(X)$ for the
centralizer of $X$ in $G$; all the twists therefore take values in
$H$.

Consider the rotation $\gamma_i(u)=\Theta_Nu+\ell_i$ about $p_i$,
where $\ell_i=(I_2-\Theta_N)p_i$, and write
$R_i(u)=\Omega_{\gamma_i}(u)$. We use the notation
$v\wedge w=v^1w^2-v^2w^1$ for two-dimensional vectors, also when one
of them is a vector-valued one-form. In particular,
$\alpha=(N/2)u\wedge\dd u$.  The pullback $\gamma_i^*\alpha$ denotes
the one-form obtained by replacing $u$ by $\gamma_i(u)$ and $\dd u$ by
$\Theta_N\dd u$.  Using $\det\Theta_N=1$, we obtain
\begin{align}
 \gamma_i^*\alpha
 =\frac N2(\Theta_Nu+\ell_i)\wedge\Theta_N\dd u
 =\alpha+\frac N2\ell_i\wedge\Theta_N\dd u.
\end{align}
The difference $\gamma_i^*\alpha-\alpha$ is an exact one-form,
denoted by $\dd f_i$. Choosing the
integration constant we have
$f_i(u)=(N/2)\ell_i\wedge \Theta_N(u-p_i)$ so that $f_i(p_i)=0$.
Since $R_i$ commutes with $X$, the boundary condition in
eq.~\eqref{eq:bc} for the connection $A=X\alpha$ reduces to
\begin{align}
 -i(\dd R_i)R_i^{-1}=X\dd f_i.
 \label{eq:criticaltwistdifferential}
\end{align}
This gives $\dd(e^{-iXf_i}R_i)=0$. The normalization of $f_i$ fixes the
constant matrix to $Q_i=R_i(p_i)$. Collecting the results, we have
\begin{align}
 \label{eq:attaincover}
 A&=X\alpha, &\alpha&=\tfrac N2(u^1\dd u^2-u^2\dd u^1),\\
 \label{eq:criticalnormalform}
 \Omega_{\gamma_i}(u)&=e^{iXf_i(u)}Q_i,&f_i(u)&=\tfrac N2\ell_i\wedge\Theta_N(u-p_i).
\end{align}
Thus, the coordinate dependence of each rotation twist is fixed by
$X$, and its constant part is determined by the fixed-point matrix
$Q_i$. We have $[Q_i,X]=0$ and $Q_i\in\cC_i$.  These matrices $Q_i$ are the
fixed-point matrices in the gauge basis of
eq.~\eqref{eq:criticalnormalform}. Note that they need not coincide with the
original $P_i$ or with the transported matrices $Q_i[A]$ defined in
section~\ref{sec:energyoverview}.

\paragraph{Consistency of the rotation twists.}
It remains to impose the cocycle condition in eq.~\eqref{eq:cocycle}.
The rotations $\gamma_i$ generate the space group, whose defining
relations are given in eq.~\eqref{eq:orbifoldgroup}. It is therefore
sufficient to check the relations $\gamma_i^N=1$ and the ordered
product relation for each orbifold.

For the relation $\gamma_i^N=1$, using $[Q_i,X]=0$, we find
\begin{align}
 R_i(\gamma_i^{N-1}u)\cdots R_i(\gamma_i u)R_i(u)
  &=\exp\left[iX\sum_{j=0}^{N-1}f_i(\gamma_i^ju)\right]Q_i^N
    =Q_i^N.
\end{align}
In the last equality, we have used 
\begin{align}
 \sum_{j=0}^{N-1}f_i(\gamma_i^ju)
 &=\frac N2\ell_i\wedge
   \left(\sum_{j=0}^{N-1}\Theta_N^{j+1}\right)(u-p_i)=0, 
\end{align}
where $I_2+\Theta_2=0$ for $N=2$ and $I_2+\Theta_3+\Theta_3^2=0$ for
$N=3$ hold. Hence the cocycle condition for this relation is
equivalent to $Q_i^N=I$.

For $T^2/\ZZ_2$, the fixed points and rotations in
eqs.~\eqref{eq:z2fixedpoints} and~\eqref{eq:z2points} give
\begin{align*}
 R_0(u)=Q_0,\quad  R_1(u)=e^{-iXu^2}Q_1,\quad 
 R_2(u)=e^{iXu^1}Q_2,\quad  R_3(u)=e^{iX(u^1-u^2)}Q_3.
\end{align*}
The relation $\gamma_0\gamma_1\gamma_3\gamma_2=1$ requires the
product of twists below to be the identity. Since all the $Q_i$
commute with $X$, we can collect the coordinate-dependent factors
without changing the order of the $Q_i$:
\begin{align}
 R_0(-u)R_1(e_1+u)R_3(e_2-u)R_2(u)=e^{-iX}Q_0Q_1Q_3Q_2.
\end{align}

For $T^2/\ZZ_3$, using eqs.~\eqref{eq:z3fixedpoints} and~\eqref{eq:z3points}, we have
\begin{align}
 R_0(u)=Q_0, \qquad R_1(u)=e^{\frac32 iX(u^1-1/3)}Q_1,\qquad 
 R_2(u)=e^{\frac32 iX(u^1-u^2-1/3)}Q_2.
\end{align}
The relation $\gamma_0\gamma_2\gamma_1=1$ leads to the product in
eq.~\eqref{eq:z3shiftedidentity}. Using
$e_1+e_2+\Theta_3u=(1-u^2,\,1+u^1-u^2)^\tp$, we obtain
\begin{align}
  R_0(\Theta_3^2u)R_2(e_1+e_2+\Theta_3u)R_1(u)
    =e^{-iX}Q_0Q_2Q_1.
\end{align}

In both cases, the coordinate-dependent factors combine into the
same constant factor $e^{-iX}$. Consequently, the ordered product
relations require
\begin{align}
 e^{-iX}Q_0Q_1Q_3Q_2=I \quad (N=2),\qquad 
 e^{-iX}Q_0Q_2Q_1=I \quad (N=3).
 \label{eq:attainrelators}
\end{align}
As in the common Cartan construction of section~\ref{sec:twists}, the
coordinate-dependent factors compensate for the possibly nonidentity
product of the fixed-point matrices. Here, however, the $Q_i$ need not
commute with one another.

The conditions $Q_i^N=I$ and eq.~\eqref{eq:attainrelators} are not
only necessary but also sufficient for the rotation twists in
eq.~\eqref{eq:criticalnormalform} to satisfy the defining relations in
eq.~\eqref{eq:orbifoldgroup}, provided that $[Q_i,X]=0$.  The twists
for any other space-group element are then obtained by composition,
independently of its expression in terms of the rotation
generators. This establishes the cocycle condition in $G$, including
the relations involving translations, without imposing any further
conditions on the constant data.

\paragraph{Translation twists.}
Although the rotation twists already determine all other twists, it is
useful to examine the translation twists explicitly. For $N=2$,
$t_j=\gamma_j\gamma_0^{-1}$ ($j=1,2$), while for $N=3$,
$t_1=\gamma_2\gamma_0^{-1}$ and $t_2=\gamma_0t_1\gamma_0^{-1}$.  Using
the cocycle condition and $R_0=Q_0$, we have
\begin{align*}
 T_j(u)&=R_j(\Theta_2^{-1}u)Q_0^{-1} &&(N=2,\ j=1,2),\\
 T_1(u)&=R_2(\Theta_3^{-1}u)Q_0^{-1},\qquad
 T_2(u)=Q_0T_1(\Theta_3^{-1}u)Q_0^{-1} &&(N=3).
\end{align*}

The form of these twists can also be obtained directly from the
boundary condition for $A=X\alpha$. Since the translations shift
$\alpha$ by $t_j^*\alpha-\alpha=(N/2)e_j\wedge\dd u$, we have
$T_j(u)=\exp[i(N/2)X(e_j\wedge u)]C_j$ for $j=1,2$, with constant
matrices $C_j\in H$ determined by the rotation twists. Substitution
into the translation cocycle condition
$T_1(u+e_2)T_2(u)=T_2(u+e_1)T_1(u)$ gives
$e^{iNX/2}C_1C_2=e^{-iNX/2}C_2C_1$, or
\begin{align}
 C_1C_2=e^{-iNX}C_2C_1.
 \label{eq:translationconstants}
\end{align}
Thus, the constant factors of the translation twists can fail to
commute, even though the translations commute as space-group elements.
The factor $e^{-iNX}$ belongs to the center of $H$, and is compensated
by the coordinate dependence of the twists in the full $G$ cocycle.
As discussed in section~\ref{sec:rankreduction}, this allows flux matrices outside the
coroot lattice in the more general construction.  For comparison, the
Cartan twists in eq.~\eqref{eq:z2twists} give $C_j=e^{\pi iL_j}$,
while those in eq.~\eqref{eq:z3twists} give $C_1=C_2=Ce^{-\pi iK/3}$.

\paragraph{Construction of a critical connection.}
Conversely, take any constant data $(X,Q_i)$ satisfying
eq.~\eqref{eq:vacuumtupleconditions}. The preceding calculations show
that eqs.~\eqref{eq:attaincover} and~\eqref{eq:criticalnormalform}
define a smooth gauge field and consistent twists on the covering
plane. The boundary conditions for the rotation generators hold by
construction, and hence they hold for every space-group element.
The field strength, Yang--Mills equation, and energy are
\begin{align}
 F=X\frac{\dvol}{\Area_N},\qquad
 D_A(*F)=0,\qquad V[A]=\frac{\norm X^2}{g^2\Area_N}.
 \label{eq:attaincurvature}
\end{align}
This field is stationary under all smooth compatible variations:
when integrating by parts on the covering torus the boundary terms
cancel by the boundary conditions, and there are no additional
boundary terms at the fixed points, since the field is smooth there.

Finally, the constructed twists reproduce the prescribed conjugacy
classes $\cC_i$ at every labeled fixed point. By
appendix~\ref{app:bundle}, a smooth change of gauge basis relates
these twists to the original ones and carries the constructed
connection to a compatible connection with the same energy. This step
uses the simple connectedness of $G$, not of the centralizer $H$. We
have thus shown that every smooth critical connection can be brought
to the form in eqs.~\eqref{eq:attaincover}
and~\eqref{eq:criticalnormalform}, and that every choice of constant
data satisfying eq.~\eqref{eq:vacuumtupleconditions} gives such a
critical connection, whether or not it minimizes the energy.

\subsection{Commutation at a group-distance minimum}
\label{app:attainment}

In section~\ref{sec:boundsaturation}, we use the representatives
$Q_i\in\cC_i$ minimizing the group distance in eq.~\eqref{eq:bound} to
construct a connection attaining the energy lower bound.  We show here
that every shortest Hermitian logarithm $X$ of their ordered product
commutes with each $Q_i$, as required by
eq.~\eqref{eq:vacuumtupleconditions}.  A related construction of
minimizing connections on smooth compact surfaces, based on shortest
logarithms and holonomies commuting with them, was discussed in
ref.~\cite{Sengupta1998Inequality}.

As discussed in appendix~\ref{app:diskAbelian}, the bi-invariant group distance is
related to the norm of a shortest logarithm by
\begin{align}
 d_G(I,U)=\min_{\substack{X\in\mf g,~ e^{iX}=U}}\norm X.
 \label{eq:attainshortestlog}
\end{align}
Choose a minimizing set of representatives, and write them in product
order as $B_1,\ldots,B_m$, with $U=B_1\cdots B_m$.  For $N=2$, we have
$(B_1,B_2,B_3,B_4)=(Q_0,Q_1,Q_3,Q_2)$, while for $N=3$,
$(B_1,B_2,B_3)=(Q_0,Q_2,Q_1)$.  Fix any shortest logarithm $X$ of $U$,
so that $e^{iX}=U$ and $\norm X=\delta_G$.

To make use of the minimality of $U$, we split the product into two
parts,
\begin{align}
 S_k=B_1\cdots B_k,\qquad R_k=B_{k+1}\cdots B_m,
 \qquad U=S_kR_k,
 \label{eq:attainpartialproducts}
\end{align}
for $1\leq k<m$. We conjugate all the factors in $R_k$ by the same
matrix $e^{i\epsilon Y}$, with an arbitrary Hermitian generator $Y$,
while keeping the factors in $S_k$ fixed.
The varied product is then
\begin{align}
 U_\epsilon=S_k e^{i\epsilon Y}R_k e^{-i\epsilon Y}
 =e^{i\epsilon Y_k}e^{iX}e^{-i\epsilon Y},
 \qquad Y_k\equiv\Ad_{S_k}Y.
 \label{eq:attainendpoint}
\end{align}
Each factor remains in its prescribed conjugacy class, so
$d_G(I,U_\epsilon)\geq\delta_G$ for any real $\epsilon$.

The group distance $d_G(I,U_\epsilon)$ need not be differentiable
with respect to $\epsilon$ at $\epsilon=0$.
We therefore introduce the following path from $I$ to $U_\epsilon$,
which depends smoothly on $\epsilon$:
\begin{align}
 q_\epsilon(t)=e^{it\epsilon Y_k}e^{itX}e^{-it\epsilon Y},
 \qquad 0\leq t\leq1.
 \label{eq:attainvariedpath}
\end{align}
At $\epsilon=0$ this is the shortest path $e^{itX}$ associated with
our chosen $X$. Its Hermitian generator is
\begin{align}
 -i\dot q_\epsilon q_\epsilon^{-1}
 =\Ad_{e^{it\epsilon Y_k}}
   \left[X+\epsilon\left(Y_k-\Ad_{e^{itX}}Y\right)\right].
 \label{eq:attainpathvelocity}
\end{align}
Here and below the dot denotes differentiation with respect to $t$.
Using the definition of the path length in eq.~\eqref{eq:diskpathlength},
invariance of the norm under adjoint actions, 
and the Cauchy--Schwarz inequality, we obtain
\begin{align}
 \norm X^2=\delta_G^2\leq d_G(I,U_\epsilon)^2
 \leq L[q_\epsilon]^2
 \leq\int_0^1\norm{X+\epsilon(Y_k-\Ad_{e^{itX}}Y)}^2\dd t.
 \label{eq:attainlengthcomparison}
\end{align}
Since $\Ad_{e^{-itX}}X=X$, the integral on the right is
\begin{align}\notag
&  \int_0^1\norm{X+\epsilon(Y_k-\Ad_{e^{itX}}Y)}^2\dd t\\
  &\qquad \qquad =
 \norm X^2+2\epsilon(X,Y_k-Y)
 +\epsilon^2\int_0^1\norm{Y_k-\Ad_{e^{itX}}Y}^2\dd t.
 \label{eq:attainpathenergy}
\end{align}
The inequality must hold for both signs of arbitrarily small
$\epsilon$. Hence the coefficient of the linear term must vanish:
\begin{align}
 0=(X,Y_k-Y)=(\Ad_{S_k^{-1}}X-X,Y)
 \qquad\text{for all }Y\in\mf g.
 \label{eq:attainorthogonality}
\end{align}
By positive definiteness of the inner product, this implies
$\Ad_{S_k}X=X$. Since the splitting point $k$ is arbitrary, every
partial product $S_k$ commutes with $X$. This also holds for
$S_0=I$ and $S_m=U=e^{iX}$. It follows that each individual factor
$B_k=S_{k-1}^{-1}S_k$ commutes with $X$. Returning to the original
notation, we have proved
\begin{align}
 Q_i\in H\equiv C_G(X)=\{h\in G\mid\Ad_h X=X\}
 \qquad\text{for every }i.
 \label{eq:attaincentralizer}
\end{align}

The argument applies to every shortest logarithm of the minimizing
product, including when such logarithms are not unique, because we
have not differentiated the distance function or varied the choice of
$X$. It also applies to $X=0$. Note that the $Q_i$ are not required to
commute with one another; they only have to commute with $X$.
This argument holds for any compact connected Lie group with a
bi-invariant metric. For a related description of the differential of
the product of conjugacy classes, see
ref.~\cite{AlekseevMalkinMeinrenken1998}.

Thus, the minimizing representatives and any of their shortest
logarithms satisfy all the conditions in eq.~\eqref{eq:vacuumtupleconditions}.
By appendix~\ref{app:criticalnormal}, they give a smooth critical
connection on the prescribed bundle with energy
$V[A]=\norm X^2/(g^2\Area_N)=\delta_G^2/(g^2\Area_N)$.
This attains the lower bound valid for all compatible smooth
connections, proving eq.~\eqref{eq:attainedminimum} without assuming
the existence of an absolute minimum in advance.
Conversely, as shown in section~\ref{sec:boundsaturation}, the
constant data of every absolute minimum satisfy
$\delta_G\leq d_G(I,e^{iX})\leq\norm X=\delta_G$.
This establishes the characterization of all absolute minima in
terms of the minimizing representatives $Q_i$ and shortest
logarithms $X$ of their ordered product.

\subsection{Gauge equivalence, the vacuum magnetic field, and moduli space}
\label{app:curvatureorbit}

In this subsection, we give further details of the arguments in
section~\ref{sec:gaugequotient}. We first relate gauge equivalence on
the prescribed bundle to the simultaneous conjugation of the constant
data $(X,Q_i)$. We then show that the magnetic field in the classical
vacuum is uniquely determined up to conjugation.

\paragraph{Gauge equivalence.}
Consider two critical connections in the normal form of
eq.~\eqref{eq:vacuumcanonicalform}, specified by the constant data
$(X,Q_i)$ and $(X',Q'_i)$, respectively.  Although they belong to the
same gauge bundle, their twist matrices in the normal form are
generally different.  We therefore distinguish a change of gauge basis
relating the two normal forms from a gauge transformation that
preserves the originally prescribed twist matrices.

Let $(A_1,\Omega^{(1)})$ and $(A_2,\Omega^{(2)})$ denote the two
normal forms, and let $\Omega$ denote the originally prescribed
twists.  By appendix~\ref{app:criticalnormal}, there exist smooth
changes of gauge basis $h_1(u)$ and $h_2(u)$ that bring the two normal
forms to the common presentation with twists $\Omega$, as illustrated
below:
\begin{align}
 \begin{array}{ccc}
 (A_1,\Omega^{(1)})
 & \xrightarrow{\ h\ } &
 (A_2,\Omega^{(2)}) \\[2mm]
 {\scriptstyle h_1}\ \big\downarrow
 & &
 \big\downarrow\ {\scriptstyle h_2} \\[2mm]
 (\widetilde A_1,\Omega)
 & \xrightarrow{\ g\ } &
 (\widetilde A_2,\Omega).
 \end{array} 
\end{align}
If the connections $\widetilde A_1$ and $\widetilde A_2$ are related
by a gauge transformation $g(u)$ preserving $\Omega$, then
$h=h_2^{-1}gh_1$ relates the two normal forms, including their twist
matrices.  Conversely, if a smooth change of gauge basis $h(u)$
relates the two normal forms, then $g=h_2hh_1^{-1}$ relates the
corresponding connections with the prescribed twists.  Different
choices of $h_1$ and $h_2$ merely change $\widetilde A_1$ and
$\widetilde A_2$ by gauge transformations on the original bundle.
Thus, gauge equivalence on the original bundle can be determined
entirely within the normal form.  Throughout this comparison, the
orbifold coordinates and the labels of the fixed points are kept
fixed.

As shown in section~\ref{sec:gaugequotient}, the transformation laws
of the curvature and the connection require $h(u)$ to be constant.
Hence, despite the possible coordinate dependence of the gauge
transformation $g(u)$ on the original bundle, it suffices to consider
constant transformations $h\in G$ between the normal forms.  Gauge
equivalence is therefore precisely the simultaneous conjugation in
eq.~\eqref{eq.gteq_normal}, and the stabilizer of any critical
connection is given by eq.~\eqref{eq:normalstabilizer}.  Thus, using
the characterization of all absolute minima in
section~\ref{sec:boundsaturation}, we can write their space modulo
gauge equivalence as
\begin{align}
 \mathcal M_{\min}\simeq
 \left\{(X,Q_i)\ \left|\
 \begin{gathered}
  X\in\mathfrak g,\quad Q_i\in\cC_i,\quad [X,Q_i]=0,\\
  \prod_iQ_i=e^{iX},\quad \norm X=\delta_G
 \end{gathered}\right.\right\}\big/G ,
 \label{eq:criticalminpairs}
\end{align}
where $G$ acts by simultaneous conjugation.

\paragraph{Shortest logarithms and conjugacy classes.}
We next examine which $X$ can occur at the absolute minimum.  Choose a
maximal torus of $G$ and a closed positive Weyl chamber in its
Hermitian Cartan subalgebra, denoted by $\mathfrak t_{H,+}$.  For a
compact simply connected group, every element of $G$ is conjugate to
an element of the form $e^{iY}$, where $Y$ can be chosen uniquely in
the closed fundamental Weyl alcove $\mathfrak A$: 
\begin{align}
 \mathfrak A=\{Y\in\mathfrak t_{H,+}:\ 
 \theta_j(Y)\leq 2\pi
 \text{ for each simple factor }j\}.  
\end{align}
Here we write $G=\prod_j G_j$, where each $G_j$ is a simple Lie group,
and $\theta_j$ denotes the highest root of $G_j$ \cite[sections~1.1
and~3.1]{BorelFriedmanMorgan2002}.  Thus, each conjugacy class of $G$
corresponds to a unique point in $\mathfrak A$.  The factor $2\pi$ is
due to our convention $e^{iY}$.

For our purpose, it is important that $Y$ is a shortest logarithm of
$e^{iY}$. To see this, take any shortest logarithm $Z$ of an arbitrary
group element and conjugate it into $\mathfrak t_{H,+}$.  If
$\theta_j(Z)>2\pi$ for some $j$, we can reduce its norm by a shift
along the corresponding coroot $\theta_j^\vee$.  Indeed, since
$e^{2\pi i\theta_j^\vee}=I$, the shift $Z'=Z-2\pi\theta_j^\vee$ leaves
the exponential unchanged.  Using the same norm comparison as in
appendix~\ref{app:logs}, we find
\begin{align}
 \norm{Z'}^2-\norm Z^2
 =-2\pi\bigl(\theta_j(Z)-2\pi\bigr)\norm{\theta_j^\vee}^2<0.  
\end{align}
This contradicts the choice of $Z$ as a shortest logarithm.  Thus, its
representative in the positive Weyl chamber must belong to
$\mathfrak A$. By the uniqueness of the alcove representative, we
obtain $d_G(I,e^{iY})=\norm Y$ for $Y\in\mathfrak A$.  Moreover, since
all shortest logarithms of a given group element are conjugate to the
same alcove representative, they are conjugate to one another in $G$.
The argument also applies on the boundary of $\mathfrak A$ and to
independent positive normalizations of the inner product on the simple
factors of $G$.

\paragraph{Uniqueness of the vacuum magnetic field.}
For the prescribed fixed-point conjugacy classes, define
\begin{align}
 \mathcal P_{\cC}=\left\{Y\in\mathfrak A\ \middle|\
                         e^{iY}\in\prod_i\cC_i\right\}.
 \label{eq:alcovepolytope}
\end{align}
This is the set of alcove representatives of all
possible product classes. The set is nonempty and
compact. Moreover, the multiplicative convexity theorem
implies that this set is a convex polytope
\cite[Corollary~4.13]{MeinrenkenWoodward1998};
see also ref.~\cite[section~1]{TelemanWoodward2003}.

To apply the theorem, we regard the product relation as
$B_1\cdots B_m B_{m+1}=I$, where $B_1,\ldots,B_m$ are defined in
appendix~\ref{app:attainment}.  Fixing the conjugacy classes of the
first $m$ factors, the possible alcove parameters of $B_{m+1}$ form a
convex set.  Since $B_{m+1}$ is the inverse of the ordered product and
inversion acts linearly on the alcove as $Y\mapsto -w_0Y$, where $w_0$
is the longest Weyl element, the set $\mathcal P_{\cC}$ is also
convex.

Since the norm of an alcove representative equals the group distance
from the identity, the minimization of the group distance reduces to
the minimization of $\norm Y^2$ on $\mathcal P_{\cC}$.
The squared norm is strictly convex, so it attains
its minimum on the compact convex set $\mathcal P_{\cC}$
at a unique point, which we denote by $X_*$.
We thus have
\begin{align}
 \norm{X_*}^2
 =\min_{Y\in\mathcal P_{\cC}}\norm Y^2
 =\delta_G^2.
 \label{eq:curvatureminimizer}
\end{align}
For any absolute minimum, $X$ is a shortest logarithm of $\prod_iQ_i$.
Its representative in the positive Weyl chamber must therefore
coincide with $X_*$, as shown above. Hence, in the normal form, the
magnetic field of every absolute minimum can be brought to
$\Phi=X_*/\Area_N$ by a constant change of gauge basis. This
establishes the uniqueness of the magnetic field up to conjugation,
not necessarily the uniqueness of the vacuum itself.

\paragraph{Vacuum moduli space at fixed
  \texorpdfstring{$X_*$}{X*}.}
Once we choose $X=X_*$, the remaining changes of gauge basis in
eq.~\eqref{eq:criticalminpairs} are constant transformations belonging
to $H_{X_*}=C_G(X_*)$. Thus, we can express the vacuum moduli space as
\begin{align}
 \mathcal M_{\min}\simeq
 \frac{\left\{(Q_i)\;\middle|\;
 Q_i\in\cC_i\cap H_{X_*},\quad \prod_iQ_i=e^{iX_*}
 \right\}}{H_{X_*}},
 \label{eq:fixedcurvaturemoduli}
\end{align}
which is eq.~\eqref{eq:vacuummoduli}. Conversely, every choice of the
$Q_i$ in the numerator satisfies the normal-form conditions and
attains the minimum energy. The quotient is taken with respect to
simultaneous conjugation by $H_{X_*}$. Note that the intersection
$\cC_i\cap H_{X_*}$ may contain several conjugacy classes of
$H_{X_*}$. All of them must be included. Different points in this
space can have different residual gauge symmetries, even though
they have the same magnetic field in this gauge basis.

\section{Explicit energy calculations and minimizing configurations}
\label{app:explicitenergies}

\subsection{Energy minimization for a fixed product in \texorpdfstring{$\SU(n)$}{SU(n)}}
\label{app:sunlogs}

In section~\ref{sec:fieldsattaining}, we introduced the minimum energy
$E(\Pi_N)$ in eq.~\eqref{eq:fixedproductenergy} for a fixed product
$\Pi_N$ in the maximal torus $T$ of $G$.  Here, for $G=\SU(n)$, we
evaluate this energy in terms of the eigenvalue multiplicities of
$\Pi_N$.  Since the fixed-point matrices belong to a common maximal
torus and satisfy $P_i^N=I$, their product satisfies $\Pi_N^N=I$.  A
Hermitian logarithm $X$ with $e^{iX}=\Pi_N$ commutes with $\Pi_N$ and
can be diagonalized within its eigenspaces, including degenerate ones.
Minimizing $\tr_n X^2$ subject to $\tr_n X=0$ therefore amounts to
choosing eigenangles for this particular product.

For $N=2$, $\Pi_2^2=I$ and $\det\Pi_2=1$, so the eigenvalue $-1$ has even
multiplicity $2r$. Each such eigenvalue requires an angle of magnitude
at least $\pi$. Taking $r$ angles of each sign $\pm\pi$ and setting
all remaining angles to zero saturates this estimate with zero trace.
In the units of eq.~\eqref{eq:units},
eq.~\eqref{eq:fixedproductenergy} gives
\begin{align}
 d_{\SU(n)}(I,\Pi_2)^2=2r\pi^2,\qquad E(\Pi_2)=rV_2 .
 \label{eq:singlez2}
\end{align}

For $N=3$, let $n_0,n_+,n_-$ denote the eigenvalue multiplicities of
$1,\omega,\omega^{-1}$ in $\Pi_3$, respectively, where
$\omega=e^{2\pi i/3}$.  The logarithm $X$ can be chosen to be
diagonal, with eigenvalues $x_j$ $(j=1,\dots,n)$ given by
\begin{align}
 x_j=\frac{2\pi}{3}(a_j+3m_j),\qquad
 a_j\in\{0,1,-1\},\qquad m_j\in\ZZ.
\end{align}
By definition, we have $\sum_j a_j=n_+-n_-$.  The conditions
$\det \Pi_3=1$ and $\tr X=0$ require
\begin{align}
 d\equiv \frac{n_+-n_-}{3}\in\ZZ,\qquad \sum_j m_j=-d.
\end{align}
Since $|a_j|\leq 1$ and $m_j$ is an integer,
we have
\begin{align}
 (a_j+3m_j)^2-a_j^2
 =9m_j^2+6a_jm_j
 \geq 9m_j^2-6|m_j|
 \geq 3|m_j|.
\end{align}
Using $\sum_j a_j^2=n_++n_-$ and
$\sum_j|m_j|\geq|\sum_jm_j|=|d|$, we obtain
\begin{align}
 \sum_j(a_j+3m_j)^2
 \geq \sum_j(a_j^2+3|m_j|)
 \geq n_++n_-+3|d|
 =2\max(n_+,n_-).
\end{align}
For $d>0$, we can choose $m_j=-1$ for $d$ entries with $a_j=1$ and
$m_j=0$ for all remaining entries, since $d\leq n_+$.  This changes
$d$ eigenangles from $+1$ to $-2$ in units of $2\pi/3$.  Similarly,
for $d<0$, we can change $|d|$ eigenangles from $-1$ to $+2$.  For
$d=0$, we simply choose $m_j=0$ for all $j$.  These choices satisfy
the tracelessness condition and attain the lower bound, giving
\begin{align}
 d_{\SU(n)}(I,\Pi_3)^2=\frac{8\pi^2}{9}\max(n_+,n_-),\qquad
 E(\Pi_3)=\max(n_+,n_-)V_3 .
 \label{eq:singlez3}
\end{align}

For either $N=2$ or $N=3$, the energy $E(\Pi_N)$ coincides with the
absolute minimum on the bundle if and only if $d_G(I,\Pi_N)=\delta_G$,
as follows from eqs.~\eqref{eq:fixedproductenergy}
and~\eqref{eq:attainedminimum}.  Otherwise, $E(\Pi_N)$ is higher than
the absolute minimum, although it is the lowest energy attainable in
the common Cartan construction with that fixed product.

\subsection{Existence of rank-preserving flat vacua in
\texorpdfstring{$\SU(n)$}{SU(n)}}
\label{app:flat}

For $\SU(n)$ gauge theories on $T^2/\ZZ_N$ with $N=2,3$, we show that
if a bundle admits a flat connection, it also admits a flat connection
with diagonal constant twists. Thus, as stated in
eq.~\eqref{eq:sunflatRP}, a rank-preserving flat vacuum always exists
whenever $\delta_{\SU(n)}=0$. This result is related to and consistent
with the classification of constant twists in
ref.~\cite{Kawamura:2022OrbifoldBC}.

On the simply connected covering plane, a flat connection can be
brought to $A=0$ by a smooth change of gauge basis. The boundary
condition in eq.~\eqref{eq:bc} then requires all the twists to be
constant. In particular, $T_1,T_2,R_0$ satisfy the space-group
relations. Since the two translation
matrices commute, we can simultaneously diagonalize them.
Let $E$ be a simultaneous eigenspace of $T_1$ and $T_2$, specified
by a pair of translation eigenvalues. The space-group relations
imply that $R_0$ maps $E$ to another simultaneous eigenspace.
Since $R_0^N=I$ and $N=2,3$ are prime, the eigenspaces related by
successive applications of $R_0$ form either a single invariant
space or a cycle of $N$ distinct spaces.

In both cases, our aim is to obtain diagonal constant twists while
preserving the eigenvalue multiplicities of every fixed-point matrix
on the corresponding subspace.  In the first case, diagonal constant
twists are directly obtained by simultaneous diagonalization: the
translations act as scalar matrices on $E$, so we can diagonalize
$R_0$ within $E$ without changing the diagonal form of the
translations. In the second case, we use bundle equivalence as
follows.  Let the $N$ spaces be $E_j=R_0^j E_0$ ($j=0,\ldots,N-1$),
each of dimension $d$.  Although the translations act as scalar
matrices on each $E_j$, their pairs of eigenvalues differ between
these spaces.  On their direct sum, every fixed-point matrix $P_i$
acts cyclically on the $E_j$, since it is the product of a translation
and $R_0$.  By choosing an orthonormal basis of $E_0$ and its
successive images under $P_i$, and using $P_i^N=I$, we see that $P_i$
has each of the $N$th roots of unity as an eigenvalue with
multiplicity $d$.  This is true at every fixed point.  Rather than
simultaneously diagonalizing the original twists, we construct new
diagonal twists on this block that preserve the fixed-point eigenvalue
multiplicities:
\begin{align}
 T'_1=T'_2=I_{Nd},\qquad
 R'_0=\diag(1,\zeta,\ldots,\zeta^{N-1})\otimes I_d,
 \qquad \zeta=e^{2\pi i/N}.  
\end{align}
These diagonal matrices satisfy the space-group relations and
reproduce the eigenvalue multiplicities of every $P_i$ on the block.

Applying these operations to all the orbits of simultaneous
eigenspaces under $R_0$, we obtain diagonal constant twists with the
prescribed fixed-point conjugacy classes. The determinant of each
fixed-point matrix is unchanged, and since the fixed-point rotations
generate the space group, all the new twists belong to $\SU(n)$. By
the equivalence of twists established in appendix~\ref{app:bundle},
the new flat connection can be brought to the original boundary
conditions by a smooth change of gauge basis. This establishes
eq.~\eqref{eq:sunflatRP}.
Note that, even after both flat connections are expressed
with the same prescribed twists, they need not be gauge
equivalent in the sense of section~\ref{sec:boundarydata}.
This is because the replacement can change the eigenvalues
of the holonomies around the torus cycles, which include
the contributions from both the gauge potential and the
translation twists.

As a consequence, the existence of a flat connection can be tested
using only diagonal representatives of the prescribed fixed-point
conjugacy classes. For $N=2$, the explicit criterion is already given
in eq.~\eqref{eq:z2fullflat}, as derived in
appendix~\ref{app:z2fullproof}. For $N=3$, let $d_{i,e}$ denote the
multiplicity of the eigenvalue $\omega^e$ at $p_i$, with $i,e=0,1,2$
and $\omega=e^{2\pi i/3}$. Each common basis vector of the three
diagonal fixed-point matrices is assigned a pattern
$\boldsymbol a=(a_0,a_1,a_2)$, with $a_i\in\{0,1,2\}$.  The product of
its three eigenvalues must be one, so that $a_0+a_1+a_2=0\pmod 3$.
There are nine such patterns: $(0,0,0)$, $(1,1,1)$, $(2,2,2)$, and the
six permutations of $(0,1,2)$.  We now assign these nine patterns to
the $n$ diagonal components so as to reproduce the prescribed
eigenvalue multiplicities at all three fixed points.  Let
$m_{\boldsymbol a}$ denote the number of diagonal components with
pattern $\boldsymbol a$.  The requirement that the eigenvalue
$\omega^e$ appears exactly $d_{i,e}$ times at the fixed point $p_i$
gives
\begin{align}
 \sum_{\boldsymbol a:a_i=e}m_{\boldsymbol a}=d_{i,e}
 \quad (i,e=0,1,2),\qquad m_{\boldsymbol a}\in\ZZ_{\geq0}.
 \label{eq:flattriples}
\end{align}
Here the sum is restricted to the nine allowed patterns.  For example,
the condition for $i=e=0$ is
$m_{(0,0,0)}+m_{(0,1,2)}+m_{(0,2,1)}=d_{0,0}$.  A nonnegative integer
solution to eq.~\eqref{eq:flattriples} reproduces the prescribed
eigenvalue multiplicities and gives commuting representatives whose
product is the identity.  Conversely, by the result above, a flat
connection implies the existence of such a solution. Thus,
eq.~\eqref{eq:flattriples} provides a necessary and sufficient
condition for the existence of a flat connection on $T^2/\ZZ_3$ for
arbitrary $n$.

\subsection{Minimum energy and classical stability for
\texorpdfstring{$\SU(n)$}{SU(n)} on
\texorpdfstring{$T^2/\ZZ_2$}{T2/Z2}}
\label{app:z2fullproof}

In this appendix, we determine the minimum energy for $\SU(n)$ gauge
theories on $T^2/\ZZ_2$ with arbitrary fixed-point conjugacy classes
in eq.~\eqref{eq:z2fullclasses}. We first derive a lower bound on the
energy without assuming that the representatives of these classes
commute. We then construct diagonal representatives that attain the
bound, thereby establishing eqs.~\eqref{eq:z2fulldistance}
and~\eqref{eq:z2fullenergy}.  For bundles that do not admit flat
connections, we further establish the uniqueness of the
magnetized vacuum and determine its residual gauge symmetry.
Finally, for the common Cartan backgrounds with the twists in
eq.~\eqref{eq:z2twists}, we show that the absence of NO modes is
equivalent to attaining the absolute minimum, as stated in
eq.~\eqref{eq:z2modecriterion}.

\paragraph{Lower bound on the energy.}
Let $Q_i\in\cC_i$ be arbitrary representatives of the four fixed-point
conjugacy classes. Each $Q_i$ has $2r_i$ negative and $n-2r_i$
positive eigenvalues. We do not require the $Q_i$ to
commute. Nevertheless, for certain choices of the multiplicities,
there must be a subspace on which all four matrices have definite
signs and an odd number of these signs are negative.  On such a
subspace, their ordered product $U=Q_0Q_1Q_3Q_2$ acts as $-I$.

To quantify this observation, denote the eigenspaces of $Q_i$ with
eigenvalues $\pm1$ by $E_i^\pm$. Consider a choice of four signs
$\tilde p=(\tilde p_0,\tilde p_1,\tilde p_2,\tilde p_3)$, with
$\tilde p_i=\pm1$, and define
\begin{align}
 a_i(\tilde p)\equiv \begin{cases}
  2r_i,&\tilde p_i=+1,\\
  n-2r_i,&\tilde p_i=-1.
 \end{cases}
 \qquad
 \ell_{\tilde p}\equiv n-\sum_{i=0}^3 a_i(\tilde p).
 \label{eq:z2neighborsizes}
\end{align}
Here $a_i(\tilde p)$ counts the eigenvalues of $Q_i$ opposite to
$\tilde p_i$, namely the codimension of $E_i^{\tilde p_i}$.  In other
words, the condition $Q_i v=\tilde p_i v$, which defines
$E_i^{\tilde p_i}$, imposes $a_i(\tilde p)$ independent linear
constraints on the components of $v$.  Since some of these constraints
may be redundant when all four conditions are imposed simultaneously,
the total number of independent constraints cannot exceed
$\sum_i a_i(\tilde p)$.  Thus, the dimension of the common eigenspace
$W_{\tilde p}$ satisfies
\begin{align}
W_{\tilde p}\equiv \bigcap_{i=0}^3 E_i^{\tilde p_i}, \qquad   \dim W_{\tilde p} \geq\ell_{\tilde p}.
 \label{eq:z2intersections}
\end{align}
When precisely one sign, say $\tilde p_i$, is negative, the lower
bound on the dimension is $\ell_{\tilde p}=2(2r_i-r_{\rm tot})$.  When
precisely one sign, say $\tilde p_i$, is positive, it is
$\ell_{\tilde p}=2(r_{\rm tot}-2r_i-n)$. These are all the sign
patterns with an odd number of negative signs. Thus, the definition of
$q$ in eq.~\eqref{eq:z2fullq} can be written as
\begin{align}
 2q=\max\left\{0,\max_{\tilde p:\,\prod_i \tilde p_i=-1}\ell_{\tilde p}\right\}.
 \label{eq:z2oddfacet}
\end{align}
For any sign pattern $\tilde p$ satisfying $\prod_i \tilde p_i=-1$,
every vector in the common eigenspace $W_{\tilde p}$ is also an
eigenvector of $U$ with eigenvalue $-1$.  Thus, we have
\begin{align}
  \dim\ker(U+I)\geq\dim W_{\tilde p}\geq\ell_{\tilde p}.
\end{align}
For $q>0$, we can choose a sign pattern satisfying
$\prod_i \tilde p_i=-1$ and $\ell_{\tilde p}=2q$.  It follows that $U$
has at least $2q$ linearly independent eigenvectors with eigenvalue
$-1$.

Since $X$ commutes with $U=e^{iX}$, it can be diagonalized within each
eigenspace of $U$.  On the eigenspace of $U$ with eigenvalue $-1$,
each eigenvalue of $X$ must be an odd multiple of $\pi$.
Consequently, for any choice of the representatives $Q_i$ and any
traceless Hermitian $X$ satisfying $e^{iX}=U$, we obtain
\begin{align}
 \norm{X}^2\geq2q\pi^2,\qquad
 \delta_{\SU(n)}^2\geq2q\pi^2.
 \label{eq:z2loglower}
\end{align}
This bound also holds trivially for $q=0$. By
eq.~\eqref{eq:attainedminimum}, it gives $V_{\min}\geq qV_2$.

\paragraph{Attainment of the lower bound.}
We now restrict the representatives to a common maximal torus,
choosing all four matrices to be diagonal.  In accordance with the
notation in section~\ref{sec:fieldsattaining}, we denote their ordered
product by $\Pi_2$.  We show that $\Pi_2$ can have precisely $2q$
negative eigenvalues.  First consider two matrices $Q_a$ and $Q_b$. A
diagonal entry of $Q_aQ_b$ is negative if the corresponding entries of
$Q_a$ and $Q_b$ have opposite signs. Let $2s_{ab}$ denote the number
of such entries. If the negative entries of the two matrices overlap
as much as possible, we obtain $s_{ab}=|r_a-r_b|$. If they overlap as
little as possible, we obtain $s_{ab}=\min(r_a+r_b,n-r_a-r_b)$. All
intermediate integer values can be realized by changing the overlap
one entry at a time.  Thus,
\begin{align}
 L_{ab}\leq s_{ab}\leq U_{ab},\qquad
 L_{ab}\equiv |r_a-r_b|,\qquad
 U_{ab}\equiv \min(r_a+r_b,n-r_a-r_b).
 \label{eq:z2pairintervals}
\end{align}

We apply this observation to the two products $Q_0Q_1$ and
$Q_3Q_2$. For given $s_{01}$ and $s_{32}$, we can permute the diagonal
entries within each pair simultaneously so that all the negative
entries of the product with fewer negative entries coincide with
negative entries of the other product. These entries then cancel in
the full product $\Pi_2=Q_0Q_1Q_3Q_2$, leaving $2|s_{01}-s_{32}|$
negative entries.  If the two integer intervals in
eq.~\eqref{eq:z2pairintervals} overlap, we can choose $s_{01}=s_{32}$,
so that all negative entries cancel in $\Pi_2$.  Otherwise, the
smallest value of $|s_{01}-s_{32}|$ is given by the gap between the
two intervals.  Thus, we find
\begin{align}
 \min|s_{01}-s_{32}|=\max\{0,L_{01}-U_{32},L_{32}-U_{01}\}=q.
 \label{eq:z2intervalgap}
\end{align}
To see the last equality in eq.~\eqref{eq:z2intervalgap},
we substitute the expressions for $L_{ab}$ and $U_{ab}$
in eq.~\eqref{eq:z2pairintervals}:
\begin{align}
 L_{01}-U_{32}
 &= |r_0-r_1|-\min(r_3+r_2,n-r_3-r_2)
 \nonumber\\
 &= \max\bigl\{
 2\max(r_0,r_1)-r_{\rm tot},
 r_{\rm tot}-2\min(r_0,r_1)-n
 \bigr\}.
 \label{eq:z2gapidentity}
\end{align}
The analogous expression for $L_{32}-U_{01}$ is
obtained by exchanging the two pairs of indices.
Taking the maximum of these two expressions and zero,
we obtain
\begin{align}
 \max\{0,2r_{\max}-r_{\rm tot},
 r_{\rm tot}-2r_{\min}-n\}=q,
\end{align}
as defined in eq.~\eqref{eq:z2fullq}.

We have thus constructed a diagonal product $\Pi_2$ with exactly $2q$
negative eigenvalues. By eq.~\eqref{eq:singlez2}, its squared distance
from the identity is $2q\pi^2$. Since the representatives lie in a
common maximal torus, the lower bound in eq.~\eqref{eq:z2loglower} and
the definition of $\delta_{G,T}$ give eq.~\eqref{eq:z2fulldistance}:
$\delta_{\SU(n)}^2=\delta_{\SU(n),T}^2=2q\pi^2$.  After reordering the
diagonal entries, we can take $K_*=\diag(I_q,-I_q,0_{n-2q})$, as in
eq.~\eqref{eq:z2fullK}.  The common Cartan construction in
section~\ref{sec:fieldsattaining} then gives a compatible background
with energy $qV_2$.  This establishes the absolute minimum for every
allowed choice of the four fixed-point conjugacy classes, including
the case $q=0$.

\paragraph{Sign patterns of a minimizing configuration.}
For $q>0$, we can construct a minimizing configuration in which all
components with nonzero magnetic flux share the same fixed-point sign
pattern, while each component with zero flux differs from this pattern
at exactly one fixed point. As we show below, this structure is common
to all absolute minima and is also useful in examining the fluctuation
spectrum.

Choose a sign pattern $\tilde p$ for which $\ell_{\tilde p}=2q>0$ in
eq.~\eqref{eq:z2oddfacet}.  We first show that such a pattern with
positive $\ell_{\tilde p}$ is unique.  Consider two distinct sign
patterns $\tilde p$ and $\tilde p'$ satisfying
$\prod_i \tilde p_i=\prod_i \tilde p'_i=-1$.  Since reversing a single
sign changes the product of the four signs, these two patterns must
differ at two or more fixed points.  At each fixed point where
$\tilde p_i\ne \tilde p'_i$, we have $a_i(\tilde p)+a_i(\tilde p')=n$.
Since all $a_i$ are nonnegative, we obtain
$\sum_i [a_i(\tilde p)+a_i(\tilde p')]\geq 2n$.  It follows that
\begin{align}
 \ell_{\tilde p}+\ell_{\tilde p'}
 =2n-\sum_i[a_i(\tilde p)+a_i(\tilde p')]
 \leq 0.  
\end{align}
Thus, there cannot be two distinct sign patterns with negative sign
products and positive $\ell_{\tilde p}$.

When all four fixed-point matrices are diagonal, their $a$-th diagonal
entries define a sign pattern for the $a$-th component of the
fundamental representation.  Suppose that we initially assign the same
sign pattern $\tilde p$ to all $n$ components.  To reproduce the
prescribed eigenvalue multiplicities at each fixed point $i$, we need
to reverse the sign at that point in $a_i(\tilde p)$ components.
Since $\sum_i a_i(\tilde p)=n-2q$, we can perform all these sign
reversals in distinct components.  As a result, $2q$ components retain
the original sign pattern $\tilde p$, while each of the remaining
$n-2q$ components differs from $\tilde p$ at exactly one fixed point.

Since the product of the four signs is $-1$ for the original pattern
$\tilde p$, reversing one sign changes the product to $+1$.  To satisfy
$\Pi_2=e^{-\pi iK_*}$, we therefore assign the signs and flux entries
as follows:
\begin{itemize}
 \item $q$ components have the sign pattern $\tilde p$ and flux entry $+1$;
 \item $q$ components have the same sign pattern $\tilde p$ and flux
 entry $-1$;
 \item for each fixed point $i$, $a_i(\tilde p)$ components have the
 signs of $\tilde p$ except for the sign at point $i$, which is reversed.
 All these components have zero flux.
\end{itemize}
The total number of components is $2q+\sum_i a_i(\tilde p)=n$.  At
point $i$, exactly $a_i(\tilde p)$ components have the sign opposite
to $\tilde p_i$, so the number of negative eigenvalues is $2r_i$, as
required. Furthermore, the product of the four signs is $-1$ for each
component with nonzero flux and $+1$ for every component with zero
flux. The diagonal matrices therefore satisfy $\Pi_2=e^{-\pi iK_*}$,
with $K_*$ as in eq.~\eqref{eq:z2fullK}. This is another explicit
realization of the absolute minimum using the common Cartan
construction.

\paragraph{Uniqueness of the magnetized vacuum.}
We now show that, for $q>0$, every absolute minimum has the sign and
flux structure constructed above.  Consider an arbitrary absolute
minimum in the normal form of section~\ref{sec:boundsaturation}.

Since the energy lower bound in eq.~\eqref{eq:z2loglower} is
saturated, we have $\norm{X}^2=2q\pi^2$.  The $-1$ eigenspace of $U$
must therefore have dimension exactly $2q$, and the eigenvalues of $X$
on this eigenspace must be either $+\pi$ or $-\pi$.  All the other
eigenvalues of $X$ must vanish.  The tracelessness of $X$ requires
equal multiplicities $q$ of $+\pi$ and $-\pi$.  All the other
eigenvalues of $U$ are $+1$.  For the unique sign pattern $\tilde p$
satisfying $\prod_i \tilde p_i=-1$ and $\ell_{\tilde p}=2q>0$,
eq.~\eqref{eq:z2intersections} implies
\begin{align}
 W_{\tilde p}=\ker(U+I),\qquad \dim W_{\tilde p}=2q.
\end{align}
On $W_{\tilde p}$, every $Q_i$ acts as $\tilde p_i I$.

Let $H=W_{\tilde p}^\perp$ be the orthogonal complement of
$W_{\tilde p}$.  Since the $Q_i$ are Hermitian and preserve
$W_{\tilde p}$, they also preserve $H$.  In the diagonal construction
above, the sign reversals at different fixed points were assigned to
distinct components. We now show that, in an arbitrary absolute
minimum, these sign reversals must occur on mutually orthogonal
subspaces of $H$.

To describe the signs
relative to the pattern $\tilde p$, we define the involutions
$S_i=\tilde p_iQ_i|_H$.  The eigenvalues $+1$ and $-1$ of $S_i$
correspond to the eigenvalues of $Q_i$ that agree with and are
opposite to $\tilde p_i$, respectively.  They satisfy
\begin{align}
S_0S_1S_3S_2
=\left(\prod_i \tilde p_i\right)U|_H
=-I_H,\qquad
 \dim\ker(S_i+I_H)=a_i(\tilde p).
\end{align}
Since $\dim H=\sum_i a_i(\tilde p)$, the same counting of
linear constraints as in eq.~\eqref{eq:z2intersections}
gives
\begin{align}
 \dim\left(\bigcap_{j\ne i}\ker(S_j-I_H)\right)
 \geq a_i(\tilde p).
\end{align}
Let us denote this intersection by $F_i = \cap_{j\ne i}\ker(S_j-I_H)$.
For any $v\in F_i$, we have $S_jv=v$ for all $j\ne i$.  Since the
ordered product of the four $S_j$ is $-I_H$, it follows that
$S_iv=-v$.  Thus,
\begin{align}
 F_i\subseteq\ker(S_i+I_H).
\end{align}
Comparing their dimensions, we obtain
\begin{align}
 a_i(\tilde p)\leq\dim F_i
 \leq\dim\ker(S_i+I_H)=a_i(\tilde p).
\end{align}
Both inequalities must therefore be saturated, giving
\begin{align}
 \bigcap_{j\ne i}\ker(S_j-I_H)=\ker(S_i+I_H).
 \label{eq:z2orthogonalblocks}
\end{align}

Let $H_i=\ker(S_i+I_H)$.  Equation~\eqref{eq:z2orthogonalblocks}
implies that every vector in $H_i$ is a common eigenvector of all four
$S_j$, with eigenvalue $-1$ for $j=i$ and $+1$ for $j\ne i$.  For
$i\ne j$, the subspaces $H_i$ and $H_j$ belong to the eigenspaces of
the Hermitian matrix $S_i$ with eigenvalues $-1$ and $+1$,
respectively.  They are therefore mutually orthogonal.  Furthermore,
since $\sum_i\dim H_i=\sum_i a_i(\tilde p)=\dim H$, we have
$H=\bigoplus_{i=0}^3 H_i$.  Choosing an orthonormal basis in each
$H_i$ therefore simultaneously diagonalizes all the $S_i$, and hence
all the $Q_i$, on $H$.

On $W_{\tilde p}$, all the $Q_i$ act as $\tilde p_i I$, so we can
choose an orthonormal eigenbasis of $X$ without changing their
diagonal form.  Combining these bases of $W_{\tilde p}$ and $H$, we
obtain a simultaneous diagonalization of $X$ and all the $Q_i$.  In
this basis, the flux matrix can be taken to be $K_*$ in
eq.~\eqref{eq:z2fullK}, and the sign patterns and their multiplicities
are precisely those constructed above.  By the gauge-equivalence
criterion in eq.~\eqref{eq.gteq_normal}, the magnetized vacuum is
therefore unique up to gauge equivalence.  The simultaneous
eigenspaces of $X$ and all the $Q_i$ have dimensions $q$, $q$, and
$a_i(\tilde p)$ $(i=0,1,2,3)$.  Thus, eq.~\eqref{eq:normalstabilizer}
gives the residual gauge group in eq.~\eqref{eq:z2magneticstabilizer}.

\paragraph{Absence of Nielsen--Olesen modes and absolute minimality.}
We now show that requiring the absence of NO modes in every charged
root sector forces the background to have precisely the flux entries
and fixed-point sign patterns of an absolute minimum.  For a common
Cartan background $\bar A_K$, write the diagonal entries of $K$ as
$k_a$ ($a=1,\ldots,n$). Consider two fundamental components $a,b$, and
let $h$ denote the number of fixed points at which their signs
differ. For the charged root pair with $M=|k_a-k_b|>0$, the local root
exponent $s_i$ is one at these $h$ points and zero at the remaining
$4-h$ points.  The counting formula in eq.~\eqref{eq:localNO} reduces
to
\begin{align}
 \mathcal N_{{\rm NO},ab}
 =1+\frac{M-(4-h)}{2}=\frac{M+h-2}{2}.
 \label{eq:z2NOhamming}
\end{align}
Pairs with $M=0$ have no NO modes and are not included in this
formula.

In the positive-energy configuration constructed above, components
with opposite nonzero flux entries have the same sign pattern, so that
$(M,h)=(2,0)$. A component with nonzero flux and a component with zero
flux have different signs at just one fixed point, so that
$(M,h)=(1,1)$. Thus, the counting formula directly confirms the
absence of NO modes at this minimum.

Conversely, suppose that the background $\bar A_K$ has no NO modes.
For every pair of components with distinct flux entries,
eq.~\eqref{eq:z2NOhamming} requires $M+h=2$.  In particular, any two
flux entries can differ by at most two.  For a nonzero $K$, since the
entries $k_a$ are integers and their sum vanishes, we have
\begin{align}
 k_{\max}\geq 1,\qquad k_{\min}\leq -1,
 \qquad k_{\max}-k_{\min}\leq 2,
\end{align}
where $k_{\max}$ and $k_{\min}$ denote the largest and smallest
entries of $K$, respectively.  These conditions require $k_{\max}=1$
and $k_{\min}=-1$.  Thus, the entries of $K$ can only be $+1$, $-1$,
or $0$, with equal numbers $q'$ of positive and negative entries due
to the tracelessness of $K$.

For any pair of components with flux entries $+1$ and $-1$, we have
$M=2$, and hence $h=0$. Thus, all $2q'$ components with nonzero flux
have a common sign pattern $\tilde p$. By
eq.~\eqref{eq:z2fixedproduct}, the product of its four signs is
$-1$. For each component with zero flux, comparison with a component
with nonzero flux gives $M=1$ and hence $h=1$.  Every zero-flux
component therefore differs from $\tilde p$ at exactly one fixed
point. We have thus recovered the sign structure of the minimizing
configuration constructed above. It remains to show that the number of
components with nonzero flux is also fixed by the prescribed
eigenvalue multiplicities.  As $a_i(\tilde p)$ counts the components
with signs opposite to $\tilde p_i$ at point $i$, we obtain
\begin{align}
 \sum_i a_i(\tilde p)=n-2q',\qquad \ell_{\tilde p}=2q'>0.
\end{align}
By eq.~\eqref{eq:z2oddfacet} and the uniqueness of the pattern
with positive $\ell_{\tilde p}$, we have $q'=q$. The energy of the
background is therefore $qV_2=V_{\min}$. If $K=0$, the background
is flat and already attains the absolute minimum.

The reverse implication follows because an absolute minimum cannot
have a physical fluctuation mode with negative mass squared.
Together, these results establish eq.~\eqref{eq:z2modecriterion}
for the common Cartan backgrounds on $T^2/\ZZ_2$.

\subsection{Shortest coweights and the global form of the residual group}
\label{app:centralexamples}

In this appendix, we explain how to determine the flux matrices,
minimum energies, and residual gauge groups in
table~\ref{tab:centralminima} in
section~\ref{sec:centralminima}. Throughout the discussion of the
table, $G$ is a compact simply connected simple ADE group.\footnote{
  Although we restrict our explicit analysis to ADE groups, the
  shortest-logarithm construction is not restricted to simply laced
  groups.  The analysis can be extended analogously to types $B_n$ and
  $C_n$, with appropriate root-length normalizations, while $F_4$ and
  $G_2$ have trivial centers.}  We use the invariant inner product for
which every root and coroot has squared length two, identifying the
Cartan subalgebra with its dual by this inner product.  For standard
facts about root systems, compact Lie groups, and the data for
individual simple Lie algebras, see
refs.~\cite{FuchsSchweigert1997,Knapp2002LieGroups,Yamatsu:2015}.

\paragraph{Central elements and shortest logarithms.}
Let $r$ be the rank of $G$, and choose simple roots $\alpha_i$ and
simple coroots $\alpha_i^\vee$ ($i=1,\ldots,r$). In the Hermitian
Cartan subalgebra $\mathfrak t_H$, the coroot and coweight lattices
are defined by
\begin{align}
 \Lambda_{\rm cr}&=\bigoplus_{i=1}^r\ZZ\alpha_i^\vee,
 &
 \Lambda_{\rm cw}&=\{x\in\mathfrak t_H:\alpha(x)\in\ZZ
                         \text{ for every root }\alpha\}.
 \label{eq:centrallattices}
\end{align}
As recalled in eq.~\eqref{eq:cocharacter}, for simply connected $G$,
the coroot lattice is the kernel of the map $x\to\exp(2\pi i x)$,
namely $\Lambda_{\rm cr}=\{x\in\mathfrak t_H:e^{2\pi i x}=I\}$.  The
fundamental coweights $\omega_j^\vee$ are defined by
$\alpha_i(\omega_j^\vee)=\delta_{ij}$ and form a $\ZZ$-basis of
$\Lambda_{\rm cw}$, namely
$\Lambda_{\rm cw}=\bigoplus_{i=1}^r\ZZ\omega_i^\vee$.  The adjoint
action of $\exp(-2\pi i x)$ on a root space is given by multiplication
by $\exp(-2\pi i\alpha(x))$, while its action on the Cartan subalgebra
is trivial.  Hence the adjoint action on the Lie algebra of $G$ is the
identity precisely when $x\in\Lambda_{\rm cw}$. Since $G$ is
connected, $\exp(-2\pi i x)$ belongs to the center of $G$ if and only
if $x\in\Lambda_{\rm cw}$.  This gives the relation in
eq.~\eqref{eq:centerlattice}.

For a prescribed central product $\Pi_N=\exp(-2\pi i\mu)$ in
eq.~\eqref{eq:adepiNdef}, every Hermitian logarithm of $\Pi_N$ is
conjugate to $-2\pi(\mu+\lambda)$ for some
$\lambda\in\Lambda_{\rm cr}$, as follows from
appendix~\ref{app:logs}. Thus the minimization in
eq.~\eqref{eq:centralcoweightminimum} amounts to finding a shortest
vector in the coset $\mu+\Lambda_{\rm cr}$. In a simply laced root
system the coroot lattice is even: $\norm{\lambda}^2\in2\ZZ$.
Moreover, $(\mu,\lambda)\in\ZZ$ for every coweight $\mu$ and
coroot-lattice vector $\lambda$. Consequently,
\begin{align}
 \norm{\mu+\lambda}^2-\norm{\mu}^2
 &=2(\mu,\lambda)+\norm{\lambda}^2\in2\ZZ.
 \label{eq:centralcosetcheck}
\end{align}
In particular, a representative with $0<\norm{\mu}^2<2$ is shortest
in its coset. We will use this test for $E_6$ and $E_7$ below.

\paragraph{Minuscule coweights and the neutral root system.}
A nonzero coweight $\mu$ is called minuscule if $\alpha(\mu)\in\{0,\pm1\}$
for every root $\alpha$. We can see why minuscule coweights arise in
our minimization as follows. Suppose $\mu$ is a shortest vector in
its coset. For any root $\alpha$, the vectors $\mu\pm\alpha^\vee$
belong to the same coset. With our normalization,
\begin{align}
 \norm{\mu\pm\alpha^\vee}^2-\norm{\mu}^2
 =2\pm2\alpha(\mu)\geq0.
 \label{eq:centralrootbound}
\end{align}
Since $\alpha(\mu)$ is an integer, this implies that
$\alpha(\mu)\in\{0,\pm1\}$ and a nonzero shortest representative is
necessarily minuscule. The Weyl group acts trivially on
$\Lambda_{\rm cw}/\Lambda_{\rm cr}$: a simple reflection changes a
coweight by an integer multiple of the corresponding coroot. Hence we
can choose a shortest representative in the closed dominant Weyl
chamber, where $\alpha_i(\mu)\geq0$ for all $i$.

Let $\theta=\sum_i a_i\alpha_i$ be the highest root. For a simple root
system, each $a_i$ is positive, and every positive root
$\alpha=\sum_i n_i\alpha_i$ satisfies $0\leq n_i\leq a_i$.
We write the dominant shortest representative as
$\mu=\sum_i c_i\omega_i^\vee$ with
$c_i=\alpha_i(\mu)\in\ZZ_{\geq0}$.  Since $\mu$ is minuscule and
$\theta$ is a root, we obtain
\begin{align}
  \theta(\mu)=\sum_i a_i c_i\leq1.
  \label{eq:thetamu}
\end{align}
Since $\mu$ is nonzero and all $a_i$ are positive,
eq.~\eqref{eq:thetamu} requires $c_j=1$ for a single node $j$ with
$a_j=1$, and $c_i=0$ for all $i\neq j$.  Thus, the dominant shortest
representative must be a fundamental coweight $\omega_j^\vee$.
Conversely, a fundamental coweight associated with such a node of the
Dynkin diagram is minuscule, since $\alpha(\omega_j^\vee)=n_j$ for a
positive root. The explicit shortest representatives needed in the
table are verified below and, for $\SU(n)$, in
section~\ref{sec:centralminima}.

For $\mu=\omega_j^\vee$, a root is neutral under the magnetic field if
and only if its expansion in simple roots has zero coefficient at node
$j$. The neutral roots therefore form the root system obtained by
deleting node $j$ from the Dynkin diagram. Denote the associated
compact semisimple Lie algebra by $\mathfrak s$.  The flux matrix is
given by $K_*=N\mu$ as in eq.~\eqref{eq:centralcoweightminimum}.  All
Cartan generators commute with $K_*$, and the deleted node accounts
for one additional Abelian direction. Thus
\begin{align}
 \mathfrak g_{\rm stab}&=\mathfrak s\oplus\mathfrak u(1),
 &\alpha(K_*)&\in\{0,\pm N\}.
 \label{eq:centralneutralalgebra}
\end{align}
In particular, every charged root has charge of magnitude $N$.

\paragraph{Global form of the residual group.}
We now determine the group, rather than only its Lie algebra.
For a recent systematic discussion of how the global form
of the residual gauge group is determined by its embedding
in the original gauge group, see ref.~\cite{Go:2026uwe}.

Let
$H=C_G(K_*)$ and let $S$ be the simply connected compact semisimple
group with Lie algebra $\mathfrak s$. The group $H$ is connected
because it is the centralizer of the torus given by the closure of
$\{\exp(itK_*):t\in\mathbb R\}$, as in
section~\ref{sec:vacuumcriteria}. It contains a maximal torus of $G$.
The coroot lattice of $S$ is
\begin{align}
  \Lambda_S
  &=\bigoplus_{i\ne j}\ZZ\alpha_i^\vee
    =\Lambda_{\rm cr}\cap
\mathfrak t_S, \qquad 
\mathfrak t_S\equiv  \operatorname{span}_{\mathbb R}
 \{\alpha_i^\vee:i\neq j\}.
\end{align}
Here we have used eq.~\eqref{eq:centrallattices}, and $\mathfrak t_S$
is the Cartan subalgebra of $S$.

Both $S$ and $G$ are simply connected, so their exponential kernels
are given by their respective coroot lattices.  The above relation
ensures that these kernels agree when the exponential maps are
restricted to the Cartan subalgebra of $S$.  Consequently, the
homomorphism from $S$ to $G$ induced by the inclusion of Lie algebras
is injective on a maximal torus of $S$, whose Lie algebra is $\mathfrak t_S$.  Indeed, if an element of this
torus, say $e^{2\pi i x}$ with $x\in\mathfrak t_S$, is mapped to the identity of $G$,
$x$ belongs to $\Lambda_S$, so the element is already the identity of
$S$.  Since every element of $S$ is conjugate to an element of that
torus, any element mapped to the identity of $G$ must be the identity
of $S$. Thus the homomorphism is injective on the whole group $S$, and
we regard $S$ as a subgroup of $H$.

Let $L$ be the primitive generator in the direction of $K_*$ in
$\Lambda_{\rm cr}$, written as
\begin{align}
 L=\sum_{i=1}^r \ell_i\alpha_i^\vee,
 \qquad \gcd(\ell_1,\ldots,\ell_r)=1.
\end{align}
Here primitive means that no shorter nonzero vector on the same line
belongs to the lattice. The circle
$\U(1)_L=\{\exp(itL):t\in\mathbb R\}$ is parametrized by $t$ modulo
$2\pi$.  Since $L$ is proportional to $K_*=N\omega_j^\vee$, it is
orthogonal to $\mathfrak t_S$. Hence $\ell_j\neq0$.  Otherwise, $L$
would belong to $\mathfrak t_S$ and hence would have to vanish.

We now determine how the two subgroups $S$ and $\U(1)_L$ combine to
form $H$. Since they commute, we can define the multiplication map
$f:S\times\U(1)_L\to H$, $f(s,u)=su$.  This map is surjective since it
induces an isomorphism of Lie algebras and $H$ is connected. Thus, to
determine the global form of $H$, we need to identify the kernel of
$f$.

The kernel is finite and contained in the center of the product group,
and hence lies in a maximal torus.  We can therefore determine the
kernel by comparing the periodicities of the exponential maps for
$S\times\U(1)_L$ and $H$.  Under the identification of their Cartan
subalgebras by the differential of $f$, the exponential kernels on the
two sides are $\Lambda_S+\ZZ L$ and $\Lambda_{\rm cr}$,
respectively. An element of $\ker f$ is thus represented by a vector
in $\Lambda_{\rm cr}$, with two such vectors representing the same
element if they differ by a vector in $\Lambda_S+\ZZ L$.

To evaluate the resulting quotient of lattices, we first quotient by
$\Lambda_S$, which leaves only the integer coefficient of
$\alpha_j^\vee$:
$\Lambda_{\rm cr}/\Lambda_S\simeq \ZZ \alpha_j^\vee\simeq \ZZ $.
Since $L$ has coefficient $\ell_j$ at this node, further quotienting
by $\ZZ L$ amounts to identifying this integer modulo $\ell_j$.  We
thus obtain
\begin{align}
 \ker f\simeq
 \frac{\Lambda_{\rm cr}}{\Lambda_S+\ZZ L}
 \simeq\frac{\ZZ}{\ell_j\ZZ}\simeq\ZZ_{|\ell_j|},
\qquad
 H\simeq\frac{S\times \U(1)}{\ZZ_{|\ell_j|}}.
 \label{eq:centralglobalgroup}
\end{align}

By the definition of the multiplication map $f$, an element
$(s,u)\in S\times \U(1)_L$ belongs to $\ker f$ if and only if
$s=u^{-1}$.  Thus,
\begin{align}
 \ker f
 =\{(u^{-1},u):u\in S\cap \U(1)_L\}
  \simeq S\cap \U(1)_L.
  \label{eq:centralintersection}
\end{align}
Thus, $S\cap \U(1)_L\simeq \ZZ_{|\ell_j|}$ has $|\ell_j|$ elements. 
We now identify a generator of this intersection.  More explicitly,
choose the sign of $L$ so that $\ell_j>0$ and write
$L=\ell_j\alpha_j^\vee+v$ with $v\in\Lambda_S$. Then
\begin{align}
 z=\exp\left(\frac{2\pi i v}{\ell_j}\right)
  =\exp\left(\frac{2\pi i L}{\ell_j}\right)
  \in S\cap \U(1)_L
 \subseteq Z(S).
 \label{eq:centralquotientgenerator}
\end{align}
The first expression shows that $z\in S$ as
$v/\ell_j\in\mathfrak t_S$, while the second shows that
$z\in\U(1)_L$. Since $S$ and $\U(1)_L$ commute, $z$ belongs to $Z(S)$.
Since $L$ is primitive, $z$ has order $\ell_j$ and therefore generates
this intersection.  In the product $S\times \U(1)$ the kernel is
generated by $(z^{-1},e^{2\pi i/\ell_j})$, where the second factor is
parametrized by $e^{it}\to\exp(itL)$.  This specifies the finite
quotient, including its embedding, in terms of the coroot coefficients
of $L$.

For the magnetized vacua considered here, we can take $L=K_*$.
To see this, recall that $K_*=N\mu=N\omega_j^\vee$ with
$\mu\notin\Lambda_{\rm cr}$.  Suppose that $K_*=kL'$ for an integer
$k>1$ and $L'\in\Lambda_{\rm cr}$.  Applying the simple root
$\alpha_j$ to both sides gives $N=k\alpha_j(L')$.  Since
$\alpha_j(L')$ is an integer, $k$ must divide $N$.  As $N=2,3$ are
prime, this implies $k=N$ and hence $L'=\mu$, contradicting
$\mu\notin\Lambda_{\rm cr}$.  Thus $K_*$ is primitive, and we can
directly use its coefficients in the simple coroot basis to determine
the global form of the residual group.

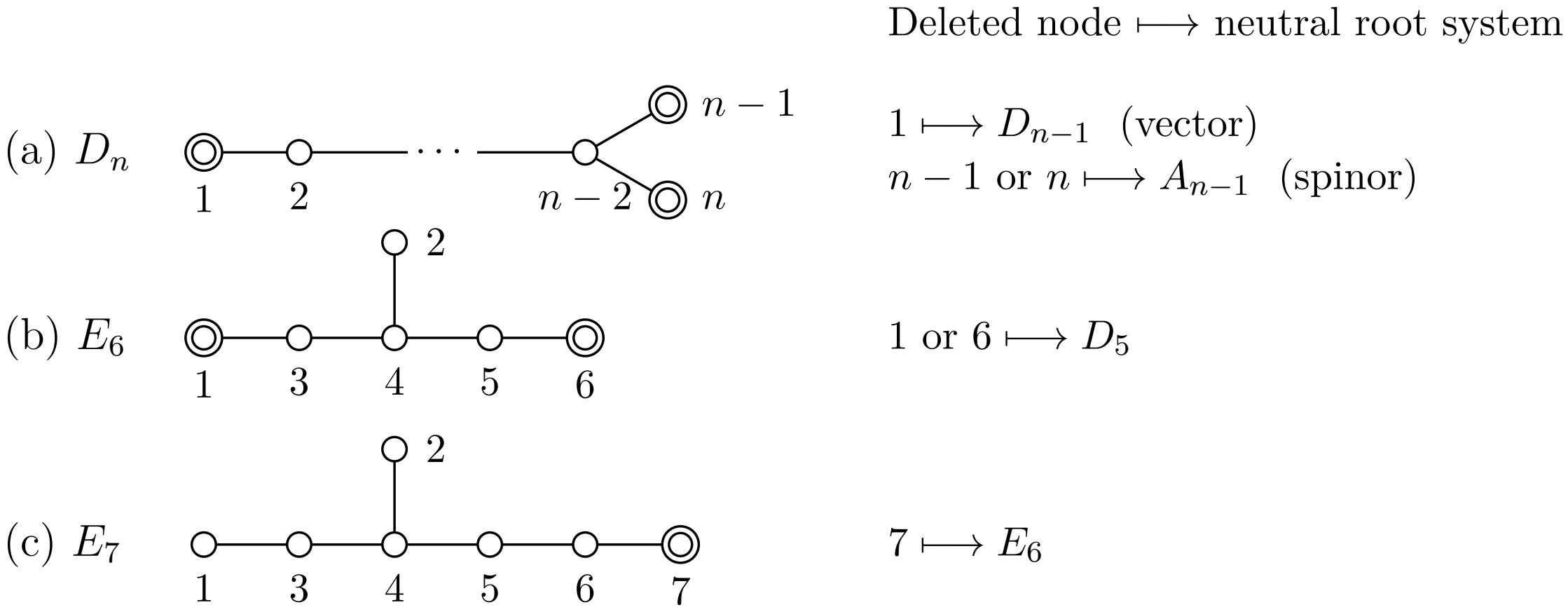
\begin{figure}[tbp]
    \centering
\begin{tikzpicture}[
  x=1cm,y=1cm,
  draw=black,text=black,font=\small,
  bond/.style={line width=.65pt},
  root/.style={circle,draw=black,fill=white,
               line width=.65pt,inner sep=0pt,
               outer sep=0pt,minimum size=6.5pt},
  minuscule/.style={root,double=white,double distance=1.15pt,
                    minimum size=8pt},
  panel/.style={anchor=west,inner sep=0pt,font=\normalsize},
  key/.style={anchor=west,inner sep=0pt},
  label distance=1pt
]
  \node[key] at (8.35,1.2)
    {Deleted node $\longmapsto$ neutral root system};

  \begin{scope}
    \node[panel] at (0,0) {(a) $D_n$};
    \coordinate (d1) at (1.90,0);
    \coordinate (d2) at (2.80,0);
    \coordinate (dfork) at (5.50,0);
    \coordinate (dminus) at (6.2794,.45);
    \coordinate (dplus)  at (6.2794,-.45);
    \draw[bond] (d1)--(d2)--(dfork)--(dminus)
                (dfork)--(dplus);
    \node[fill=white,inner xsep=2pt,inner ysep=0pt]
      at (4.15,0) {$\cdots$};
    \node[minuscule,label=below:$1$] at (d1) {};
    \node[root,label=below:$2$] at (d2) {};
    \node[root,label=below:$n-2$] at (dfork) {};
    \node[minuscule,label=right:$n-1$] at (dminus) {};
    \node[minuscule,label=right:$n$] at (dplus) {};
    \node[key] at (8.35,.25)
      {$1\longmapsto D_{n-1}$ \ (vector)};
    \node[key] at (8.35,-.25)
      {$n-1$ or $n\longmapsto A_{n-1}$ \ (spinor)};
  \end{scope}

  \begin{scope}[yshift=-1.75cm]
    \node[panel] at (0,0) {(b) $E_6$};
    \foreach \j/\xx in {1/1.90,3/2.80,4/3.70,5/4.60,6/5.50}
      \coordinate (e\j) at (\xx,0);
    \coordinate (e2) at (3.70,.90);
    \draw[bond] (e1)--(e3)--(e4)--(e5)--(e6) (e4)--(e2);
    \foreach \j in {3,4,5}
      \node[root,label=below:$\j$] at (e\j) {};
    \foreach \j in {1,6}
      \node[minuscule,label=below:$\j$] at (e\j) {};
    \node[root,label=right:$2$] at (e2) {};
    \node[key] at (8.35,0) {$1$ or $6\longmapsto D_5$};
  \end{scope}

  \begin{scope}[yshift=-3.70cm]
    \node[panel] at (0,0) {(c) $E_7$};
    \foreach \j/\xx in {1/1.90,3/2.80,4/3.70,5/4.60,
                         6/5.50,7/6.40}
      \coordinate (f\j) at (\xx,0);
    \coordinate (f2) at (3.70,.90);
    \draw[bond] (f1)--(f3)--(f4)--(f5)--(f6)--(f7) (f4)--(f2);
    \foreach \j in {1,3,4,5,6}
      \node[root,label=below:$\j$] at (f\j) {};
    \node[minuscule,label=below:$7$] at (f7) {};
    \node[root,label=right:$2$] at (f2) {};
    \node[key] at (8.35,0) {$7\longmapsto E_6$};
  \end{scope}
\end{tikzpicture}
\caption{Dynkin diagrams of $D_n$, $E_6$, and $E_7$.
Double circles indicate the nodes corresponding to
minuscule fundamental coweights. Deleting one of
these nodes gives the neutral root system of the
semisimple part of the residual gauge group.
For $D_4$, nodes $2$ and $n-2$ coincide.}
\label{fig:centralDynkin}
\end{figure}

Figure~\ref{fig:centralDynkin} shows the Dynkin diagrams and the
numbering of the simple roots used in the following discussion.

\paragraph{The \texorpdfstring{$D_n$}{Dn} series.}
For $G=\operatorname{Spin}(2n)$, $n\geq4$, let $e_1,\ldots,e_n$ be an
orthonormal basis of the real Cartan space. Identifying weights with
vectors in this space via the inner product, the weights of the
$2n$-dimensional vector representation are $\pm e_i$.  Since the
adjoint representation is the antisymmetric tensor product of two
vector representations, the roots are $\pm e_i\pm e_j$ for $i<j$.

We choose the simple coroots
\begin{align}
 \alpha_i^\vee&=e_i-e_{i+1}\quad(i=1,\ldots,n-1),
 &\alpha_n^\vee&=e_{n-1}+e_n.
\end{align}
To determine the central elements, we need only one representative of
each coset of $\Lambda_{\rm cr}$ in $\Lambda_{\rm cw}$, rather than
all fundamental coweights.  The coroot lattice and representatives of
the three nontrivial cosets besides 0 are given by
\begin{align}
 \Lambda_{\rm cr}&=\{\sum_ik_ie_i: (k_1,\ldots,k_n)\in\ZZ^n,~~
                       \textstyle\sum_i k_i\in2\ZZ\},\nonumber\\
  \mu_{\rm v}&=e_1,\qquad 
 \mu_\pm=\frac12(e_1+\cdots+e_{n-1}\pm e_n).
 \label{eq:centralDweights}
\end{align}

We first classify the central elements of $G$ by determining the
cosets of $\Lambda_{\rm cr}$ in $\Lambda_{\rm cw}$, as in
eq.~\eqref{eq:centerlattice}.  For $x=\sum_i x_i e_i$, the coweight
condition requires $x_i\pm x_j\in\ZZ$ for all $i<j$. It follows that
either all coordinates are integers or half-integers.  Integer vectors
with even coordinate sum belong to $\Lambda_{\rm cr}$, while those
with odd coordinate sum belong to $\mu_{\rm v}+\Lambda_{\rm cr}$.
Similarly, the half-integer vectors fall into two cosets, represented
by $\mu_+$ and $\mu_-$, since their differences are integer vectors
and $\mu_+-\mu_-=e_n\notin\Lambda_{\rm cr}$.  Thus the four cosets are
represented by $0$, $\mu_{\rm v}$, $\mu_+$, and $\mu_-$.

The three nontrivial representatives in eq.~\eqref{eq:centralDweights}
are the fundamental coweights $\mu_{\rm v}=\omega_1^\vee$,
$\mu_-=\omega_{n-1}^\vee$, and $\mu_+=\omega_n^\vee$.  The highest
root of $D_n$ is
$ \theta=\alpha_1+2\sum_{i=2}^{n-2}\alpha_i +\alpha_{n-1}+\alpha_n$.
The coefficients at nodes 1, $n-1$, and $n$ are one.  Thus the three
fundamental coweights are minuscule and are candidates for the
shortest representatives in the dominant Weyl chamber.  Under the
identification of weights and coweights for the simply laced root
system, $\mu_{\rm v}$ is the highest weight of the $2n$-dimensional
vector representation, while $\mu_\pm$ are the highest weights of the
two chiral spinor representations, each of dimension $2^{n-1}$.  We
therefore refer to their cosets as the vector and spinor classes,
respectively.

We next determine which central elements can occur as $\Pi_N$. The
condition $N\mu\in\Lambda_{\rm cr}$ in eq.~\eqref{eq:adepiNdef}
requires the order of the corresponding central element to divide $N$.
The vector class has order two: $2\mu_{\rm v}\in \Lambda_{\rm cr}$.
Since $\mu_\pm$ have half-integer coordinates, $2\mu_\pm$ belong to
$\Lambda_{\rm cr}$ if and only if $n$ is even, while $4\mu_\pm$ always
belong to $\Lambda_{\rm cr}$.  Thus, each spinor class has order two
for even $n$ and order four for odd $n$. Therefore, the vector class
is always allowed for $N=2$, while the spinor classes are allowed for
$N=2$ only when $n$ is even. None of these nontrivial classes is
allowed for $N=3$.

We now verify that the representatives in
eq.~\eqref{eq:centralDweights} are shortest in their respective
cosets.  The coset of $e_1$ consists of integer vectors with odd
coordinate sum, so its minimum squared norm is one. In either spinor
coset, every coordinate has absolute value at least $1/2$, and hence
the squared norm is at least $n/4$, attained by $\mu_\pm$ themselves.
Using eq.~\eqref{eq:centralcoweightminimum}, we obtain
\begin{align}
 K_*&=2e_1,       &V_{\min}&=2V_2
                 &&\text{(vector class)},\nonumber\\
 K_*&=2\mu_\pm,  &V_{\min}&=\frac n2 V_2
                 &&\text{(spinor classes, even $n$)}.
 \label{eq:centralDminima}
\end{align}
The center element of the vector class is the nonidentity kernel
element of the double covering $\mathrm{Spin}(2n)\to\mathrm{SO}(2n)$.

For the vector class, $K_*=2\omega_1^\vee$, so deleting node 1 leaves
the root system $D_{n-1}$.  For the spinor classes,
$K_*=2\omega_{n-1}^\vee$ or $2\omega_n^\vee$, so deleting either node
$n-1$ or $n$ leaves $A_{n-1}$.  To determine the finite quotients, we
use $L=K_*$ and read off the coefficient of the deleted node in the
simple coroot expansion of $K_*$:
\begin{align}
 2e_1&=2\sum_{i=1}^{n-2}\alpha_i^\vee
                +\alpha_{n-1}^\vee+\alpha_n^\vee,\qquad 
 2\mu_+=\sum_{i=1}^{n-2}i\alpha_i^\vee
         +\frac{n-2}{2}\alpha_{n-1}^\vee
         +\frac n2\alpha_n^\vee.
 \label{eq:centralDcoroots}
\end{align}
The expansion for $2\mu_-$ follows by interchanging the two spinor
nodes.  The coefficients of the deleted nodes are $2$ and $n/2$,
respectively. Equation~\eqref{eq:centralglobalgroup} therefore gives
\begin{align}
 C_G(2e_1)&\simeq
 \frac{\mathrm{Spin}(2n-2)\times \U(1)}{\ZZ_2},\qquad
 C_G(2\mu_\pm)\simeq
 \frac{\SU(n)\times \U(1)}{\ZZ_{n/2}}
 \quad (n\text{ even}).
 \label{eq:centralDgroups}
\end{align}
For $G=\mathrm{Spin}(10)$, only the vector class is allowed for a
magnetized vacuum on $T^2/\ZZ_2$, giving the residual gauge group
$(\mathrm{Spin}(8)\times\U(1))/\ZZ_2$.

\paragraph{The exceptional groups
\texorpdfstring{$E_6$}{E6} and
\texorpdfstring{$E_7$}{E7}.}
For these groups, we follow the same procedure as for
the $D_n$ series, using the Cartan matrix to express
the fundamental coweights in the simple coroot basis.

We first recall how the coroot coefficients of a fundamental
coweight can be computed. Define the Cartan matrix by
$A_{ik}=\alpha_i(\alpha_k^\vee)$. Writing
$\omega_j^\vee=\sum_k b_k^{(j)}\alpha_k^\vee$, the defining
condition $\alpha_i(\omega_j^\vee)=\delta_{ij}$ gives
$\sum_k A_{ik}b_k^{(j)}=\delta_{ij}$.
We therefore obtain
\begin{align}
 b_k^{(j)}=(A^{-1})_{kj},\qquad
 \norm{\omega_j^\vee}^2=(A^{-1})_{jj}.
 \label{eq:centralinverseCartan}
\end{align}
The norm formula follows from the simply laced normalization that we
have adopted, for which
$(\alpha_k^\vee,\omega_j^\vee) =\alpha_k(\omega_j^\vee)=\delta_{kj}$.

We next identify the candidates for the shortest representatives using
the coefficients of the highest roots.  For $E_6$, as in
figure~\ref{fig:centralDynkin}, use the Dynkin chain
$1$--$3$--$4$--$5$--$6$, with node $2$ attached to $4$. For $E_7$
append node $7$ to $6$.  With these numberings, the highest roots are
given by
\begin{align}
 \theta_{E_6}
 &=\alpha_1+2\alpha_2+2\alpha_3+3\alpha_4
   +2\alpha_5+\alpha_6,\\
 \theta_{E_7}
 &=2\alpha_1+2\alpha_2+3\alpha_3+4\alpha_4
   +3\alpha_5+2\alpha_6+\alpha_7.
\end{align}
The nodes with coefficient one in the highest root are nodes 1 and 6
for $E_6$, and node 7 for $E_7$.  The corresponding fundamental
coweights are minuscule.  We take $\mu_6=\omega_1^\vee$ of $E_6$ and
$\mu_7=\omega_7^\vee$ of $E_7$.  Using
eq.~\eqref{eq:centralinverseCartan}, the coefficients in the simple
coroot basis and the squared norms are obtained as
\begin{align}
 \mu_6=\omega_1^\vee,\qquad (3b_k^{(1)})_{k=1}^6
 &= (4,3,5,6,4,2),
 &\norm{\mu_6}^2&=4/3,\nonumber\\
 \mu_7=\omega_7^\vee,\qquad (2b_k^{(7)})_{k=1}^7
 &= (2,3,4,6,5,4,3),
 &\norm{\mu_7}^2&=3/2.
 \label{eq:centralexceptional}
\end{align}
For instance, for $E_6$, we have
\begin{align}
 \begin{pmatrix}
  2&0&-1&0&0&0\\
  0&2&0&-1&0&0\\
  -1&0&2&-1&0&0\\
  0&-1&-1&2&-1&0\\
  0&0&0&-1&2&-1\\
  0&0&0&0&-1&2
 \end{pmatrix}
 \begin{pmatrix}
  4\\3\\5\\6\\4\\2
 \end{pmatrix}
 =
 3\begin{pmatrix}
  1\\0\\0\\0\\0\\0
 \end{pmatrix}.
\end{align}
The corresponding product for $E_7$ gives twice the seventh unit
vector.

We can now classify the central elements from the cosets of
$\Lambda_{\rm cr}$ in $\Lambda_{\rm cw}$.  Since the Cartan matrix
relates the simple coroot basis to the fundamental coweight basis, its
determinant gives the number of elements of
$\Lambda_{\rm cw}/\Lambda_{\rm cr}$.  The determinants of the Cartan
matrices of $E_6$ and $E_7$ are three and two, respectively, so their
centers are $\ZZ_3$ and $\ZZ_2$, respectively.

From the coefficients in eq.~\eqref{eq:centralexceptional}, we see
that $\mu_6$ and $\mu_7$ do not belong to the coroot lattice, whereas
$3\mu_6$ and $2\mu_7$ do.  Thus their classes have orders three and
two, respectively.  The two nontrivial classes of $E_6$ are
represented by $\mu_6$ and $-\mu_6$. Equivalently, the latter can be
represented by $\omega_6^\vee$, since
$\omega_1^\vee+\omega_6^\vee\in\Lambda_{\rm cr}$.  The nontrivial
class of $E_7$ is represented by $\mu_7$.

To verify that these representatives are shortest in their respective
cosets, we use the criterion following
eq.~\eqref{eq:centralcosetcheck}.  Since both $\norm{\mu_6}^2=4/3$ and
$\norm{\mu_7}^2=3/2$ are smaller than two, their minimality follows
immediately.

We next determine the allowed magnetized vacua.  The condition
$N\mu\in\Lambda_{\rm cr}$ in eq.~\eqref{eq:adepiNdef} allows
nontrivial central products for $E_6$ at $N=3$ and for $E_7$ at $N=2$.
Using eq.~\eqref{eq:centralcoweightminimum}, we obtain the flux
matrices and minimum energies
\begin{align}
 E_6:\quad K_*=3\mu_6,\quad V_{\min}=6V_3,\qquad
 E_7:\quad K_*=2\mu_7,\quad V_{\min}=3V_2.
\end{align}
For $E_6$, the other nontrivial central product is realized
by reversing the sign of $K_*$, without changing the
minimum energy or the residual gauge group.

Finally, we determine the residual gauge groups.  Deleting node 1 of
$E_6$ gives the root system $D_5$, while deleting node 7 of $E_7$
gives $E_6$.  In both cases, one additional Abelian direction remains.
To determine the global form of the residual groups, we use $L=K_*$
and read off the coroot coefficients at the deleted nodes in
eq.~\eqref{eq:centralexceptional}.  These coefficients are four and
three, respectively.  Equation~\eqref{eq:centralglobalgroup} therefore
gives
\begin{align}
 C_{E_6}(3\mu_6)\simeq
 \frac{\mathrm{Spin}(10)\times \U(1)_\psi}{\ZZ_4},
 \qquad
 C_{E_7}(2\mu_7)\simeq
 \frac{E_6\times \U(1)}{\ZZ_3}.
\end{align}

For the $E_6$ choice in eq.~\eqref{eq:centralexceptional}, we use
$K_*$ as the generator of $\U(1)_\psi$, where the subscript $\psi$
follows the conventional notation in $E_6$ grand unified models.  We
can check the normalization of this generator using the $\mathbf{27}$
representation of $E_6$.  In the $\mathbf{27}$ with highest weight
$\omega_1$ (defined by $\omega_1(\alpha_i^\vee)=\delta_{1i}$), the
highest-weight state is a singlet of the neutral $D_5$ algebra and has
charge $\omega_1(K_*)=4$.  The standard branching in this convention
is
$\mathbf{27}=\mathbf{16}_{+1}\oplus\mathbf{10}_{-2}
\oplus\mathbf{1}_{+4}$, with the subscripts
indicating the $\U(1)_\psi$ charges.  We thus obtain
\begin{align}
 \operatorname{Tr}_{\mathbf{27}}K_*^2
 &=16+40+16=72,
 &\norm{K_*}^2&=12.
\end{align}
Since the invariant bilinear form on a simple Lie algebra
is unique up to normalization, the trace in the $\mathbf{27}$
is six times the invariant form used here.

The center of $E_8$ is trivial, so it has no nonidentity
central product. Together with the $\SU(n)$ result of
section~\ref{sec:centralminima}, the above results account
for all entries of table~\ref{tab:centralminima}.

\subsection{Unavoidable rank reduction in an
\texorpdfstring{$\SU(4)$}{SU(4)} bundle on
\texorpdfstring{$T^2/\ZZ_3$}{T2/Z3}}
\label{app:su4gap}

In this subsection, we derive the minimum energies given in
section~\ref{sec:su2z3} for the $\SU(4)$ bundle on $T^2/\ZZ_3$ with
the fixed-point spectra in eq.~\eqref{eq:su4classes}. We also
determine the constant data of all absolute minima and show that the
vacuum is unique up to gauge equivalence. Throughout this subsection
we set $\omega=e^{2\pi i/3}$ and $\zeta=e^{i\pi/3}$.

\paragraph{Minimum energy in the common Cartan construction.}
Let $Q_i$ be arbitrary representatives of the present conjugacy
classes, so that
\begin{align}
 \operatorname{spec}(Q_0)=\operatorname{spec}(Q_2)=(1,\omega,\omega,\omega),
 \qquad \operatorname{spec}(Q_1)=(1,1,\omega,\omega^2).
 \label{eq:su4fixeddata}
\end{align}
We write their ordered product as $U=LQ_1$, where $L=Q_0Q_2$.  The
$\omega$ eigenspaces of $Q_0$ and $Q_2$ are both
three-dimensional. Since the full space is four-dimensional, their
intersection has dimension at least two. On this intersection, $L$
acts as $\omega^2 I$. If $U=I$, then $Q_1=L^{-1}$ would have at least
two eigenvalues equal to $\omega$, in contradiction with its
prescribed spectrum. Thus, by eq.~\eqref{eq:flatcriterion}, no
compatible flat connection exists.

In the common Cartan construction, the three matrices are diagonal in
the same basis. Their product $\Pi_3$ satisfies $\Pi_3^3=I$ and, as
shown above, $\Pi_3\ne I$. Equation~\eqref{eq:singlez3} then gives
$d_G(I,\Pi_3)^2\geq 8\pi^2/9$.  If we arrange the eigenvalues along
the diagonal of each matrix in the order shown in
eq.~\eqref{eq:su4fixeddata}, we obtain
$\Pi_3=\diag(1,\omega^2,1,\omega)$, with a shortest traceless
Hermitian logarithm $(2\pi/3)\diag(0,-1,0,1)$.  Its squared norm is
$8\pi^2/9$. Hence, $\delta_{G,T}^2=8\pi^2/9$, and the minimum energy
among rank-preserving configurations is $V_{\min}^{\rm RP}=V_3$ by
eq.~\eqref{eq:rankminimum}.

\paragraph{Lower bound without the common Cartan restriction.}
We now allow the representatives to be nondiagonal and seek the
minimum defining $\delta_G$. Choose representatives minimizing the
group distance, and let $X$ be a shortest Hermitian logarithm of their
product $U$, so that $\norm{X}=\delta_G$.  By the result of
appendix~\ref{app:attainment}, all the $Q_i$ commute with $X$. Thus
$L$ commutes with $U=e^{iX}$ and also with $Q_1$ as $U=LQ_1$. In
particular, the $\omega^2$ eigenspace of $L$, whose dimension is at
least two, is preserved by both $X$ and $Q_1$.

We choose two orthonormal common eigenvectors $v_a,v_b$ of $X$ and
$Q_1$ in this eigenspace.  Since $e^{iX}=LQ_1$ acts on these vectors
as $\omega^2 Q_1$ and $Q_1^3=I$, the corresponding eigenvalues of $X$
can be written as $2\pi a/3$ and $2\pi b/3$ with integers $a,b$.  It
then follows that
\begin{align}
 Q_1v_a=\omega^{a+1}v_a,\qquad
 Q_1v_b=\omega^{b+1}v_b.
\end{align}
Thus, $a$ and $b$ cannot both vanish, since the $\omega$ eigenspace of
$Q_1$ is one-dimensional, as specified in eq.~\eqref{eq:su4fixeddata}.
Denote the remaining two eigenvalues of $X$ by $2\pi c/3$ and
$2\pi d/3$, where $c,d$ are real. Tracelessness requires $c+d=-(a+b)$.
It follows that
\begin{align}
 \frac{\norm{X}^2}{(2\pi/3)^2}
 =a^2+b^2+c^2+d^2
 \geq a^2+b^2+\tfrac12(a+b)^2\geq\tfrac32 .
 \label{eq:su4lowerbound}
\end{align}
The first inequality follows from $c^2+d^2\geq(c+d)^2/2$.  For the
second, we use the fact that $a$ and $b$ are integers and cannot both
vanish.  Thus we have $\delta_G^2\geq 2\pi^2/3$.

\paragraph{Configurations attaining the lower bound.}
To show that the lower bound $\delta_G^2\geq 2\pi^2/3$ can be
attained, we examine the conditions for equality in
eq.~\eqref{eq:su4lowerbound}.  Exactly one of $a,b$ must vanish and
the other must be $+1$ or $-1$, while $c=d=-(a+b)/2$. There are
therefore two candidate spectra for $X$:
\begin{align}
 \frac{3}{2\pi}\operatorname{spec}(X)
 =\{-1,0,\tfrac12,\tfrac12\}
 \quad\text{or}\quad
 \{1,0,-\tfrac12,-\tfrac12\}.
 \label{eq:su4minbranches}
\end{align}
Recall that the integer eigenvalues in eq.~\eqref{eq:su4minbranches},
in units of $2\pi/3$, correspond to the eigenvectors $v_a,v_b$ chosen
from the $\omega^2$ eigenspace of $L$.  Since each $Q_i$ commutes with
$X$, it preserves the two one-dimensional eigenspaces and the
remaining two-dimensional eigenspace of $X$.  On each of the
one-dimensional eigenspaces, $Q_0Q_2=\omega^2$.  Since the possible
eigenvalues of each of $Q_0$ and $Q_2$ are $1$ and $\omega$, both must
have eigenvalue $\omega$ on these spaces.  The remaining eigenvalues
of both $Q_0$ and $Q_2$ on the two-dimensional eigenspace are
therefore $(1,\omega)$.

We can exclude the second spectrum in eq.~\eqref{eq:su4minbranches}.
Let us first consider the two one-dimensional eigenspaces of $X$, with
eigenvalues $2\pi/3$ and $0$, respectively.  Since $Q_0Q_2=\omega^2$
on each of these spaces, the relation $e^{iX}=Q_0Q_2Q_1$ fixes the
corresponding eigenvalues of $Q_1$ to be $\omega^2$ and $\omega$,
respectively.  The remaining two eigenvalues of $Q_1$ must therefore
both be unity.

We now consider the two-dimensional eigenspace, on which
$X=-(\pi/3)I_2$ and $Q_1=I_2$.  The product condition on this space
thus reduces to $Q_0Q_2=\zeta^{-1}I_2$.  Since
$Q_2=\zeta^{-1}Q_0^{-1}$, the two matrices commute.  Together with
$Q_0^3=Q_2^3=I_2$, this implies $(Q_0Q_2)^3=I_2$, whereas
$(\zeta^{-1}I_2)^3=-I_2$.  This contradiction leaves only the first
spectrum.

For the first spectrum, $Q_1$ has eigenvalues $1$ and $\omega$ on the
one-dimensional eigenspaces with $X$ eigenvalues $-2\pi/3$ and $0$,
respectively. The remaining eigenvalues of $Q_1$ are therefore
$(1,\omega^2)$. Choosing a basis in which the two-dimensional
eigenspace comes first, we must have
\begin{align}
 Q_0=(\zeta S)\oplus\omega\oplus\omega,\qquad
 Q_2=(\zeta T)\oplus\omega\oplus\omega,\qquad 
 Q_1=(\zeta^{-1}W)\oplus 1\oplus\omega,
 \label{eq:su4representatives}
\end{align}
where $S,T,W\in\SU(2)$ each have eigenvalues $e^{\pm i\pi/3}$.
The required product on the two-dimensional space is
$\zeta I_2$, or equivalently $STW=I_2$.

To see that these conditions can be satisfied, we write
\begin{align}
 R(\boldsymbol n)=\tfrac12 I_2+
 i\tfrac{\sqrt3}{2}\,\boldsymbol n\cdot\boldsymbol\sigma,
 \qquad |\boldsymbol n|=1,  
\end{align}
where $\boldsymbol\sigma$ denotes the Pauli matrices.
Every $\SU(2)$ matrix with eigenvalues $e^{\pm i\pi/3}$ has
this form. Taking $S=R(\boldsymbol n)$, $T=R(\boldsymbol m)$,
and $W=(ST)^{-1}$, the required eigenvalues of $W$ are obtained
if and only if
\begin{equation*}
 \tfrac12\tr(ST)=\tfrac14-\tfrac34\boldsymbol n\cdot\boldsymbol m
 =\tfrac12,
 \qquad\text{or equivalently}\qquad
 \boldsymbol n\cdot\boldsymbol m=-\tfrac13 .
\end{equation*}
For example, we can choose $\boldsymbol n=(0,0,1)$ and
$\boldsymbol m=(2\sqrt2/3,0,-1/3)$.
The matrices in eq.~\eqref{eq:su4representatives} then have the
prescribed spectra and determinant one. They give
\begin{align}
 U=(\zeta I_2)\oplus\omega^2\oplus1,
 \qquad X=\frac{\pi}{3}\diag(1,1,-2,0),
 \qquad \norm{X}^2=\frac{2\pi^2}{3}.
 \label{eq:su4log}
\end{align}
The displayed $X$ commutes with all the $Q_i$ and satisfies
$e^{iX}=U$. It is a shortest logarithm because its four eigenangles
are principal angles and already sum to zero. Thus the lower
bound in eq.~\eqref{eq:su4lowerbound} is attained.
By eqs.~\eqref{eq:attainedminimum} and~\eqref{eq:rankminimum},
we obtain
\begin{align}
 \delta_G^2=\frac{2\pi^2}{3},\qquad
 \delta_{G,T}^2=\frac{8\pi^2}{9},\qquad
 V_{\min}=\tfrac34 V_3 < V_{\min}^{\rm RP}=V_3.
 \label{eq:su4gap}
\end{align}
Consequently, every absolute minimum has reduced rank.
The flux matrix of the constructed vacuum is
\begin{align}
 K_*=-\frac{3X}{2\pi}=\diag(-\tfrac12,-\tfrac12,1,0).
 \label{eq:su4fractionalflux}
\end{align}
Although $K_*$ does not belong to the coroot lattice of $\SU(4)$,
the data satisfy all the conditions of eq.~\eqref{eq:vacuumtupleconditions},
so the construction in appendix~\ref{app:criticalnormal} gives
an exact $\SU(4)$ cocycle. As discussed in section~\ref{sec:rankreduction},
the two half-integer entries describe the magnetic field on a
rank-two bundle, rather than the fluxes of two independent line
bundles.

\paragraph{Uniqueness and residual gauge symmetry.}
The above discussion determines the eigenvalues of $X$ and the form of
all the $Q_i$ at every absolute minimum.  The only remaining freedom
is the choice of the two unit vectors $\boldsymbol n$ and
$\boldsymbol m$ with scalar product $-1/3$.  Any two ordered pairs of
unit vectors with this scalar product are related by a common rotation
in $SO(3)$: the first vector and the component of the second
perpendicular to it determine an oriented orthonormal frame. Such a
rotation is realized by simultaneous conjugation of $S$ and $T$ by an
$\SU(2)$ matrix, and $W=(ST)^{-1}$ transforms accordingly.  The change
of basis of the full four-dimensional space may always be chosen to
have determinant one by adjusting an overall phase.  Therefore, all
minimizing data $(X,\{Q_i\})$ are related by simultaneous $\SU(4)$
conjugation. By eq.~\eqref{eq.gteq_normal}, the vacuum on this bundle
is unique up to gauge equivalence.

Finally, a matrix commuting with $X$ must preserve its three
eigenspaces. On the two-dimensional space, the axes of $S$ and $T$ are
not parallel, so these matrices do not commute and their common
unitary centralizer consists only of scalar matrices.  On each of the
other two eigenspaces an arbitrary phase is allowed.  Imposing the
determinant-one condition, we obtain from
eq.~\eqref{eq:normalstabilizer}
\begin{align}
 G_{\rm stab}=\{\diag(zI_2,u,v):z,u,v\in\U(1),\ z^2uv=1\}
 \simeq \U(1)^2 .
 \label{eq:su4uniquecommutant}
\end{align}
Indeed, $z,u$ can be chosen independently, with $v=z^{-2}u^{-1}$.
This determines the full residual gauge group, not just its Lie
algebra. The absence of physical massless scalar modes is
shown separately in section~\ref{sec:scalars} and
appendix~\ref{app:scalarkernel}.

\section{Fluctuations around critical connections}
\label{app:spectrum}

\subsection{Mass spectrum and orbifold projection}
\label{sec:noz2}

The scalar spectrum obtained in the background Feynman gauge includes
would-be NG modes as well as physical scalar
modes. To examine classical stability and the presence of physical
massless scalars, we must distinguish these two types of modes.  In
particular, we show below that all scalar modes with negative or zero mass
squared in this gauge are physical.

For the fluctuation analysis, we take the noncompact spacetime to be
flat, with Cartesian coordinates $x^\mu$.  We consider fluctuations
around a general smooth critical connection, allowing for noncommuting
twist matrices.  We work in the gauge basis of the normal form given
in appendix~\ref{app:criticalnormal}, in which the background is
$A=X\alpha$ with magnetic field $\Phi=X/\Area_N$.  We denote the
fluctuations of the gauge-field components along the noncompact and
compact directions by $a_\mu(x,u)$ and $a_a(x,u)$, respectively. The
full gauge-field components along the compact directions are then
$A_a+a_a$, while those along the noncompact directions are simply
$a_\mu$, since we suppose that the background has nonzero components
only along the compact directions.

\paragraph{Physical scalar modes.}
We first clarify the relation between the mass spectrum in the
background Feynman gauge and the physical scalar spectrum.  Under an
infinitesimal gauge transformation with a gauge parameter
$\epsilon(x,u)$ valued in a Lie algebra, the gauge-field fluctuations
transform at the linearized level as
\begin{align}
 \delta a_\mu = \partial_\mu\epsilon,
 \qquad 
   \delta a_a = D_a\epsilon ,
  \label{eq:gtPhysscalar}
\end{align}
where
\begin{align}
 D_a=\partial_a-i\operatorname{ad}_{A_a},
 \qquad \operatorname{ad}_X(Y)\equiv[X,Y],
\end{align}
is the background covariant derivative acting on
adjoint-valued fields.
The gauge parameter $\epsilon$ satisfies the same boundary
conditions as $a_\mu$.

For the analysis of the mass spectrum, it is convenient to introduce
Cartesian coordinates on the covering plane,
\begin{align}
 y^{\hat 1}=\sqrt{\frac{\Area}{\tau_2}}(u^1+\tau_1u^2),\qquad
 y^{\hat 2}=\sqrt{\Area\tau_2}\,u^2,
 \label{eq:spectrumframe}
\end{align}
in which the metric in eq.~\eqref{eq:torusmetric} becomes
$\dd s^2=(\dd y^{\hat 1})^2+(\dd y^{\hat 2})^2$.  We use hatted
indices to denote components in these coordinates.  Repeated hatted
indices are summed over the two compact directions.  The background
covariant derivatives in the Cartesian coordinates are given by
\begin{align}
 D_{\hat1}=\sqrt{\frac{\tau_2}{\Area}}D_1,\qquad
 D_{\hat2}=\frac{D_2-\tau_1D_1}{\sqrt{\Area\tau_2}}.
 \label{eq:spectrumderivatives}
\end{align}

We adopt the background Feynman gauge with the gauge-fixing
function
\begin{align}
 \mathcal F_{\rm gf}=\partial^\mu a_\mu+D^a a_a .
\end{align}
The corresponding gauge-fixing term in the Lagrangian density is
$-\norm{\mathcal F_{\rm gf}}^2/g^2$, with the gauge-field
normalization of the bulk Yang--Mills action in
section~\ref{sec:gaugefields}.  The mass-squared operator for the
vector modes $a_\mu$ is then given by
\begin{align}
  \Delta_0=-D_{\hat b}D_{\hat b},
  \label{eq:definedelta0}
\end{align}
while that for the fluctuation $a_{\hat a}$ is given by
\begin{align}
 (\mathcal H_A a)_{\hat a}
 =-D_{\hat b}D_{\hat b}a_{\hat a}
 +2i[F_{\hat a\hat b},a_{\hat b}] .
 \label{eq:generalscalaroperator}
\end{align}
The compact-space part of the Faddeev--Popov ghost mass-squared
operator is also $\Delta_0$. These operators generalize those used in
the common Cartan analysis on the torus in
ref.~\cite{Kojima:2023MagnetizedTorus}.

To identify the would-be NG modes associated with the massive vector
modes, we examine the relation between the vector and scalar
mass-squared operators.  For this purpose, we expand the gauge
parameter as
\begin{align}
 \epsilon(x,u)
 =\sum_n\epsilon^{(n)}(x)\epsilon_n(u),
\end{align}
where $\epsilon_n(u)$ form a complete orthonormal set of eigenfunctions
of $\Delta_0$ satisfying the boundary conditions for the gauge parameter:
\begin{align}
  \Delta_0\epsilon_n=\lambda_n\epsilon_n .
  \label{eq:eigenepsn}
\end{align}
The same eigenfunctions describe the wavefunctions of the vector modes
with mass squared $\lambda_n$.

We now examine whether the scalar fluctuation $D_A\epsilon_n$
generated by the gauge transformation has the same mass squared as the
corresponding vector mode.  Using the commutation relation
$[D_{\hat a},D_{\hat b}]\epsilon =-i[F_{\hat a\hat b},\epsilon]$, we
find the action of $\mathcal H_A$ on the pure gauge fluctuation
$D_A\epsilon_n$, whose components are $D_{\hat a}\epsilon_n$:
\begin{align}
 (\mathcal H_A D_A\epsilon_n)_{\hat a}
 =D_{\hat a}\Delta_0\epsilon_n
 -i[D_{\hat b}F_{\hat a\hat b},\epsilon_n],
\end{align}
where $D_A$ is given by eq.~\eqref{eq:compatiblegt}. 
Since the background satisfies the Yang--Mills equation,
the last term vanishes. Using eq.~\eqref{eq:eigenepsn}, we obtain
\begin{align}
 (\mathcal H_A D_A\epsilon_n)_{\hat a}
 =\lambda_n D_{\hat a}\epsilon_n .
\end{align}
Thus, for $\lambda_n>0$, the scalar mode with the
wavefunction $D_{\hat a}\epsilon_n(u)$,
\begin{align}
 a_{\hat a}(x,u)
 =\pi^{(n)}(x)D_{\hat a}\epsilon_n(u),
\end{align}
has the same mass squared $\lambda_n$ as the vector mode with the
wavefunction $\epsilon_n(u)$.  From eq.~\eqref{eq:gtPhysscalar}, we
identify this scalar mode as the would-be NG mode associated
with the massive vector mode.

We next show that all the would-be NG modes have positive mass squared
and that there is no such mode associated with a massless vector
mode. From eq.~\eqref{eq:eigenepsn}, integration by parts gives
\begin{align}
 \lambda_n\int d{\rm vol}\,\norm{\epsilon_n}^2
 =\int d{\rm vol}\sum_{\hat a}
 \norm{D_{\hat a}\epsilon_n}^2 .
\end{align}
Thus, the eigenvalues $\lambda_n$ are nonnegative.  In particular, if
$\lambda_n=0$, then $D_{\hat a}\epsilon_n=0$, and there is no
corresponding would-be NG mode. 

Since $\mathcal H_A$ is Hermitian, its eigenmodes with different
eigenvalues are orthogonal to each other.  Since all the would-be NG
modes have positive mass squared, any mode of $\mathcal H_A$ with
nonpositive mass squared is orthogonal to all of them.  Therefore, all
negative and zero modes of $\mathcal H_A$ correspond to physical
scalar modes.

Finally, we show that masses of the physical scalar modes are not
affected by the gauge fixing. For this purpose, we show that the
physical scalar wavefunctions satisfy $D_{\hat a}a_{\hat a}=0$, so
that the gauge-fixing term does not contribute to their masses.  The
physical scalar modes are orthogonal to all the would-be NG
modes. Here the inner product on complex wavefunctions is the
Hermitian extension of the invariant inner product defined in
section~\ref{sec:gaugefields}. By integration by parts, this
orthogonality condition can be written as
\begin{align}
 \int d{\rm vol}\,
 (D_{\hat a}\epsilon_n,a_{\hat a})=- \int d{\rm vol}\,
 (\epsilon_n,D_{\hat a}a_{\hat a})=0
\end{align}
for all $n$, including those with $\lambda_n=0$, for which
$D_{\hat a}\epsilon_n=0$. Since $D_{\hat a}a_{\hat a}$ satisfies the
same boundary conditions as the gauge parameter, the completeness of
the eigenfunctions $\epsilon_n$ implies that this condition is
equivalent to $D_{\hat a}a_{\hat a}=0$.  This condition eliminates the
gauge-fixing term in the scalar quadratic form.  Thus, the
mass squared of a physical scalar mode is unaffected by the
gauge-fixing term.

Here and below, integrations by parts can be performed on the covering
torus, where the boundary terms cancel by the unitarity of the twist
matrices. For orbifold-compatible fields the resulting integrals can
be divided by $N$. There are no additional fixed-point boundary terms
for the smooth fields considered here.

\paragraph{Charged modes.}
We now classify the fluctuations according to their charges with
respect to the background magnetic field, $\Phi=X/\Area_N$.  Consider
a charged sector spanned by generators $t$ of the complexified Lie
algebra satisfying $[\Phi,t]=Bt$ with $B>0$.  The sector with
eigenvalue $-B$ is related to it by Hermitian conjugation.  Recall
that all the twist matrices commute with $X$.  Thus, they can mix
components with the same charge $B$, but cannot mix components with
different charges.

Even in the presence of such mixing, the covariant derivatives acting
on this sector satisfy $[D_{\hat1},D_{\hat2}]=-iB$.  Introducing the
ladder operators,
\begin{align}
 \bm a=\frac{D_{\hat1}+iD_{\hat2}}{\sqrt{2B}},
 \qquad
 \bm a^\dagger=-\frac{D_{\hat1}-iD_{\hat2}}{\sqrt{2B}},
\end{align}
we obtain
\begin{align}
 [\bm a,\bm a^\dagger]=1,
 \qquad
 -D_\perp^2\equiv -D_{\hat1}^2-D_{\hat2}^2 =2B\bm a^\dagger\bm a+B.
 \label{eq:chargedoscillator}
\end{align}
The ladder operators preserve the translation boundary conditions on
the covering torus.  Thus, the usual harmonic-oscillator argument
applies also when the wavefunctions have multiple components within
the same charged sector, and the eigenvalues of $-D_\perp^2$ are
$(2j+1)B$ with $j=0,1,\ldots$. Indeed, the operator
$\bm a^\dagger\bm a$ is nonnegative by integration by parts, and
repeated lowering of a state with a noninteger eigenvalue would
produce a negative eigenvalue.

To obtain the scalar mass spectrum, we now include the spin-dependent
term in the mass-squared operator. Let $a_{\hat1}^{(B)}$ and
$a_{\hat2}^{(B)}$ denote the components of the fluctuations in the
charge-$B$ sector.  The mass-squared operator in
eq.~\eqref{eq:generalscalaroperator} acting on these components is
given by
\begin{align}
 \mathcal H=-D_\perp^2 I_2
       +2iB\begin{pmatrix}0&1\\-1&0\end{pmatrix},
 \label{eq:chargedvectoroperator}
\end{align}
where the matrix acts on the two indices $\hat a,\hat b$.  The first
term gives the usual Landau levels, while the second term arises from
the gyromagnetic interaction of the charged gauge field with the
background magnetic field. To diagonalize the latter term, we
introduce
\begin{align}
 a_\pm^{(B)}\equiv\frac{1}{\sqrt{2}}
        \left(a_{\hat1}^{(B)}\pm i a_{\hat2}^{(B)}\right).
\end{align}
The corresponding mass-squared operators are
\begin{align}
 \mathcal H_\pm=-D_\perp^2\pm 2B.
\end{align}
Thus, before the orbifold projection, the eigenvalues of the
gauge-fixed scalar mass-squared operator are given by
\begin{align}
 m_+^2=(2j+3)B,\qquad m_-^2=(2j-1)B,
 \qquad j=0,1,2,\ldots.
 \label{eq:chargedhelicitylevels}
\end{align}
The only negative mass squared appears in the lowest Landau level
(LLL) of $a_-^{(B)}$, with $m^2=-B$, and neither branch contains a
zero eigenvalue.  For the neutral components, the spin-dependent term
vanishes and the eigenvalues of the covariant Laplacian in
eq.~\eqref{eq:definedelta0} are nonnegative.

The combined spatial and gauge rotation commutes with the mass-squared
operator. The orbifold projection therefore does not introduce new
eigenvalues. Consequently, all physical negative modes are accounted
for by the surviving LLL modes of the unstable polarization, and there
are no charged massless scalar modes, irrespective of whether the
twist matrices commute. Determining the multiplicities of the
surviving states requires imposing the boundary conditions. For the
modes with positive mass squared, one must also distinguish the
physical scalar modes from the would-be NG modes.

\paragraph{Orbifold projection in the common Cartan construction.}
To count explicitly the NO modes surviving the orbifold
projection, we now restrict the analysis to gauge-field fluctuations
around the magnetic background $\bar A_K$ with the Cartan twists given
in section~\ref{sec:twists}. In this construction, all the twist
matrices lie in a common maximal torus, so that the boundary
conditions can be imposed separately on each charged root component.
We write the full gauge field along the compact directions as
$\bar A_K+a$, as in eq.~\eqref{eq:homogeneousfluctuation}, and focus
on the charged components of $a$.  For each pair of roots $\pm\alpha$
with $\alpha(K)\ne0$, we take $\alpha$ to be the member with
$\alpha(K)<0$, so that
\begin{align}
 [K,E_\alpha]=\alpha(K)E_\alpha,\qquad
 \alpha(K)=-M<0.
\end{align}
The corresponding charged field feels a positive magnetic field
\begin{align}
 B\equiv\alpha(\bar\Phi_K)=Mb>0,
\end{align}
where $b=2\pi/\Area$ is defined in eq.~\eqref{eq:cartanflux}.
The fluctuation associated with the opposite root is its complex conjugate,
with the convention $E_{-\alpha}=E_\alpha^\dagger$.

In this case, $D_a$ acting on the coefficient of $E_\alpha$ is
represented by $\bar D_a=\partial_a-i\alpha(\bar A_{K,a})$.  The
Cartesian components $\bar D_{\hat a}$ are obtained from $\bar D_a$ as
in eq.~\eqref{eq:spectrumderivatives}.  The mass-squared eigenvalues
are given by eq.~\eqref{eq:chargedhelicitylevels} with $B=Mb$.  In
particular, the unstable polarization gives rise to NO modes
with mass squared
\begin{align}
 m_{\rm NO}^2=-B=-Mb.
 \label{eq:NOmassLLL}
\end{align}

To examine whether these NO modes survive the orbifold
projection, we consider the contribution of a single mode with
$m^2=-B$ to the charged fluctuation:
\begin{align}
 a_-^\alpha(x,u)=\varphi(x)f(u),\qquad
 a_+^\alpha(x,u)=0,
\end{align}
where $\varphi(x)$ is the corresponding field in the noncompact
dimensions and $f(u)$ is its LLL wavefunction.
The LLL wavefunction satisfies
\begin{align}
 (\bar D_{\hat1}+i\bar D_{\hat2})f=0.
 \label{eq:LLLcondition}
\end{align}
Since the corresponding polarization is
\begin{align}
 \begin{pmatrix}a_{\hat1}^\alpha\\a_{\hat2}^\alpha\end{pmatrix}
 =\frac{\varphi(x)f(u)}{\sqrt{2}}\begin{pmatrix}1\\i\end{pmatrix},
\end{align}
it also satisfies the condition
$\bar D_{\hat a}a_{\hat a}^\alpha=\bar D_{\hat1}a_{\hat1}^\alpha+\bar
D_{\hat2}a_{\hat2}^\alpha=0$.
As shown above, this condition ensures that the scalar mode is
orthogonal to all would-be NG modes and that its mass squared
is unaffected by the gauge-fixing term.
Thus, if such an LLL mode survives the orbifold projection,
its negative mass squared $-B$ represents a physical
instability of the magnetic background.

The translation boundary conditions determine the allowed LLL 
wavefunctions on the covering torus, while the rotation boundary
conditions select those surviving the orbifold projection.  We derive
these conditions for $f$ in turn.  On $T^2/\ZZ_2$, the translation
twists in eq.~\eqref{eq:z2twists} give
\begin{align}
 f(z+1)=e^{i\pi Mu^2+i\pi\alpha(L_1)}f(z),\qquad 
 f(z+\tau)=e^{-i\pi Mu^1+i\pi\alpha(L_2)}f(z),
 \label{eq:LLLtranslationsZ2}
\end{align}
where $z=u^1+\tau u^2$, as defined in section~\ref{sec:geometry}.
Here and below we also write $f(z)$ for $f(u)$, without implying that
$f$ is a holomorphic function of $z$.  On $T^2/\ZZ_3$, we define the
integers $c,r\in\ZZ/3\ZZ$ by
\begin{align}
 \Ad_C E_\alpha=\omega^c E_\alpha,\qquad
 \Ad_R E_\alpha=\omega^r E_\alpha.
\end{align}
The translation twists in eq.~\eqref{eq:z3twists} then give
\begin{align}
 \begin{aligned}
 f(z+1)&=e^{i\pi Mu^2+2\pi ia}f(z),\\
 f(z+\omega)&=e^{-i\pi Mu^1+2\pi ia}f(z),
 \end{aligned}
 \qquad a=\frac{M}{6}+\frac{c}{3}\pmod{1}.
 \label{eq:SS}
\end{align}
Note that even for $C=I$, the translation phase contains the
flux-dependent contribution $M/6$.

To describe the rotation boundary conditions, we introduce
$\zeta=e^{2\pi i/N}$ and define the phases $s_i$ at each fixed point
$p_i$ by
\begin{align}
 \Ad_{P_i}E_\alpha=\zeta^{s_i}E_\alpha,\qquad
 s_i\in\{0,1,\ldots,N-1\}.
 \label{eq:localrootphase}
\end{align}
For the Cartan twists on $T^2/\ZZ_2$, eq.~\eqref{eq:z2isotropy} gives
\begin{align}
\notag &  (s_0,s_1,s_2,s_3)\\
  \qquad &=
 \bigl(\alpha(L_0),\alpha(L_0+L_1),\alpha(L_0+L_2),
       \alpha(L_0+L_1+L_2)+M\bigr)\pmod{2}.
 \label{eq:rootisotropyZ2}
\end{align}
Similarly, for $T^2/\ZZ_3$, eq.~\eqref{eq:z3isotropy} gives
\begin{align}
 (s_0,s_1,s_2)=(r,r+2c,r+c+M)\pmod{3}.
 \label{eq:rootisotropy}
\end{align}
In both cases, the local phases satisfy
\begin{align}
 \sum_i s_i=M\pmod{N},
 \label{eq:localphasesum}
\end{align}
as also follows directly from eq.~\eqref{eq:productflux}.

In imposing the rotation boundary conditions, we must take into
account that $a_-^\alpha$ originates from the gauge-field components
along the compact directions.  The corresponding fluctuation is
proportional to
$f(z)(\dd y^{\hat 1}+i\dd y^{\hat 2})\propto f(z)\dd z$.  Under the
orbifold rotation $z\to\zeta z$, the factor $\dd z$ transforms as
$\dd z\to\zeta\dd z$. Thus, the homogeneous boundary condition in
eq.~\eqref{eq:homogeneousfluctuation} for the rotation at the origin
requires
\begin{align}
 f(\zeta z)=\zeta^{s_0-1}f(z).
 \label{eq:rotationprojection}
\end{align}
The extra factor $\zeta^{-1}$, compared with the boundary condition
for a field that is a scalar with respect to rotations of the
compact coordinates, is essential in determining which LLL modes
survive the orbifold projection.

The same rotation condition can be written locally about any fixed
point $p_i$. In a symmetric gauge centered at $p_i$, the magnetic
background is invariant under the local rotation and its gauge twist
is the constant matrix $P_i$. Writing $w=z-z(p_i)$, the LLL
wavefunction in this local gauge obeys
\begin{align}
 f(\zeta w)=\zeta^{s_i-1}f(w).
 \label{eq:localwave}
\end{align}
The local phases $s_i$ enter the counting formula
derived in the next subsection.

\subsection{Counting of Nielsen--Olesen modes on the orbifolds}

We now determine the number of NO modes surviving the
orbifold projection for the magnetic backgrounds with Cartan twists.
For this purpose, we make use of the relation between the magnetic
flux and the zeros of the LLL wavefunctions, following the analysis of
fermion zero modes in ref.~\cite{Sakamoto:2020Counting}.

\paragraph{Zeros of LLL wavefunctions on the covering torus.}
On the covering torus, there are $M$ independent LLL wavefunctions for
a charged root with $\alpha(K)=-M<0$
\cite{Kojima:2023MagnetizedTorus,AbeKobayashiOhki2008,Sakamoto:2020Counting}.
As we show below, any nonzero linear combination of these
wavefunctions has exactly $M$ zeros, counted with multiplicity.

In the symmetric gauge centered at a point $z_*$, the background gauge
field in eq.~\eqref{eq:magneticpotential} is rewritten as
\begin{align}
 \bar A_K=-\frac{\pi K}{\tau_2}
 \operatorname{Im}(\bar w\,\dd w),
 \qquad w=z-z_*.
\end{align}
Since $\alpha(K)=-M$, the LLL equation in eq.~\eqref{eq:LLLcondition}
takes the form
\begin{align}
 \left(\partial_{\bar w}+\frac{\pi M}{2\tau_2}w\right)f=0.
\end{align}
Its solution can be written locally as
\begin{align}
 f(w,\bar w)=e^{-\frac{\pi M}{2\tau_2}|w|^2}F(w),
 \label{eq:LLLgaussian}
\end{align}
where $F(w)$ is a holomorphic function, and it behaves as
$F(w)\sim c_{k_*}w^{k_*}$ near a zero at $w=0$, where $c_{k_*}\neq 0$
and $k_*$ is a positive integer.  Since the Gaussian factor has no
zeros, the zeros of $f$ and their multiplicities are determined by
$F$.

Writing $f=|f|e^{i\vartheta}$, the integral of
$\dd f/f=\dd\log|f|+i\dd\vartheta$ along a closed contour measures the
net change of the phase $\vartheta$, since the contribution from
$\dd\log|f|$ vanishes.  Let $z_*$ be a zero of $f$ with multiplicity
$k_*$.
Since the Gaussian factor contributes only an exact differential
to $\dd f/f$, the residue theorem can be applied to $\dd F/F$.
The winding number of the wavefunction around this zero is thus
given by
\begin{align}
  k_*= \frac{1}{2\pi i}\oint_{C_*}\frac{\dd f}{f}=
  \frac{1}{2\pi }\oint_{C_*}\dd \vartheta,
\end{align}
where $C_*$ is a small positively oriented contour around $z_*$.  The
net winding number along the boundary of a fundamental domain
$\mathcal P$ of $T^2$ is the sum of the winding numbers around all
zeros inside $\mathcal P$. Thus, the sum of the multiplicities of all
zeros on the covering torus $T^2$ can be obtained from
\begin{align}
 \sum_{z_*\in T^2:\,f(z_*)=0}k_*
 =\frac{1}{2\pi i}\oint_{\partial\mathcal P}\frac{\dd f}{f},
\end{align}
where $\mathcal P$ is chosen to be a parallelogram such that no zeros
lie on its boundary.  To evaluate the boundary integral, we return to
the symmetric gauge centered at the origin, with the background gauge
field given by eq.~\eqref{eq:magneticpotential}.

For both $N=2$ and $N=3$, the translation boundary conditions in
eqs.~\eqref{eq:LLLtranslationsZ2} and \eqref{eq:SS} have the form
\begin{align}
 \begin{aligned}
 f(u^1+1,u^2)=e^{i\pi Mu^2+i\theta_1}f(u^1,u^2),\qquad
 f(u^1,u^2+1)=e^{-i\pi Mu^1+i\theta_2}f(u^1,u^2),
 \end{aligned}
\end{align}
where $\theta_1$ and $\theta_2$ are constant phases.
These conditions imply
\begin{align}
 \frac{\partial_2 f(u^1+1,u^2)}{f(u^1+1,u^2)}
 =\frac{\partial_2 f(u^1,u^2)}{f(u^1,u^2)}+i\pi M,\quad
 \frac{\partial_1 f(u^1,u^2+1)}{f(u^1,u^2+1)}
 =\frac{\partial_1 f(u^1,u^2)}{f(u^1,u^2)}-i\pi M.
\end{align}
Combining the contributions from opposite sides of the parallelogram,
we obtain
\begin{align}
 \sum_{z_*\in T^2:\,f(z_*)=0}k_*
 =\frac{1}{2\pi i}\oint_{\partial\mathcal P}\frac{\dd f}{f}=M.
 \label{eq:LLLtotalzeros}
\end{align}
Thus, the total number of zeros is determined solely by the magnetic
flux, independently of the choice of the nonzero LLL wavefunction.

\paragraph{Zeros required by the orbifold boundary conditions.}
We next examine the zeros at the orbifold fixed points.
The rotation boundary condition around $p_i$ is given by
eq.~\eqref{eq:localwave},
\begin{align}
 f(\zeta w)=\zeta^{s_i-1}f(w),\qquad w=z-z(p_i).  
\end{align}
Since $|w|^2$ and thus the Gaussian factor in
eq.~\eqref{eq:LLLgaussian} are invariant under the rotation, the
holomorphic function $F$ satisfies
\begin{align}
 F(\zeta w)=\zeta^{s_i-1}F(w).
\end{align}
Expanding $F$ around $w=0$,
\begin{align}
 F(w)=\sum_{k=0}^{\infty}c_k w^k,
\end{align}
we find that $c_k$ can be nonzero only if $k=s_i-1\pmod N$.
Let us define
\begin{align}
 \nu_i\equiv[s_i-1]_N,
\end{align}
where $[x]_N$ denotes the least nonnegative residue of an integer $x$
modulo $N$.
The local form of $F$ around each fixed point $p_i$,
with $w$ being the complex coordinate centered at $p_i$,
is then given by
\begin{align}
 F(w)=w^{\nu_i}\left(c_{\nu_i}+c_{\nu_i+N}w^N+\cdots\right).
\end{align}
Thus, the orbifold boundary condition requires $f$ to vanish to order
at least $\nu_i$ at $p_i$ if $\nu_i>0$ (and imposes no zero if
$\nu_i=0$). The total number of zeros required in this way is
\begin{align}
 V_0\equiv\sum_i\nu_i=\sum_i[s_i-1]_N.
\end{align}
Since any nonzero LLL wavefunction has exactly $M$ zeros, counted with
multiplicity,
the number of zeros required by the orbifold boundary conditions cannot exceed $M$.  Thus, no NO mode can
survive if $V_0>M$.

For a zero away from the fixed points, the rotation boundary condition
implies that all its $\ZZ_N$ images are also zeros. For $N=2,3$, these
zeros appear in sets of $N$ distinct points on the covering torus.

\paragraph{Counting independent wavefunctions surviving the orbifold projection.}
To determine the number of surviving modes, we consider all rotation
eigenstates in the LLL on the covering torus, rather than only
those satisfying the rotation boundary condition for the unstable
polarization.  We first use the number of zeros of the LLL
wavefunctions to derive an upper bound on the dimension of each
rotation eigenspace. We then show that all these bounds are saturated
by comparing their sum with the total number of independent LLL
wavefunctions on the covering torus.

Let $\mathcal V$ denote the space of LLL wavefunctions
satisfying the translation boundary conditions. Since there are $M$
independent LLL wavefunctions, $\dim_{\mathbb C}\mathcal V=M$
holds.  The rotation operator $\mathcal R$, defined by
$(\mathcal R f)(z)=f(\zeta z)$, preserves this space by the
consistency of the twists.  Since $\mathcal R^N=I$, it is
diagonalizable, with eigenvalues given by the $N$th roots of unity.
Thus, we can decompose $\mathcal V$ as
\begin{align}
 \mathcal V=\bigoplus_{\ell=0}^{N-1}\mathcal V_\ell,
\end{align}
where $\mathcal V_\ell$ consists of wavefunctions satisfying
\begin{align}
 f(\zeta z)=\zeta^{s_0-1+\ell}f(z).
\end{align}
The orbifold boundary condition for the unstable polarization
selects $\mathcal V_0$. Denoting the dimension of each eigenspace by
$n_\ell\equiv\dim_{\mathbb C}\mathcal V_\ell$, we have
\begin{align}
 \sum_{\ell=0}^{N-1}n_\ell=M.
 \label{eq:LLLsumdimensions}
\end{align}
For a wavefunction in $\mathcal V_\ell$, the rotation phase around
each fixed point is shifted by the same factor $\zeta^\ell$ relative
to eq.~\eqref{eq:localwave}. The total number of zeros required at
the fixed points is therefore given by
\begin{align}
 V_\ell=\sum_i[s_i-1+\ell]_N.
\end{align}
For a nonzero wavefunction in $\mathcal V_\ell$, the number of zeros
remaining after accounting for the required zeros at the fixed points
is $M-V_\ell$.  To express this number in units of $N$, we define
\begin{align}
  d_\ell\equiv\frac{M-V_\ell}{N}
  =\frac{M-\sum_i[s_i-1+\ell]_N}{N}.
\end{align}
For the two orbifolds considered here, the number of fixed points is a
multiple of $N$, so $d_\ell$ is an integer by
eq.~\eqref{eq:localphasesum}.  Since each term in the sum defining
$V_\ell$ is at most $N-1$, and there are four fixed points for $N=2$
and three for $N=3$, we have $V_\ell\leq 2N$ in both cases.  Together
with $M>0$ and the integrality of $d_\ell$, this implies
$d_\ell\geq -1$.

We first show that
\begin{align}
 n_\ell\leq d_\ell+1.
 \label{eq:LLLdimensionbound}
\end{align}
For $d_\ell=-1$, this inequality follows immediately from $V_\ell=M+N>M$,
which excludes any nonzero wavefunction in $\mathcal V_\ell$.

For $d_\ell\geq 0$, suppose instead that $n_\ell>d_\ell+1$.  Choose
$d_\ell+1$ points on the torus away from the fixed points, such that
no two of them are related by the orbifold rotation.  Consider a
linear combination of the $n_\ell$ independent wavefunctions in
$\mathcal{V}_\ell$.  Requiring this linear combination to vanish at
all the chosen points gives $d_\ell+1$ homogeneous linear equations
for its $n_\ell$ coefficients.  Since $n_\ell>d_\ell+1$, there always
exists a nonzero linear combination that vanishes at all these points.
The orbifold rotation then requires this wavefunction to have at least
$N(d_\ell+1)$ zeros away from the fixed points.  Including the zeros
required at the fixed points, the total number of zeros is at least
\begin{align}
 V_\ell+N(d_\ell+1)=M+N.
\end{align}
This contradicts eq.~\eqref{eq:LLLtotalzeros}. Hence, the upper bound
in eq.~\eqref{eq:LLLdimensionbound} holds.

We next show that this upper bound is saturated for every $\ell$.
At each fixed point, as $\ell$ runs from $0$ to $N-1$, the residue
$[s_i-1+\ell]_N$ takes each of the values $0,1,\ldots,N-1$ exactly once.
Thus,
\begin{align}
  \sum_{\ell=0}^{N-1}V_\ell
=\sum_i\sum_{\ell=0}^{N-1}[s_i-1+\ell]_N
  =n_{\rm fp}\frac{N(N-1)}{2}=N^2,
\end{align}
where $n_{\rm fp}$ is the number of fixed points.  In the last
equation, we used $n_{\rm fp}=4$ for $N=2$ and $n_{\rm fp}=3$ for
$N=3$.  Using the result, we obtain
\begin{align}
 \sum_{\ell=0}^{N-1}(d_\ell+1)
 =M+N-\frac{1}{N}\sum_{\ell=0}^{N-1}V_\ell=M.
\end{align}
On the other hand, the dimensions of the rotation eigenspaces satisfy
eq.~\eqref{eq:LLLsumdimensions}.  Since $n_\ell\leq d_\ell+1$ holds
for every $\ell$, the equality of the two sums implies that
\begin{align}
 n_\ell=d_\ell+1=1+\frac{M-V_\ell}{N},
 \label{eq:LLLcharactercount}
\end{align}
for every rotation eigenspace.

We use $\mathcal N_{{\rm NO},\alpha}\equiv n_0$ to denote the number
of independent complex NO modes associated with the
charged root pair.  Taking $\ell=0$ in
eq.~\eqref{eq:LLLcharactercount}, we finally obtain
\begin{align}
    \mathcal N_{{\rm NO},\alpha}=1+\frac{M-\sum_i[s_i-1]_N}{N}
    =1+\frac{M-\sum_i\nu_i}{N}.
 \label{eq:localNO}
\end{align}
The mass squared of each of these modes is $m_{\rm NO}^2=-Mb$, as
given in eq.~\eqref{eq:NOmassLLL}.  The above result is consistent
with the counting formula of ref.~\cite{Sakamoto:2020Counting}, with
the rotation phase appropriate to the unstable polarization of the
gauge field.  The common Cartan assumption ensures that the analysis
can be carried out separately for each charged root pair. Fields with
$M=0$ have a nonnegative covariant Laplacian, as discussed in
appendix~\ref{sec:noz2}.

The counting formula in eq.~\eqref{eq:localNO} also gives a necessary
condition for the absence of NO modes.  Since
$\sum_i\nu_i\leq 2N$, we have
\begin{align}
   \mathcal N_{{\rm NO},\alpha}
  \geq \frac{M}{N}-1 .
\end{align}
Thus, if $M>N$, at least one NO mode necessarily survives
the orbifold projection.  For magnetic backgrounds with common Cartan
twists, the absence of negative modes therefore requires
\begin{align}
  |\alpha(K)|\leq N
  \qquad \text{for every root } \alpha .
\end{align}
This condition agrees with the bound obtained for a shortest Cartan
representative in eq.~\eqref{eq:shortestcondition}.  As illustrated below, however, it
is not sufficient for the absence of negative modes.

\paragraph{Examples.}
First, consider $\SU(2)$ on $T^2/\ZZ_2$ with $K=k\,\diag(1,-1)$
($k\ne 0$).  All the fixed-point matrices act trivially in the adjoint
representation, so that $s_i=0$ and $\nu_i=1$ at every fixed point.
Since $M=2|k|$ and $\sum_i\nu_i=4$, eq.~\eqref{eq:localNO} gives
$|k|-1$ NO modes.  Thus, all the negative modes are
projected out for $|k|=1$, whereas some necessarily survive for
$|k|>1$.

Next, to illustrate the dependence on the boundary
conditions at fixed magnetic flux, consider $\SU(2)$ on $T^2/\ZZ_3$
with $K=\diag(1,-1)$ and $C=I$.  We compare two choices of the
rotation twist, $R=I$ and $R=Q\equiv\diag(\omega,\omega^{-1})$.  For
both choices, the charged root pair has $M=2$.  For $R=I$, we have
$(s_0,s_1,s_2)=(0,0,2)$ and hence $(\nu_0,\nu_1,\nu_2)=(2,2,1)$.
Equation~\eqref{eq:localNO} gives $ \mathcal N_{{\rm NO},\alpha}=0$.  For
$R=Q$, on the other hand, we have $(s_0,s_1,s_2)=(1,1,0)$ and
$(\nu_0,\nu_1,\nu_2)=(0,0,2)$, giving $ \mathcal N_{{\rm NO},\alpha}=1$.
Thus, one NO mode survives, with mass squared
$m_{\rm NO}^2=-2b$.

It is instructive to compare the classical energies in these two
cases.  Although both backgrounds have the same energy $V_3$, they
describe different orbifold bundles.  For $R=I$, the fixed-point
matrices are $(I,I,Q^{-1})$, and the magnetic background attains the
absolute minimum $V_{\min}=V_3$.  For $R=Q$, the fixed-point matrices
are $(Q,Q,I)$.  The same bundle admits a flat connection, which can be
constructed with $K=0$, $R=Q$, and $C=Q^2$, giving the fixed-point
matrices $(Q,Q^{-1},I)$.  Thus, in the latter case, the magnetic
background is an unstable stationary point with energy above the
absolute minimum $V_{\min}=0$.  This example illustrates that changing
the rotation twist can affect not only the projection of negative
modes but also the existence of a compatible flat connection.

\subsection{Massless scalar modes}
\label{app:scalarkernel}

We now examine whether fluctuations of the gauge-field components
along the compact directions contain physical massless scalar modes
for a general critical connection, using the same normal form as in
appendix~\ref{sec:noz2}. As shown there, the charged sectors have no
zero eigenvalue and all zero modes of the gauge-fixed scalar
mass-squared operator correspond to physical massless scalar modes.
It remains to examine the neutral components.

\paragraph{Neutral modes.}
The neutral components of the gauge field satisfy $[X,a_a]=0$.  For
these components, both the commutator term in the covariant derivative
and the spin-dependent term vanish.  The mass-squared operator
therefore reduces to the ordinary Laplacian acting on fields
satisfying the twisted boundary conditions on the covering torus.

For a zero mode, integration by parts gives
\begin{align}
 0=\int_{T^2}d{\rm vol}
 \sum_{\hat a,\hat b}
 \norm{\partial_{\hat b}a_{\hat a}}^2 .
\end{align}
Thus, the wavefunctions of neutral massless scalar modes
must be constant on the covering plane.

It remains to impose the boundary conditions on these constant
components.  Since they commute with $X$, the coordinate-dependent
parts of the twist matrices act trivially on them.  Denoting the
constant translation factors by $C_j$ as defined just before
eq.~\eqref{eq:translationconstants}, and the rotation twist at the
origin by $Q_0$, we obtain the conditions
\begin{align}
 [X,a_a]=0, \qquad
 \Ad_{C_j}a_a=a_a\quad (j=1,2), \qquad 
 (\Theta_N)^b{}_a a_b=\Ad_{Q_0}a_a .
 \label{eq:neutralzerokernel}
\end{align}
Since the rotation about each fixed point is a composition of
translations and the rotation about the origin, the conditions in
eq.~\eqref{eq:neutralzerokernel} also imply
\begin{align}
 (\Theta_N)^b{}_a a_b=\Ad_{Q_i}a_a
 \label{eq:neutralzerokernel2}
\end{align}
for every fixed point.  Every pair of constant Hermitian Lie algebra
components $a_1,a_2$ satisfying these conditions gives a physical
massless scalar fluctuation, and all such fluctuations are obtained in
this way.

For comparison, the wavefunctions of the massless gauge bosons are
constant and commute with $X$ and all the $Q_i$, as follows from
eq.~\eqref{eq:normalstabilizer}.  The difference for the scalar modes
is that the spatial rotation also acts on the components $a_a$, as in
eq.~\eqref{eq:neutralzerokernel2}.

\paragraph{Absence of massless scalar modes.}
An immediate consequence is that no physical massless scalar mode
exists if at least one fixed-point matrix belongs to the center of
$G$.  To see this, consider the boundary condition at such a fixed
point $p_i$.  Since $Q_i=P_i\in Z(G)$ in this case, its adjoint action
is trivial, and eq.~\eqref{eq:neutralzerokernel2} requires the
constant neutral modes to satisfy
\begin{align}
 (\Theta_N)^b{}_a a_b=a_a .
\end{align}
For $N=2,3$, the spatial rotation has no nonzero
invariant vector, and hence $a_a=0$.
Together with the absence of charged massless modes,
this gives the general criterion
\begin{align}
 \#\{i\mid P_i\in Z(G)\}\geq 1
 \quad\Longrightarrow\quad
 \text{no physical massless scalar modes}.
 \label{eq:centralnomassless}
\end{align}
This result holds for every smooth critical connection, irrespective
of whether the background is flat or magnetic and whether it attains
the absolute minimum of the classical energy. It does not exclude
negative modes at a critical connection that is not a minimum.

As shown in section~\ref{sec:scalars}, physical massless scalar modes
are absent also in every magnetized vacuum of $\SU(n)$ gauge theories
on $T^2/\ZZ_2$ and in the rank-reducing $\SU(4)$ vacuum discussed in
section~\ref{sec:rankreduction}, even in the absence of central
fixed-point matrices.  Since these vacua attain the absolute minimum
of the energy, their physical scalar modes all have strictly positive
mass squared.
 
\bigskip
\bigskip  
\begingroup
\setlength{\bibsep}{3pt plus 1pt}
\newcommand{\doi}[1]{doi: \href{https://doi.org/#1}{\begingroup\urlstyle{rm}\Url{#1}}}
\newcommand{\arxivlink}[1]{\href{https://arxiv.org/abs/#1}{arXiv:#1}}
\bibliographystyle{unsrtnat}
\bibliography{references_flux_v04}
\endgroup
\end{document}